\pdfoutput=1
\documentclass{article}

\usepackage{arxiv}
\edef\arxivsavedtopfraction{\topfraction}\edef\arxivsavedbottomfraction{\bottomfraction}\edef\arxivsavedtextfraction{\textfraction}\edef\arxivsavedfloatpagefraction{\floatpagefraction}

\usepackage[utf8]{inputenc}
\usepackage[T1]{fontenc}
\usepackage{hyperref}
\usepackage{url}
\usepackage{booktabs}
\usepackage{placeins}  %

\usepackage{array}  %
\usepackage{amsmath}
\usepackage{amssymb}
\usepackage{amsfonts}
\usepackage{nicefrac}
\usepackage{microtype}
\usepackage{graphicx}
\usepackage[labelfont=bf]{caption}  %
\usepackage[round]{natbib}
\usepackage{chapterbib}  %
\bibpunct{(}{)}{;}{a}{}{,}  %
\usepackage{doi}
\usepackage[capitalise]{cleveref}  %
\creflabelformat{equation}{#2#1#3}  %
\crefname{suppfigure}{Supp.~Fig.}{Supp.~Figs.}\Crefname{suppfigure}{Supp.~Fig.}{Supp.~Figs.}  %
\crefname{suppsection}{Section}{Sections}\Crefname{suppsection}{Section}{Sections}  %
\usepackage{xcolor}
\newcommand{\panel}[1]{{\fontfamily{SourceSansPro-LF}\fontseries{sb}\selectfont(#1)}}  %
\usepackage{soul}  %
\newif\ifshownotes \shownotesfalse  %
\newcommand{\eab}[1]{\ifshownotes{\sethlcolor{yellow}\hl{[EAB - #1]}}\else\ifhmode\unskip\fi\fi}  %
\definecolor{claudeblue}{RGB}{204,229,255}
\usepackage[breakable]{tcolorbox}  %
\soulregister\cite7 \soulregister\citep7 \soulregister\citet7 \soulregister\ref7 \soulregister\cref7 \soulregister\Cref7 \soulregister\eqref7  %

\graphicspath{{figures/}}

\title{Causal collapse in autoregressive AI emulators of the coupled Earth system}

\author{%
  Elizabeth A.~Barnes \\
  Faculty of Computing \& Data Sciences \\
  Department of Earth \& Environment \\
  Boston University \\
  Boston, MA, USA \\
  \And
  Lucas Howard \\
  Faculty of Computing \& Data Sciences \\
  Boston University \\
  Boston, MA, USA \\
  \And
  Karen A.~McKinnon \\
  Department of Environmental Health and Engineering \\
  Johns Hopkins University \\
  Baltimore, MD, USA \\
}

\renewcommand{\shorttitle}{Causal collapse in Earth system emulators}
\renewcommand{\headeright}{}  %
\renewcommand{\undertitle}{}  %

\hypersetup{
  pdftitle={Causal collapse in autoregressive AI emulators of the coupled Earth system},
  pdfauthor={Elizabeth A. Barnes, Lucas Howard, Karen A. McKinnon},
}

\renewcommand{\topfraction}{0.9}
\renewcommand{\textfraction}{0.07}
\renewcommand{\floatpagefraction}{0.8}
\let\arxivmaketitle\maketitle  %
\begin{document}

\maketitle
\suppressfloats[t]  %

\begin{abstract}
While physics-based weather and climate models are composed of coupled Earth system components, AI emulators are trained on data from the coupled record, splitting out specific fields to train specific components and then potentially coupling them again. Crucially, an emulator of one component (e.g., the atmosphere) is trained on data already imprinted by the others (e.g., land, ocean, ice, etc.). We explore this in the two-component Lorenz-96 system, a system that is simple enough to compute the correct causal relationships exactly, but complex enough to exhibit coupling and chaotic behaviour. We show that the emulators trained on the coupled Lorenz-96 system are unable to learn the correct causal sensitivity between the different components, and that this causal collapse is expected and well-supported by the causal inference and machine learning literature. We identify two routes to this collapse. The first operates whenever one component can be largely recovered from the emulator's other inputs, and the second when a hidden part of one component covaries with another. We show that using a training record built with a purposefully non-physical forcing sequence removes the imprinting and restores the ability of the emulator to learn the true sensitivity. While we do not believe that causal collapse explains all of the problems encountered when building AI emulators of the Earth system, we do believe it is lurking in every emulator trained on Earth system data. It remains to be seen to what extent it outweighs the many other challenges that arise during model development and use.
\end{abstract}


\section{Introduction}
\label{sec:introduction}

\begin{figure}[tbp]
  \centering
  \includegraphics[width=\textwidth]{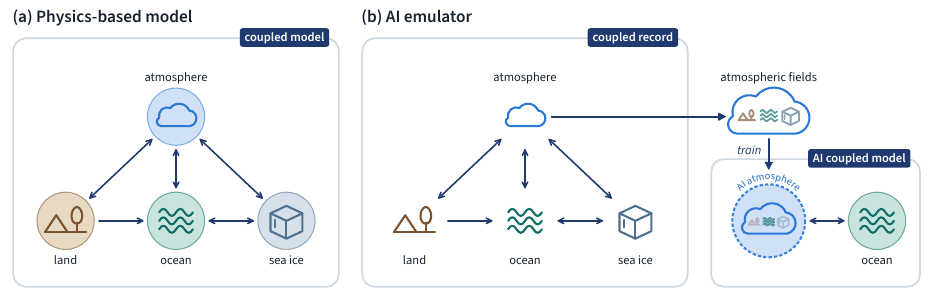}
  \caption{%
    (a) A physics-based model builds each component from its own equations and then couples the components.
    (b) An AI emulator is trained on fields taken from a record of the coupled system. Thus, an AI atmosphere learns from atmospheric fields that already carry an imprint of the ocean, land and sea ice, etc.
    Filled circles denote modeled components that step their state forward in time, while symbols without boundaries denote data. Gray arrows represent coupling between components.
  }
  \label{fig:physics-vs-ai}
\end{figure}

Historically, physics-based Earth system models have been built of individual components~\citep{flato2011earth,danabasoglu2020cesm2}. The atmosphere component contains tendency equations for processes in the atmosphere, the ocean component contains tendency equations for the processes in the ocean, the land component contains tendency equations for the processes in the land, etc. Once each component is built, they are coupled together to create what we refer to as Earth system models today (\citealp{flato2011earth}; \cref{fig:physics-vs-ai}).

In recent years, developers of artificial intelligence (AI) weather and climate emulators have largely adopted a similar building and naming structure. However, the components of AI emulators are not defined by their internal tendency equations (since they are data-driven), but instead are defined by what they output or generate. For example, an AI emulator that predicts atmospheric variables is often called an ``AI atmosphere emulator''~\citep[e.g.,][]{antonio2026ace2nemo}, and an AI emulator that predicts oceanic variables is often called an ``AI ocean emulator''~\citep[e.g.,][]{dheeshjith2025samudra}.  However, this similar naming obscures fundamental differences between what their components represent. While physics-based models build and then couple their components together, AI emulators are trained on a coupled record, splitting out specific fields to train specific components and then potentially coupling them again (e.g., \citealp{duncan2026samudrace,antonio2026ace2nemo}). Crucially, AI emulators of the atmosphere are not trained on atmosphere-only data, but are instead trained on atmospheric data that also contains imprints of the rest of the Earth system (e.g., ocean, land, sea ice; \cref{fig:physics-vs-ai}). Thus, regardless of whether oceanic fields are explicitly incorporated into the training data or not, the ocean is imprinted on the atmospheric data. The question is what an emulator trained on a single component has learned about the influence of the other components of the Earth system, and what the implications are for forecasting and the use of these emulators for science.

The closest prior work we are aware of in Earth science is \citet{falasca2025probing}, which argues that an emulator's skill on stationary statistics does not ensure a correct response to perturbations. Their study evaluates emulators with linear response theory and shows that when only part of the state is observed, the unobserved variables can act as memory, and the emulated response depends on which variables are modeled and on how the unobserved processes are parameterized. We highlight similar behaviour here. \citet{falasca2025probing} does not, however, examine how coupling between components in the training data shapes how and what an emulator learns.

Here, we diagnose how emulators behave given the imprinting of information from one component onto another in the training data. We explore this in the two-component Lorenz-96 system, a system that is simple enough that we may compute the correct causal relationships exactly, but complex enough to exhibit coupling and chaotic behaviour as in the real Earth system~\citep{lorenz1996predictability}. We show that emulators trained on the coupled Lorenz-96 system are unable to learn the correct causal sensitivity between the different components, and that this causal collapse is expected and well-supported by the causal inference and machine learning literature. We further demonstrate that the collapse originates in the training data, is not specific to Lorenz-96, and cannot be overcome using alternative architectures or training choices without outside information.

\section{Methods}
\label{sec:methods}

\subsection{Lorenz-96}
\label{sec:l96}

We focus on the two-component Lorenz-96 system to expose the underlying behaviour and causes of emulator causal collapse due to component imprinting. However, we stress that while the exact quantities and behaviour could be studied ad nauseam in this simple system, they are not the point. The focus here is demonstrating the challenges and underlying causes when training autoregressive AI emulators on coupled data. We expect these challenges to persist in more realistic systems and models, and so our main goal is to draw attention to the variety of potential implications causal collapse may have for present-day, state-of-the-art Earth system emulators.

Following Lorenz-96~\citep{lorenz1996predictability}, we define a slow $X_k$ and fast variable $y_{j,k}$ that evolve according to the following,
\begin{align}
  \frac{dX_k}{dt} &= -X_{k-1}\left(X_{k-2} - X_{k+1}\right) - X_k + F - \frac{hc}{b}\sum_{j=0}^{J-1} y_{j,k}, \label{eq:l96_x}\\
  \frac{dy_{j,k}}{dt} &= -cb\,y_{j+1,k}\left(y_{j+2,k} - y_{j-1,k}\right) - c\,y_{j,k} + \frac{hc}{b} X_k, \label{eq:l96_y}
\end{align}
with $k = 0, \dots, K-1$ and $j = 0, \dots, J-1$.
The slow variables are periodic in $k$, and the fast variables form one periodic ring of $KJ$ points, so that $y_{J,k} = y_{0,k+1}$ and $y_{-1,k} = y_{J-1,k-1}$.
We use $K = 8$, $J = 32$, $h = 1$, $b = 10$, $c = 10$ and $F = 20$.
The equations are integrated with a fourth-order Runge--Kutta scheme with a step of 0.001 model time units (MTU), and the emulator step is $\Delta = 0.005$ MTU, except in \cref{fig:timescale-view}a (\cref{sec:supp_timescale}), where we modify $h$, $b$, $c$ and both steps. Breaking from Lorenz-96, where they suggest that $X$ represents synoptic-scale weather and $y$ the faster convective-scale processes, we instead loosely adopt the analogy of the slow ocean for $X$ and the fast atmosphere for $y$ but keep the parameters near standard values~\citep[e.g.,][]{lorenz1996predictability,wilks2005effects,arnold2013stochastic}. We have repeated the results of this paper using a longer separation of timescales between $X$ and $Y$ and find the conclusions are robust (\cref{sec:supp_timescale}).

\begin{figure}[tbp]
  \centering
  \includegraphics[width=\textwidth]{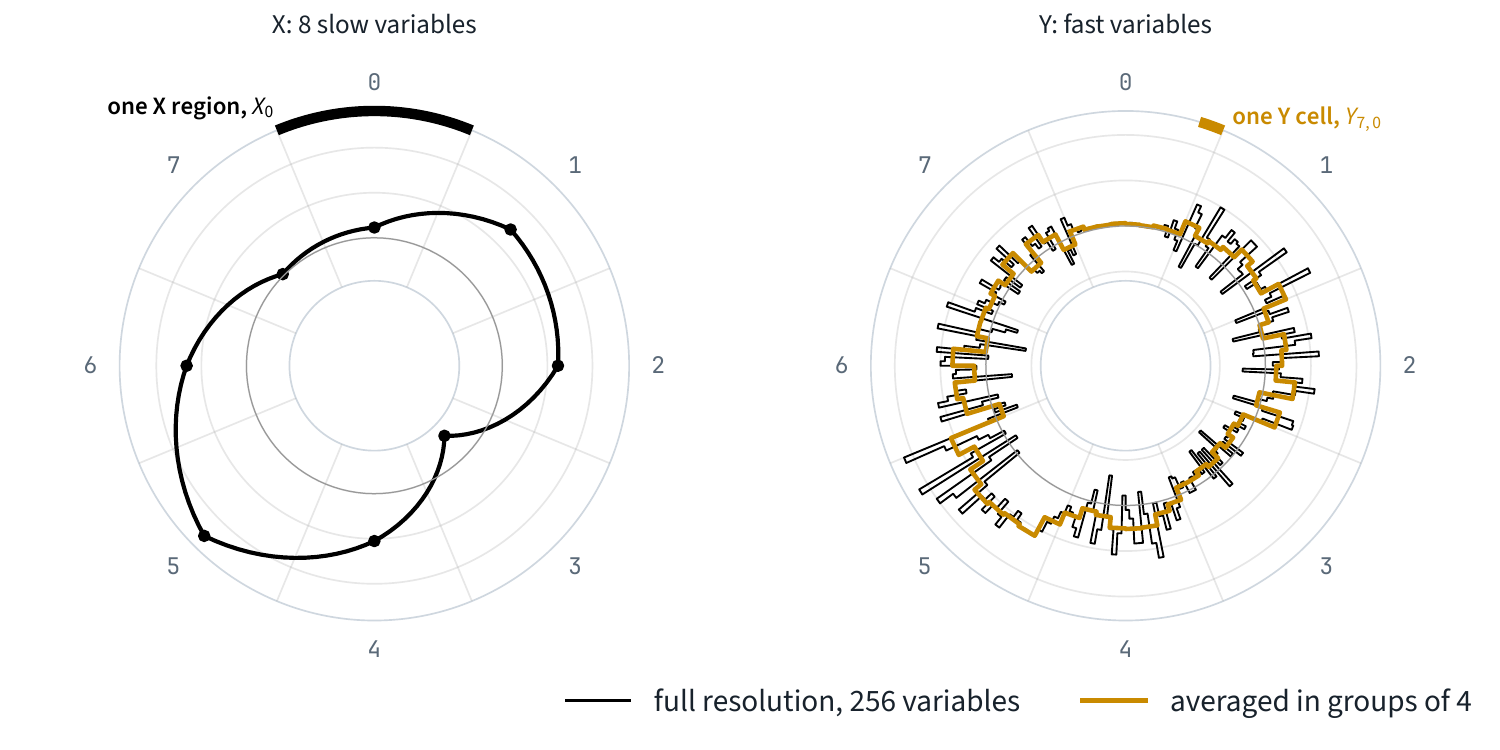}
  \caption{%
    One specific sample of the Lorenz-96 output for the slow variable $X$, and the fast variable $y$ drawn around a continuous ring. The coarse-grained $Y$ variable is shown in gold, and is computed as the average of the 4 neighboring $y$ variables (\cref{sec:supp_emulator}). The radius denotes the amplitude of each variable.
  }
  \label{fig:lorenz96}
\end{figure}

The resulting dataset from integrating \cref{eq:l96_x,eq:l96_y} forward produces our standard record. However, in the real world, we are rarely privy to the exact data at all possible scales, and thus, the standard experiment used throughout this work coarse-grains $y$ to capture our inability to perfectly measure the atmospheric state. Specifically, we average consecutive $y$ values in groups of 4 to create a coarse-grained $Y_{p,k}$ (\cref{eq:cell_mean}; \cref{fig:lorenz96}). We also perform many experiments without coarse-graining, as will be discussed.

We create a set of Lorenz-96 records that are used for training, validation, testing and reference (\cref{tab:records}). Unless otherwise stated, the training set is one continuous Lorenz-96 record of length 12,000 emulator steps, validation is 1,200 emulator steps and testing is 200,000 emulator steps.

\subsection{Autoregressive emulator design}
\label{sec:ar_design}

\begin{figure}[tbp]
  \centering
  \includegraphics[width=0.55\textwidth]{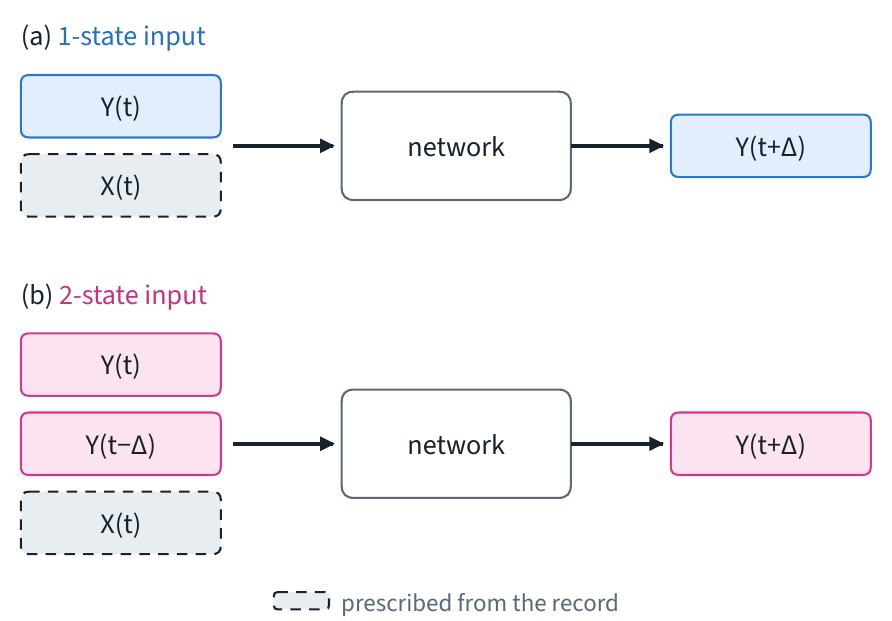}
  \caption{%
    The 1-state and 2-state autoregressive emulator setups where the slow variable $X$ is prescribed from an earlier Lorenz-96 record (and thus not predicted). The emulator takes $X$ and either the current state of \{$Y(t)$\} (1-state input; a) or the current and most recent states \{$Y(t), Y(t-\Delta)$\} (2-state input; b) as inputs and predicts the next state $Y(t+\Delta)$ (\cref{sec:supp_standard_training}).
  }
  \label{fig:inputs}
\end{figure}

The standard emulator in this work follows a typical design, whereby the current states of $Y(t)$ and $X(t)$ are fed as inputs into a neural network which then predicts $Y(t+\Delta)$ at the next step (\cref{fig:inputs}a). We refer to this setup as the 1-state input design to distinguish it from a second design where the most recent past state of $Y(t-\Delta)$ is also fed as an input, called the 2-state input design (\cref{fig:inputs}b). We explore both the 1-state and 2-state input designs as both are common in present weather and climate emulators. For example, FourCastNetv2~\citep{bonev2023sfno} and the Ai2 Climate Emulator (ACE2;~\citealp{wattmeyer2025ace2}) use a 1-state input approach, while GraphCast~\citep{lam2023graphcast}, FuXi~\citep{chen2023fuxi} and AIFS~\citep{lang2024aifs} use a 2-state.

For our standard setup shown in \cref{fig:inputs}, $X(t)$ is prescribed and is taken from a long Lorenz-96 record, rather than predicted. This setup is akin to how many current AI emulators are rolled out, where sea-surface temperatures (SSTs) are specified as boundary forcing. In this design, $Y$ does not feed back on $X$; however, we will explore a variety of rollout approaches that include coupling and full system emulation in \cref{sec:coupled}.

The standard emulator is a one-dimensional convolutional neural network that operates on the ring of 64 coarse-grained $Y$ cells, where each cell is also given the $X$ of its region, and sees the neighboring regions through its convolutions. It is trained to minimize the mean squared error of the one-step change in $Y$, with early stopping on the validation record. That is, the emulator predicts the change in $Y$ from $t$ to $t+\Delta$, and this change is then added to $Y(t)$ to produce the next full state (\cref{eq:emulator}). Full details of the architecture and training are given in \cref{sec:supp_standard_training}. We also test whether our results hold for other sizes of the convolutional network and for transformer and Fourier neural operator (FNO) architectures (\cref{fig:arch_R}; \cref{sec:supp_transformer,sec:supp_fno}). We also design additional architectures for specific experiments, namely a network with a separate branch for $X$ (\cref{sec:supp_branch}), a joint network that predicts both $X$ and $Y$ (\cref{sec:supp_joint}), and an FNO that emulates $X$ in the coupled runs (\cref{sec:supp_coupled}).

Unless stated otherwise, all metrics reported here are the mean over the results from three emulators that differ only in their random seeds, which set the initial weights and the batch order. Whiskers and shading in figures denote the full seed range.

\subsection{Sensitivity}
\label{sec:sens_metric}
The emulator sensitivity $\hat{S}$ is defined as the derivative of the emulator's predicted region-mean $\bar{Y}$ one emulator step $\Delta$ later with respect to the same region's $X$, with the $Y$ inputs held fixed,
\begin{equation}
  \hat{S} = \left\langle \frac{\partial \hat{\bar{Y}}_k(t+\Delta)}{\partial X_k(t)} \right\rangle,
  \label{eq:sens_e}
\end{equation}
where $\langle\cdot\rangle$ denotes the average over the samples and $K$ regions (\cref{sec:supp_sensitivity}). Because $\hat{S}$ is the response of the predicted $Y$ to an intervention on $X$ alone, it measures the causal influence of $X$ on $Y$ rather than their correlation~\citep{pearl2009causality}.

The true sensitivity $S^{*}$ is the one-step response of the region-mean $\bar{Y}$ to the same region's $X$ under the exact equations. From the forcing term of \cref{eq:l96_y}, to first order in $\Delta$, a unit change in $X_k$ changes $\bar{Y}$ by $\Delta\,hc/b = 0.005$ over one emulator step. However, the fast advection and damping act on $y$ in the first one-step as well. Taking this into account, $S^{*} = 0.00485$ $Y$ units per $X$ unit (\cref{sec:supp_sensitivity}) and it is this value we use as truth to compare to.

The sensitivity retained, in percent, is
\begin{equation}
  \mathcal{R} = 100\ \times \frac{\hat{S}}{S^{*}},
  \label{eq:retained}
\end{equation}
such that $\mathcal{R} < 100\%$ indicates a loss of causal sensitivity of $Y$ to $X$, which we term causal collapse.

\subsection{Modified training records}
\label{sec:data_exps}

In addition to our standard Lorenz-96 training record described in \cref{sec:l96}, we use two additional training datasets. The first is a training record without feedback from $Y$ to $X$ (AMIP-style; \cref{sec:supp_no_feedback}) whereby we take $X$ from the standard Lorenz-96 training record and couple it to \cref{eq:l96_y} without a feedback from $Y$ to $X$. This training record represents training on output from an Atmospheric Model Intercomparison Project (AMIP)~\citep{gates1992amip} climate model simulation.

We additionally create a highly unrealistic dataset specifically for training the emulator in an attempt to recover the correct causal sensitivity. Specifically, we split the $X$ states of the standard Lorenz-96 record into consecutive blocks of length $B$ emulator steps (\cref{fig:shuffled}). We then shuffle these blocks randomly and use this random progression of $X$ states to force (\cref{eq:l96_y}; see \cref{sec:supp_shuffled} for additional details). Like the AMIP-style training data described in the previous paragraph, there is thus no feedback from $Y$ to $X$. However, as we will show, this approach also removes the imprinting of $X$ information onto $Y$ beyond block length $B$ and allows the emulator to largely learn the correct sensitivity. We set $B=1$ for the results reported here. As will be discussed, this shuffled-$X$ record only works because we must re-run the Lorenz-96 simulation to create new training data. This approach will not work on the observed record (e.g., ERA5; \citealp{hersbach2020era5}) as we cannot re-run history under shuffled conditions.

\section{Results}
\label{sec:results}

\subsection{Basic emulator diagnostics}
\label{sec:basic_diags}

\begin{figure}[tbp]
  \centering
  \includegraphics[width=\textwidth]{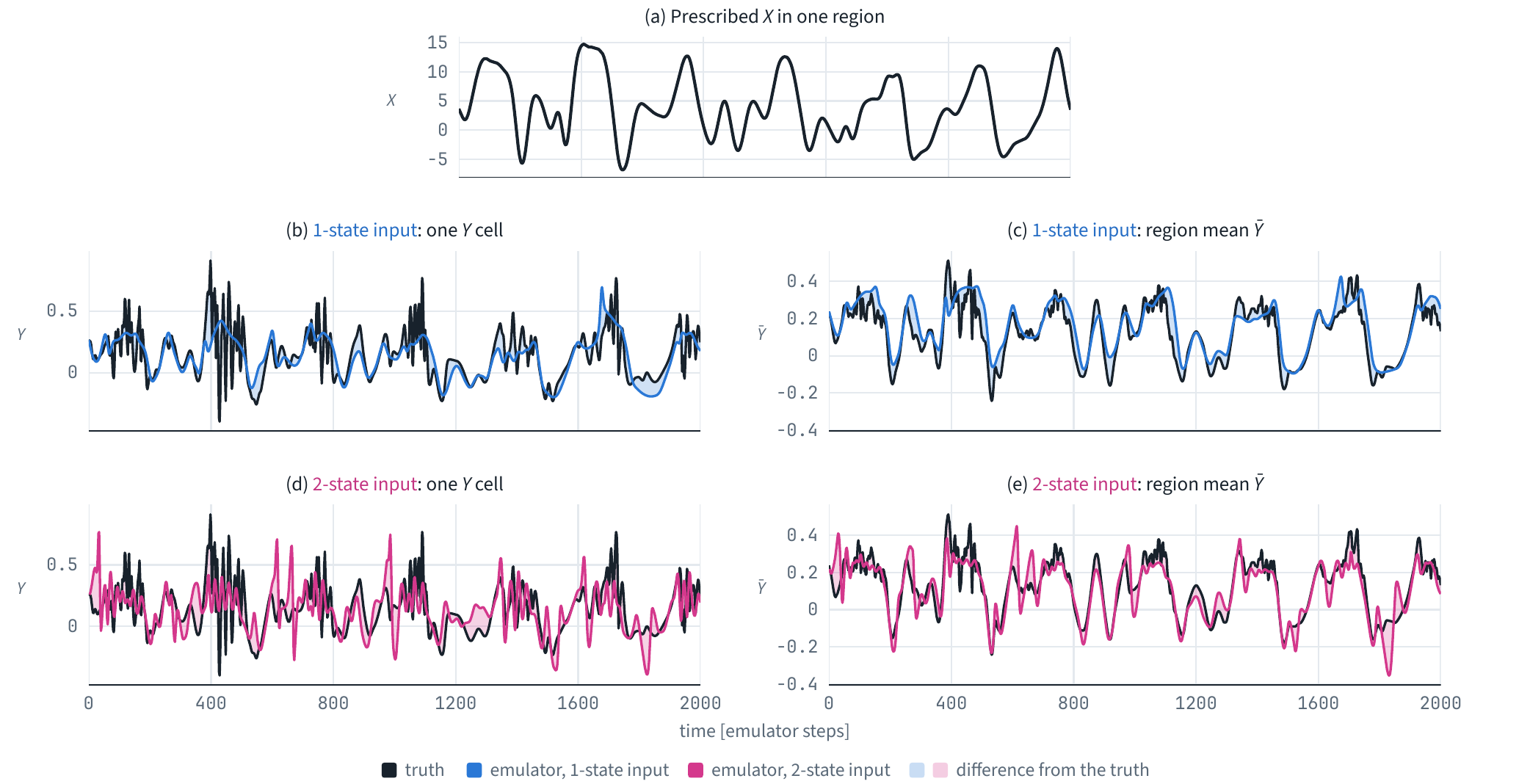}
  \caption{%
    (a) Example evolution of prescribed $X_0$ (region 0). (b--e) The true $Y$ response in one cell and the region 0 mean $\bar{Y}$ response in black, and emulator rollouts in colors for the coarsened standard emulators. Only one seed is shown for each emulator setup, and deviations of the emulator rollouts from the truth are shaded.%
  }
  \label{fig:timeseries}
\end{figure}

\cref{fig:timeseries} shows example snapshots of 1-state and 2-state emulator multi-step rollouts given a prescribed-$X$ trajectory from the out-of-sample reference record (\cref{sec:supp_records}). As expected, the low-frequency variability of $Y$, whether in one cell or the region mean, is largely dictated by $X$. At higher frequencies, we do not expect the emulator to perfectly track reality given the chaotic nature of the system. However, we note that the 2-state emulator exhibits more high-frequency variance than the 1-state emulator. Because each coarse cell averages over the fine-scale $y$, the coarse $Y$ alone cannot exactly determine its next step. The extra input for the 2-state emulator partly recovers this hidden fine-scale state \citep{takens1981detecting,chorin2002optimal}, so the 2-state emulator's predictions are less smoothed toward the conditional mean.

\begin{figure}[tbp]
  \centering
  \includegraphics[width=\textwidth]{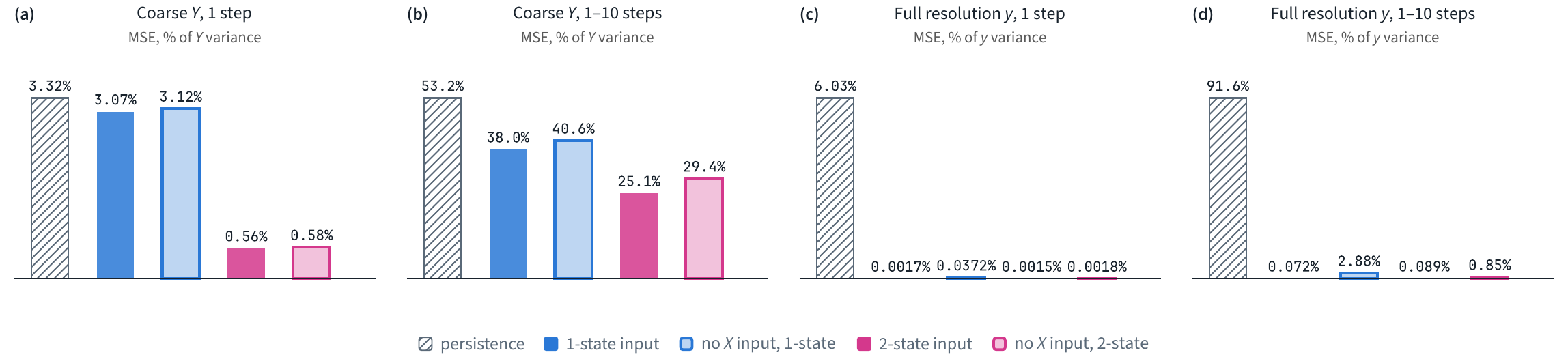}
  \caption{%
    Seed-mean mean squared error (MSE), as a percentage of the variance of $Y$ or $y$, of the 1-state and 2-state prescribed-$X$ emulators trained on coarse-grained data $Y$ and on full-resolution data $y$. Also included are emulators trained with no-$X$ input at all. The one-step MSE as well as the MSE averaged over the first 10 rollout steps are compared to a persistence baseline (\cref{sec:supp_rmse}). Emulator MSE is averaged over 3 separate emulators that differ in seed only.%
  }
  \label{fig:skill}
\end{figure}

The 1-state and 2-state emulators exhibit skill beyond the persistence baseline (\cref{fig:skill}a,c). This skill extends across the first 10 rollout steps (\cref{fig:skill}b,d), demonstrating that the emulators are learning information about the dynamics of the Lorenz-96 system. As has been reported in current AI weather emulators, adding the history of $Y$ as an additional input in the 2-state emulator can reduce the error~\citep{lam2023graphcast}, and we also find a substantial decrease in one-step error between the 2-state and 1-state. For the full-resolution emulators, the errors are extremely small (\cref{fig:skill}c,d) since the emulator is provided nearly all of the necessary information to predict the next deterministic step.

For comparison, \cref{fig:skill} also shows results from an emulator trained with no-$X$ input at all (light shading; see also \cref{fig:setups}a for a schematic). Perhaps surprisingly given the strong dependence of $Y$ on $X$ (\cref{fig:timeseries}; \cref{eq:l96_x,eq:l96_y}), the error without $X$ is very similar to when $X$ is included (\cref{fig:skill}a,b). As we will show, this is largely because much of the information contained in $X$ is also already imprinted on $Y$.

\begin{figure}[tbp]
  \centering
  \includegraphics[width=0.75\textwidth]{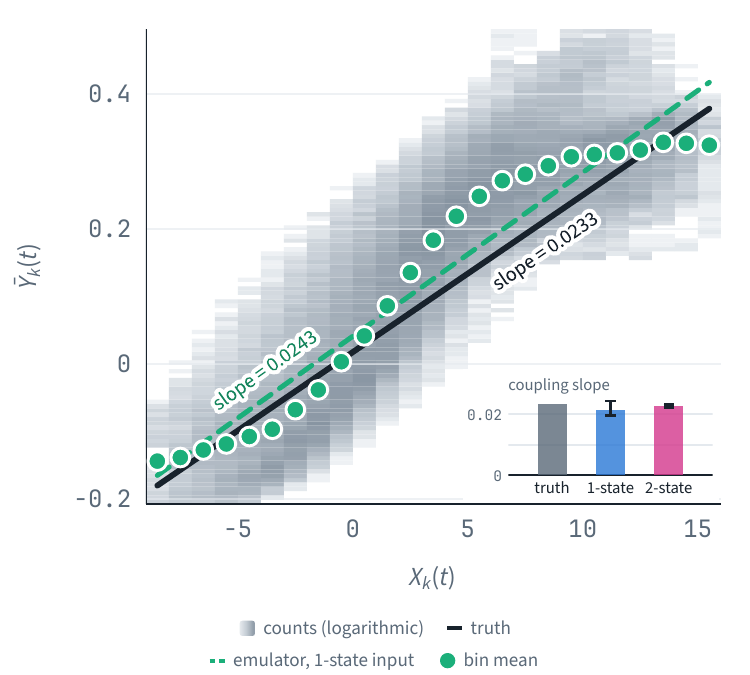}
  \caption{%
    2D histogram (in counts; logarithmic shading) of $\bar{Y}$ and its respective $X$ for a single seed of the coarse, 1-state emulator. The best-fit line for the Lorenz-96 is shown in black, and the best-fit of the emulator's mean in each $X$ bin is shown in green. (inset) Seed-mean coupling slope for the prescribed-$X$ emulators (\cref{sec:supp_slope}).
  }
  \label{fig:slope}
\end{figure}

As a first look at the potential relationship between $X$ and $Y$ in the emulator rollouts, we plot a 2D histogram of the counts of $\bar{Y}$ against its respective $X$ throughout rollout (\cref{fig:slope}). The positive relationship is a result of the forcing of $y$ by $X$ in \cref{eq:l96_y}. The slope of the best-fit line (termed ``coupling slope'') provides a measure of the strength of the relationship between the two components and is very similar to the true slope. The seed-mean coupling slopes for the 1-state and 2-state emulators are provided in the \cref{fig:slope} inset, and agree well with the truth. In fact, all emulators trained on the standard record throughout this study exhibit coupling slopes similar to the truth (\cref{fig:slope-all}).

Another common approach for evaluating climate emulator responses is compositing (or regressing) the rolled-out atmosphere on specific climate modes, for example, active El Ni\~no--Southern Oscillation (ENSO) states~\citep{wattmeyer2025ace2,henn2026aimip}. In our simplified system, this is akin to compositing $X$ and $Y$ states when $X$ is large in a specific region. \cref{fig:composites} shows the anomalous $X$ when the mean of $X_0$ and $X_1$ is in the top 20\% of the test record, a total of about 40,000 events (\cref{sec:supp_composite}). The composite $Y$ over the 20 rollout steps following each of these events exhibits elevated $Y$ that agrees with the true response. From this and \cref{fig:slope}, one might incorrectly conclude that these emulators have the correct sensitivity of $Y$ to $X$, when in fact, they do not. Both diagnostics are correlations and thus do not reflect causal influence, as we will demonstrate next.

\subsection{Causal collapse}
\label{sec:collapse}

\begin{figure}[tbp]
  \centering
  \includegraphics[width=0.9\textwidth]{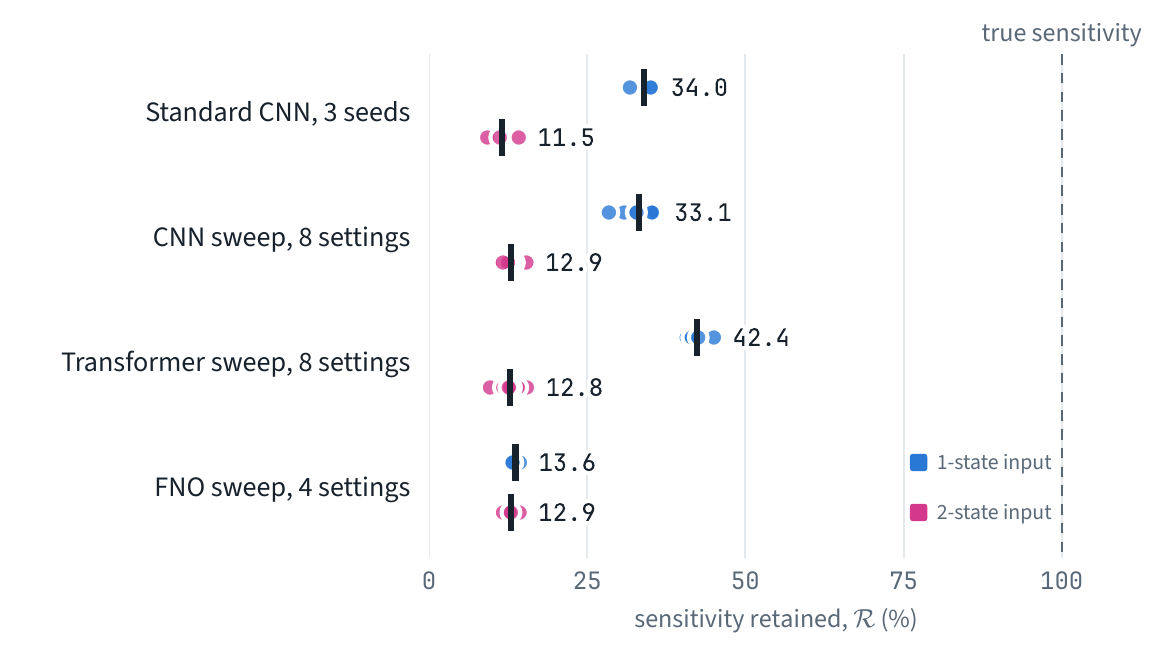}
  \caption{%
    Sensitivity retained across a range of network hyperparameters and architectures for both the 1-state and 2-state prescribed-$X$ emulators. The top row shows all three seeds (as dots) of the standard emulator used here. In the other three rows dots represent the average over 3 seeds for specific hyperparameter settings. The mean across all emulators in each row is denoted by a black bar. %
  }
  \label{fig:arch_R}
\end{figure}

Following \cref{eq:sens_e,eq:retained}, we compute the sensitivity of $Y$ to $X$ directly from the network's graph over the test record using automatic differentiation, and plot it in \cref{fig:arch_R} as the percent sensitivity retained of the truth ($\mathcal{R}$). The three seeds of our standard 1-state and 2-state emulators are shown in the first row, while the other rows show additional network architectures and hyperparameter sweeps. Every emulator exhibits extreme causal collapse, retaining less than half of the true sensitivity. 1-state emulators typically retain more than their 2-state counterparts.

\begin{figure}[tbp]
  \centering
  \includegraphics[width=0.65\textwidth]{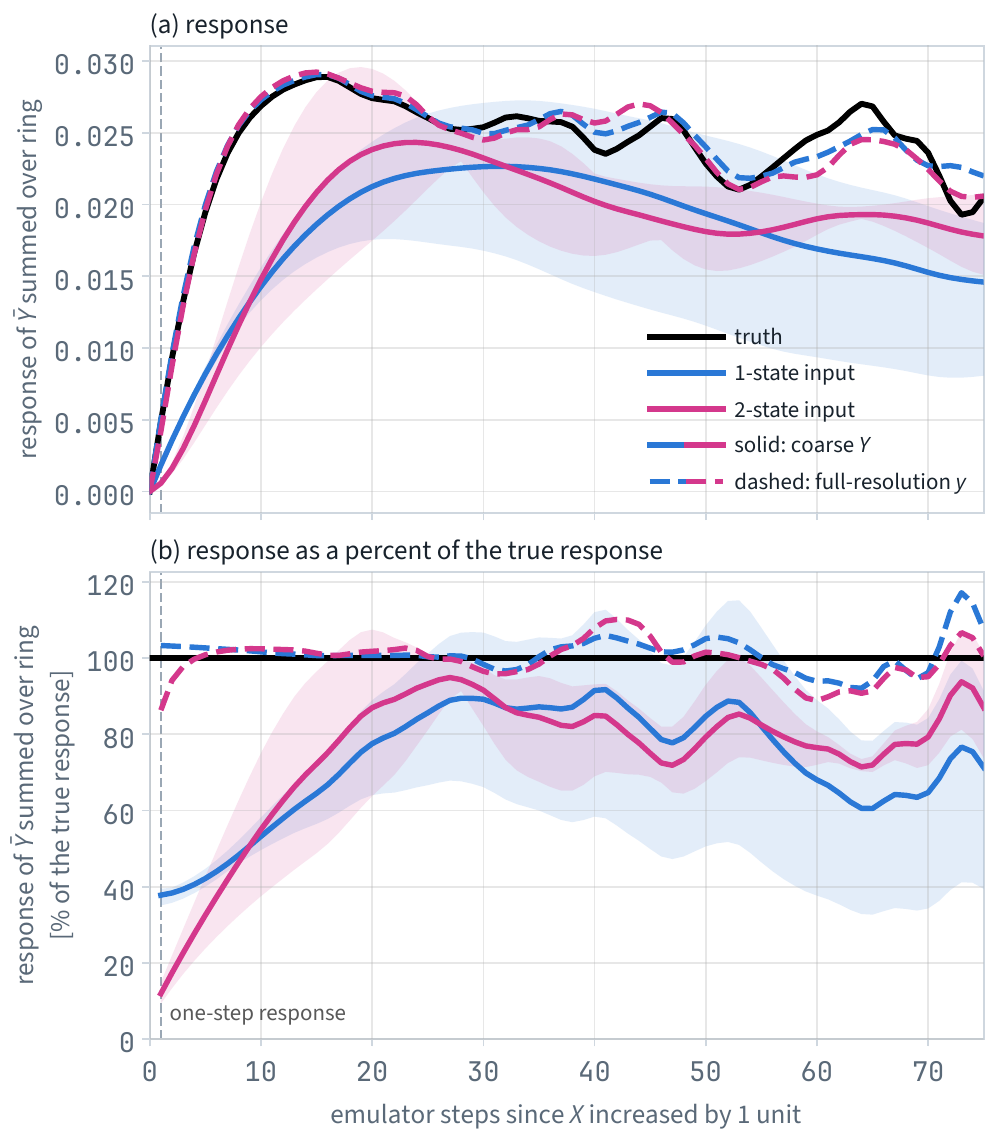}
  \caption{%
    Response of the region-mean $\bar{Y}$ summed over the ring of prescribed-$X$ emulators when $X_0$ (region 0) is raised by 1 unit and held (\cref{sec:supp_patch}). (a) shows the full evolution and (b) shows the response as a percent of the true response. Each line denotes the mean of 1000 randomly chosen start states, averaged over 3 seeds. The shading denotes the range of the 3 seeds of the coarse-$Y$ emulators.
  }
  \label{fig:perturbation}
\end{figure}

Having demonstrated that the emulator does not capture the physically appropriate sensitivity, we further demonstrate causal collapse using a Green's function analog~\citep{barsugli2002global,dong2019attributing,blochjohnson2024gfmip,vanloon2025reanalysis,wu2025ace2green}. Here, we run a simplified version of a Green's function experiment, whereby we increase $X_0$ by 1.0 unit and hold it elevated indefinitely. The standard 1-state and 2-state emulators exhibit substantial delays in their $\bar{Y}$ responses (\cref{fig:perturbation}), as well as responses with lower magnitudes than the truth. Both the delay and reduced response are manifestations of their weak sensitivity. Furthermore, these results hold for a range of perturbation amplitudes (\cref{fig:perturbation-size}). Also shown in \cref{fig:perturbation} is the response of emulators trained on the full-resolution $y$ which is a much better match to the true transient response (see also \cref{fig:overshoot}). We will discuss this in detail in \cref{sec:route2}.

\begin{figure}[tbp]
  \centering
  \includegraphics[width=0.75\textwidth]{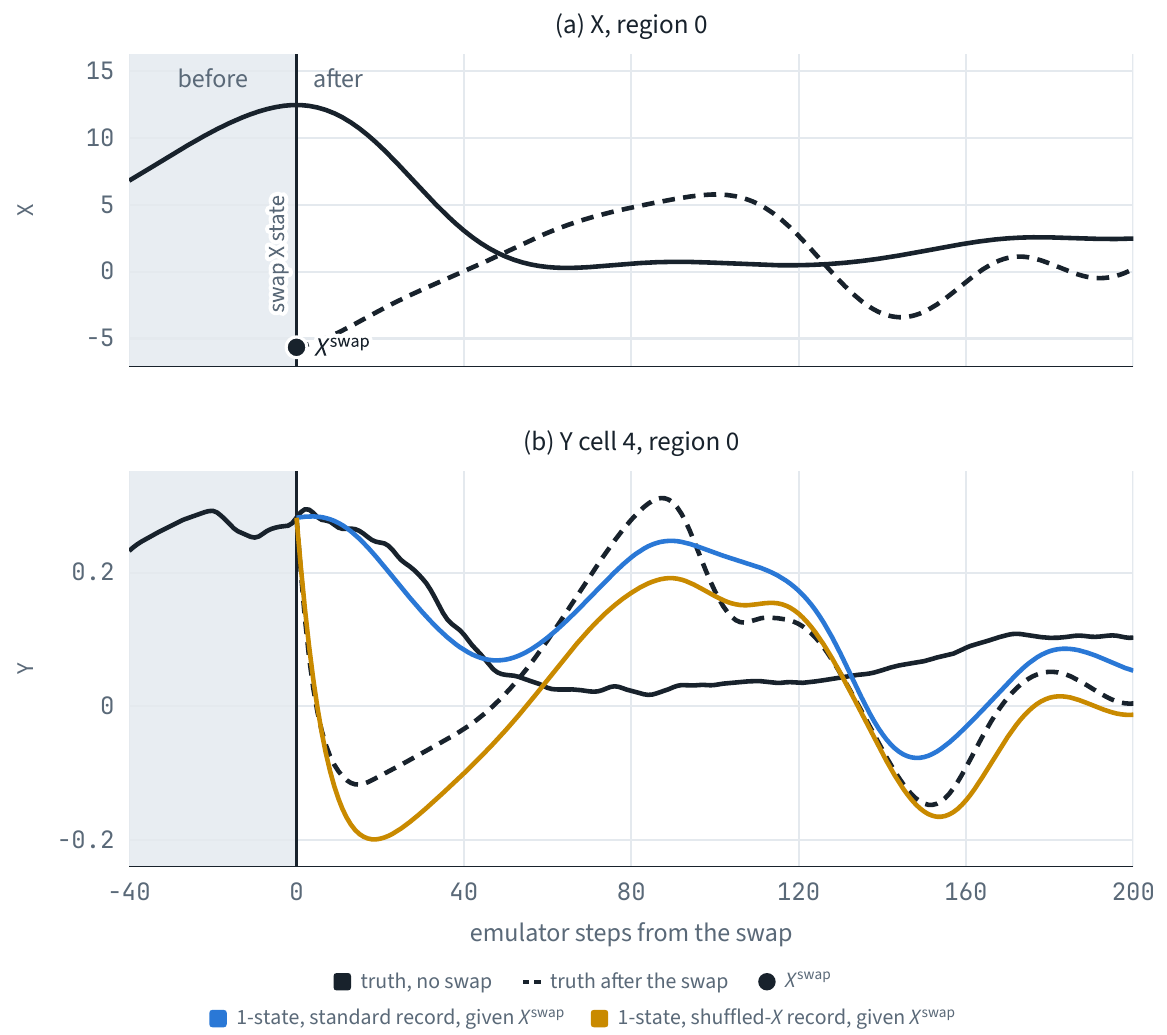}
  \caption{%
    (a) Evolution of $X_0$ (region 0) prior to and after swapping it for another state (\cref{sec:supp_swap}). (b) Evolution of $Y$ in cell 4 of region 0 for the standard prescribed-$X$, 1-state emulator and after swapping out for $X^{\mathrm{swap}}$. Results are shown for both the standard emulator and the emulator trained on the shuffled-$X$ record. All curves denote means over 492 initialization states where $X_0>10$ and each state is at least 200 steps from the others. Lines show the means across all 3 seeds. %
  }
  \label{fig:swap}
\end{figure}

To further probe the delayed response in the Green's function experiments, we run an additional experiment where we swap out the entire $X$ state for another of a different magnitude and watch how the resulting $Y$ trajectory adjusts (\cref{sec:supp_swap}). More specifically, we identify 492 unique initialization states where $X_0>10$ and at the next step swap it out with a new trajectory $X^{\mathrm{swap}}$ (\cref{fig:swap}a). The true evolution of $\bar{Y}$ under the original and the swapped trajectories differs substantially, as expected (\cref{fig:swap}a). However, the 1-state emulator rollout does not immediately respond to the swap, and instead, continues to follow the original $\bar{Y}$ trajectory as though $X$ was never modified. It isn't until about 50 emulator steps that $\bar{Y}$ begins to follow the expected response, indicative of the delay observed in \cref{fig:perturbation}. As will be discussed in \cref{sec:fix}, an emulator trained on a shuffled-$X$ record exhibits an immediate response in $\bar{Y}$ (gold line).

\subsection{Interventions that do not fix the problem}
\label{sec:interventions}

Given the reduced sensitivity of $Y$ to $X$, we attempt a variety of fixes that one might expect to raise the retained sensitivity. \Cref{tab:interventions} reports the sensitivity retained for six such interventions: training with more data, training on a record without feedbacks, providing a separate branch in the network for $X$, building a joint network that also predicts $X$, modifying the input $X$ to only contain unique information not already explained by the $Y$ inputs, and weighting the loss toward samples where $X$ is unusual given $Y$. However, none of them fix the problem because in all six, the emulator is still trained on a record in which $X$ is imprinted onto $Y$.

\begin{table}[htbp]
  \centering
  \small
  \caption{%
    Seed-mean sensitivity retained ($\mathcal{R}$) for the standard 1-state and 2-state emulators trained on coarse-grained $Y$, as well as six proposed interventions. Parentheses denote the full range across the 3 seeds for each setup. Details on each intervention are provided in \cref{sec:supp_training}.
  }
  \label{tab:interventions}
  \begin{tabular}{lcc}
    \toprule
    & \multicolumn{2}{c}{sensitivity retained, $\mathcal{R}$ (\%)} \\
    \cmidrule(lr){2-3}
    Intervention on the training or the network & 1-state input & 2-state input \\
    \midrule
    None (standard emulator) & 34.0 (31.7, 35.2) & 11.5 (9.2, 14.2) \\
    \midrule
    Training record 17 times longer (\cref{sec:supp_standard_training}) & 37.1 (36.6, 37.4) & 12.7 (11.7, 13.2) \\
    \addlinespace[1.2ex]
    Training record without feedback from $Y$ to $X$ (AMIP-style; \cref{sec:supp_no_feedback}) & 33.6 (31.7, 36.1) & 13.3 (12.0, 15.8) \\
    \addlinespace[1.2ex]
    Separate network branch for $X$ (\cref{sec:supp_branch}) & 43.1 (39.6, 45.8) & 13.1 (12.6, 13.9) \\
    \addlinespace[1.2ex]
    Single network that predicts both $X$ and $Y$ (joint network; \cref{sec:supp_joint}) & 26.1 (23.6, 28.7) & -- \\
    \addlinespace[1.2ex]
    $X$ input replaced by the part of $X$ not predictable from the other inputs (\cref{sec:supp_residual}) & 35.6 (33.0, 37.9) & 12.0 (9.8, 15.8) \\
    \addlinespace[1.2ex]
    Loss weighted toward samples where $X$ is unusual given $Y$ (\cref{sec:supp_reweight}) & 31.7 (30.7, 33.4) & 15.1 (11.8, 17.9) \\
    \bottomrule
  \end{tabular}
\end{table}

\begin{figure}[tbp]
  \centering
  \includegraphics[width=0.65\textwidth]{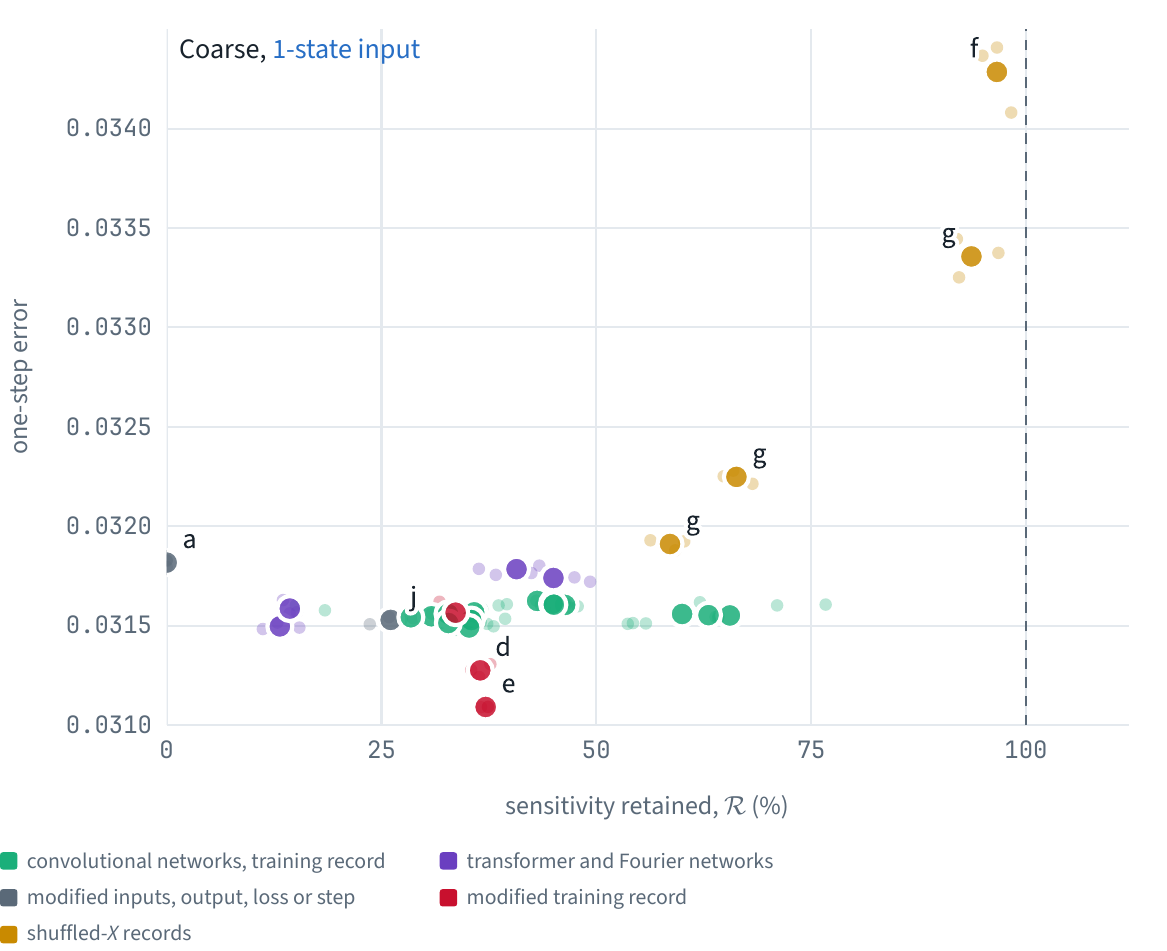}
  \caption{%
    One-step error (RMSE) vs the sensitivity retained ($\mathcal{R}$) for a variety of 1-state emulator setups and training records. Large dots denote the mean over seeds of the same network type, which are denoted as light colored circles. Green: the standard emulator, other sizes and designs of the convolutional network, and other starting weights, learning rates (LR) and warm-up (17 emulators). Purple: the lowest and highest sensitivity settings of the transformer and of the FNO networks. Gray a: no $X$ input. Gray j: the joint network, which also predicts $X$. Red, unlabeled: training record with no feedback from $Y$ to $X$. Red d and e: 5 and 17 times more training data. Gold: shuffled-$X$ records, f shuffled in blocks of length 1 (\cref{fig:restore}) and g shuffled in blocks of 40, 20 and 5 steps. The full-resolution emulators are shown in \cref{fig:error-vs-sensitivity-fullres}.
  }
  \label{fig:error-vs-sensitivity}
\end{figure}

As will be further explained in \cref{sec:why}, the reduced sensitivity is not a reflection of the emulator's ability to predict the next time step. In fact, all coarsened emulators trained on the standard Lorenz-96 record have similar one-step errors while exhibiting a range of retained sensitivities (\cref{fig:error-vs-sensitivity}). It is only the emulators trained on the shuffled-$X$ record (gold points in \cref{fig:error-vs-sensitivity}) that have slightly elevated one-step errors but improved $\mathcal{R}$.

\subsection{Mechanisms of causal collapse}
\label{sec:why}

We have demonstrated causal collapse across a range of emulator designs that is not a reflection of their one-step errors. The six interventions in \cref{tab:interventions} do not fix the problem. For the remainder of this section, we will discuss the possible mechanisms for why causal collapse occurs. Both mechanisms depend on the structure of the coupled training data, not on the specifics of Lorenz-96 or the network.

\begin{figure}[tbp]
  \centering
  \includegraphics[width=\textwidth]{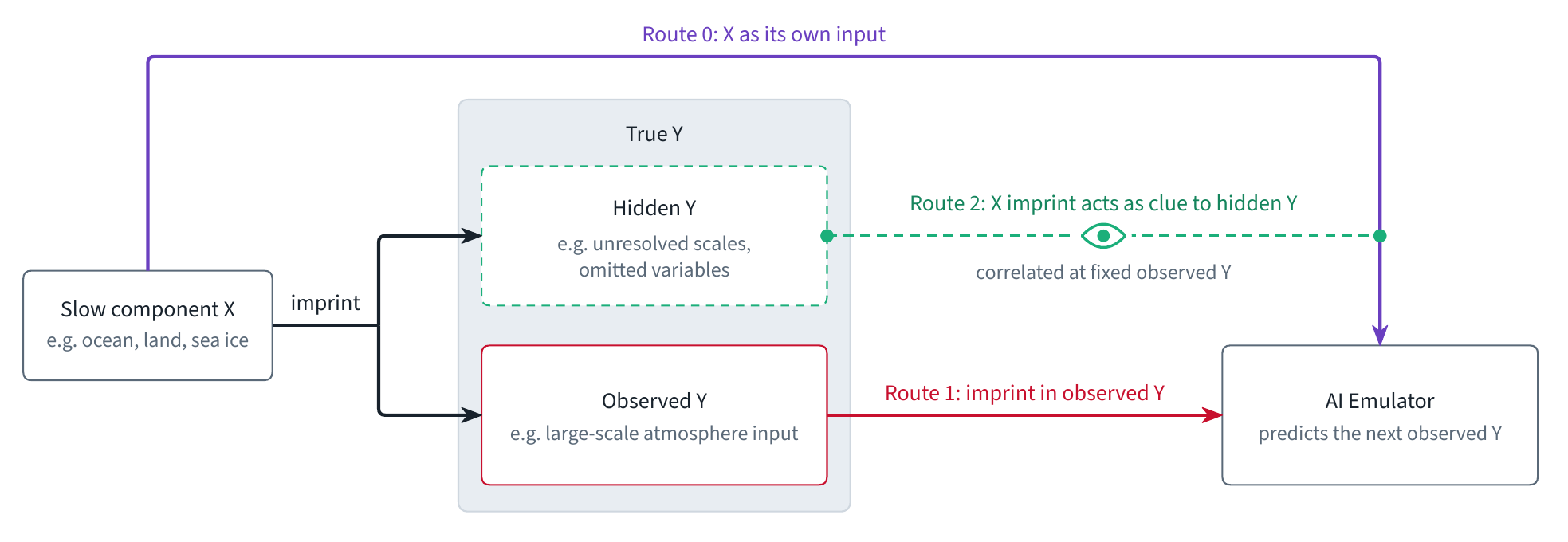}
  \caption{%
    Schematic showing the three routes by which the emulator can learn the sensitivity of $Y$ to $X$.
  }
  \label{fig:routes}
\end{figure}

\cref{fig:routes} illustrates the flow of $X$ information into the emulator, splitting it into three distinct routes for influencing the sensitivity. Route 0 represents the route by which $X$ information enters the emulator directly as an input. Routes 1 and 2 carry $X$ information that is imprinted on the $Y$ data itself, both within the observed part of $Y$ as well as the part of $Y$ that is hidden (e.g., omitted variables, subgrid processes). In the Lorenz-96 system, this hidden information is due to unresolved scales from coarsening.

For Route 1, $X$ is imprinted on $Y$ because $X$ forces $Y$ at every step (\cref{eq:l96_y}) and changes slowly, so the observed $Y$ carries the recent history of $X$. This leads to a signal-to-noise problem, where the training loss depends very little on the emulator's sensitivity. For Route 2, the imprint of $X$ on the hidden parts of $Y$ allows $X$ to act as a clue about these unresolved processes and induces a correlation that necessarily influences the learned sensitivity of $Y$ to $X$. This route ends up leading the emulator to learn the sensitivity that gives the lowest error, which is not the same as the true sensitivity. In statistical and machine-learning terms, Route 1 is a form of collinearity and causal confusion \citep{dormann2013collinearity,dehaan2019causal}, and Route 2 is a form of omitted-variable bias~\citep{box1966use}.

The following subsections discuss Routes 1 and 2 in detail, and \cref{sec:separating} uses training experiments to separate their contributions. Alternatively, readers less interested in the detailed mechanisms may skip to \cref{sec:fix}, where we explore approaches that restore the sensitivity.

\subsubsection{Route 1}
\label{sec:route1}

\begin{figure}[tbp]
  \centering
  \includegraphics[width=0.75\textwidth]{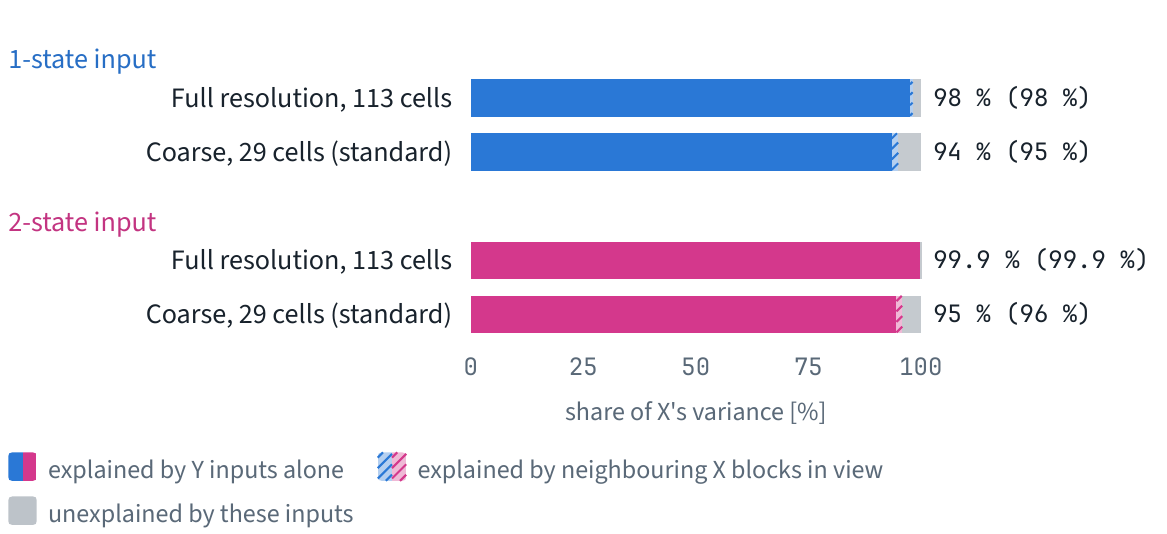}
  \caption{%
    Share of $X$'s variance explained by the other (non-$X$) inputs for each emulator. Share is computed by training a network with the emulator's architecture to predict $X(t)$ from all inputs in view of the emulator at time $t$ except its own region's $X$. Hatching and parenthetic percentages denote the contribution of neighboring $X$ regions within view of each network architecture when relevant. Bars are the means over the 3 seeds and whiskers are omitted as they are very small.
  }
  \label{fig:imprint}
\end{figure}

Route 1 of \cref{fig:routes} carries $X$ information to the emulator through $Y$ via the imprint of $X$ on the observed $Y$ data. Put another way, a portion of $Y$ varies collinearly with $X$ \citep{dormann2013collinearity} and thus, the same information is contained in both variables. We quantify the extent to which $X$ is imprinted onto $Y$ by training a neural network to directly predict $X(t)$ from the $Y(t)$ inputs at the same time, rather than forecasting it (see \cref{sec:supp_imprint}). In the Lorenz-96 system, 98\% of $X(t)$'s variance can be explained by the $y(t)$ inputs for the full-resolution 1-state emulator (\cref{fig:imprint}). For the standard coarsened 1-state emulator, this number is 94\%. The values are slightly larger for the 2-state as this network ingests even more $X$ imprint via $Y(t-\Delta)$.

The small leftover amount of unexplained $X$ variance (gray in \cref{fig:imprint}) can ultimately limit what training learns about the influence of $X$ on $Y$.
Early in training, the $Y$ inputs determine most of the next step's change through damping and advection.
The first gradient steps of a linear model tend to grow the weights in proportion to how strongly the inputs covary with the target \mbox{\citep{saxe2013exact}}.
The imprint of $X$ on $Y$ can therefore cause a significant fraction of $Y$'s sensitivity to $X$ to be learned through $Y$ instead, due to collinearity and causal confusion \citep{dormann2013collinearity, dehaan2019causal}.
After this, only the portion of $X$'s variance not imprinted on $Y$ can move the weight back into the $X$ input (a form of gradient starvation, in which a feature learned early suppresses the gradient signal for a weaker one; \mbox{\citealp{pezeshki2021gradient}}).
Whether it does so depends on the signal-to-noise ratio, where the signal is the part of the one-step error due to the unexplained part of $X$ and the noise is the rest of the one-step error.
We measure this as the extra one-step mean squared error an emulator would have if it ignored the unexplained part of $X$ entirely, expressed as a percentage of its one-step mean squared error at the end of training (\cref{tab:signal}).
For the standard 1-state coarse emulator, whose inputs leave 5\% of $X$'s variance unexplained once the neighboring regions' $X$ is included (\cref{fig:imprint}), this is at most 3\%, leaving the loss nearly flat to the retained sensitivity.

\begin{figure}[tbp]
  \centering
  \includegraphics[width=\textwidth]{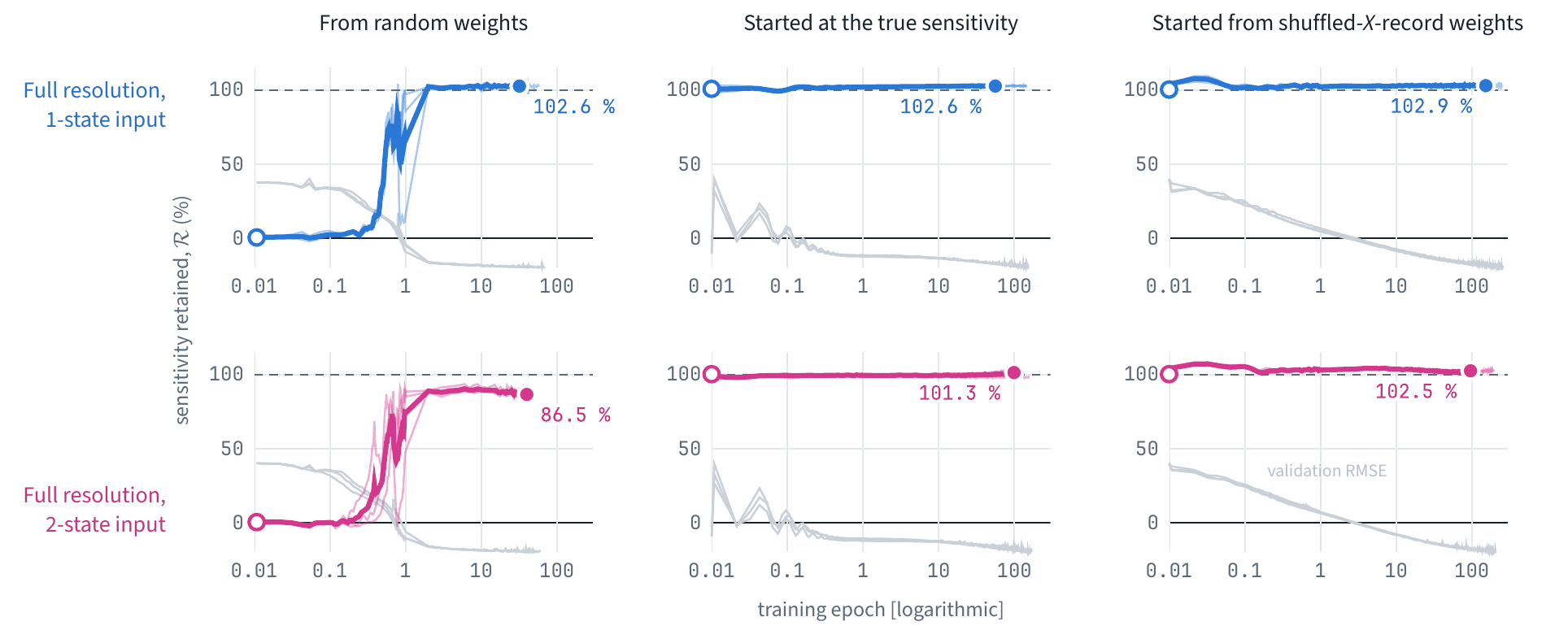}
  \caption{%
    Emulator sensitivity throughout training for a variety of prescribed-$X$ emulator setups. Columns denote different training starting weights. Thick colored lines denote the mean across the 3 seeds, which are shown in light colored lines. Light gray lines denote each seed's validation RMSE with different y-axes across panels (not shown). Closed circles are drawn at the earliest epoch reached by early stopping across seeds and the height of the circle (and its \% label) is the seed-mean sensitivity at the end of training. The dependence on learning rate is shown in \cref{fig:learning-rate}.
  }
  \label{fig:training-full}
\end{figure}

Route 1 by itself does not favor a weaker or stronger sensitivity, and so the lowest-error sensitivity, the sensitivity that minimizes the one-step mean squared error given the emulator's inputs, remains the true sensitivity.
Route 1 merely weakens the signal, which reduces the signal-to-noise ratio \citep{damour2022underspecification}.
Thus, in principle, the emulator should be able to learn the correct sensitivity if only Route 1 is present.
\Cref{fig:training-full} demonstrates this for full-resolution emulators, which have no hidden $Y$ and thus no Route 2, isolating Route 1.
The emulators are trained from random weights, started at the true sensitivity, or started from emulators pre-trained on the shuffled-$X$ record (\cref{sec:supp_standard_training}).
For the 1-state input (top row), whether the emulator starts from random weights, or starts from networks pre-trained to the correct sensitivity, the emulator finishes training with $\mathcal{R}\approx100\%$.
This is despite a 98\% imprint, because ignoring the unexplained $X$ would add 667\% to its very small one-step error (\cref{tab:signal}).
When trained from random weights, the 2-state emulator only learns 86.5\% of the true sensitivity.
This is Route 1 in action since $Y(t)$ and $Y(t-\Delta)$ together give the emulator a near copy of the forcing by $X$, leaving an unexplained $X$ signal about 13 times smaller than for the 1-state emulator (\cref{tab:signal}; \mbox{\cref{sec:supp_res_timescale}}). This is analogous to the ``copycat problem'' in imitation learning \citep{wen2020copycat}. The 2-state emulator does not lose sensitivity when started from pre-trained networks with $\mathcal{R}\approx100\%$, as expected from a flat loss.

For the interested reader, we designed two additional architectures that restrict the emulator's receptive field (termed ``view'' from now on) to only 3 $Y$ cells, and 7 $Y$ cells (i.e., enforcing locality), and those results are discussed in \cref{sec:supp_res_view}. Furthermore, in \cref{sec:supp_res_timescale} we demonstrate that the difference in timescales between $X$ and $Y$ is a sufficient condition for imprinting via Route 1, but it is not necessary. The history input in the 2-state setup is enough to learn $X$ information from the $Y$ inputs alone, even at equal timescales (see \cref{fig:imprint-timescale}).

\subsubsection{Route 2}
\label{sec:route2}

Route 2 in \cref{fig:routes} operates via the hidden tendencies of $Y$.
In our Lorenz-96 system, these come entirely from the fine-scale $y$ hidden by coarse-graining.
At fixed observed $Y$, the $X$ input offers a clue about the hidden tendencies, with larger $X(t)$ more often associated with more negative hidden tendencies (see \cref{fig:route2-schematic,fig:route2-record}).
Put another way, the forcing from $X$ is partially offset by the hidden tendencies, and to minimize loss, the emulator learns a weaker sensitivity that incorporates this effect.
Route 2 therefore sets the optimal, lowest-error sensitivity to be weaker than the true sensitivity.
The lowest-error sensitivity differs from the true sensitivity whenever $X$ carries information about the hidden tendencies, so a well-trained emulator with the lowest achievable loss will necessarily have $\mathcal{R}<100\%$.

In statistics, Route 2 is termed omitted-variable bias, whereby an input that covaries with an omitted variable inherits part of that variable's effect, so the best-fitting coefficient is not the causal one \citep{box1966use}.
The same holds in dynamical systems, whereby when part of the state is hidden, a response estimated from the observed variables differs from the true response~\citep{baldovin2020understanding,falasca2025probing}.
In Lorenz-96, the hidden tendencies decrease the lowest-error sensitivity, but in other systems they could instead increase it.
The point is that Route 2 will operate wherever hidden tendencies are correlated with $X$ at fixed observed $Y$, although the signs and magnitudes may differ.

\begin{figure}[tbp]
  \centering
  \includegraphics[width=0.6\textwidth]{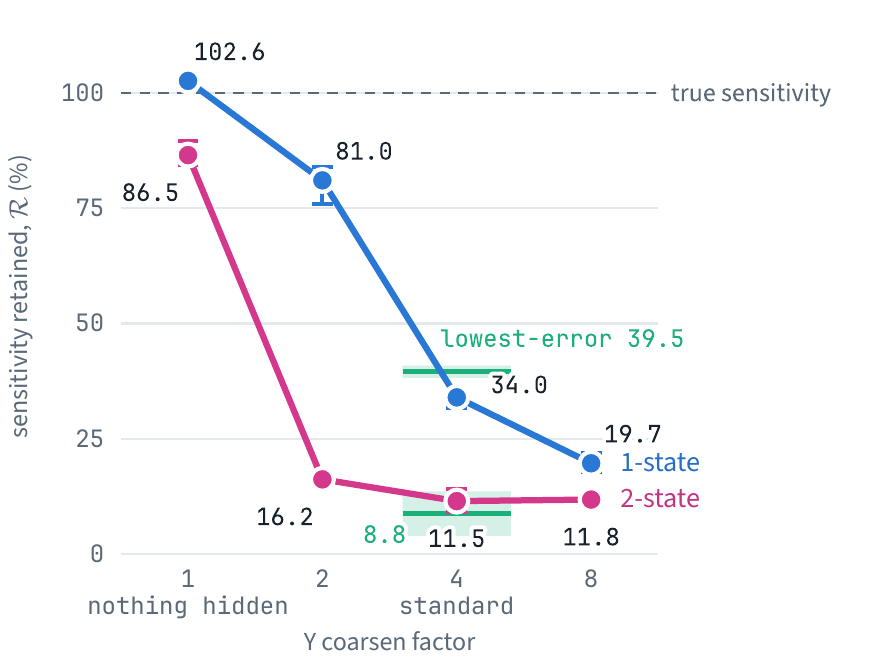}
  \caption{%
    Seed-mean sensitivity retained as a function of the $Y$ coarsening factor (number of neighboring $y$ averaged together). The standard emulator uses a coarsening factor of 4. Bars denote the range across seeds.
    Green lines denote the computed lowest-error sensitivity of the standard emulators (\cref{sec:supp_lowest_error}).%
  }
  \label{fig:view-mods}
\end{figure}

The effect of Route 2 can be most easily seen by comparing the full-resolution emulators (where nothing is hidden and thus there is no Route 2), to the standard emulators trained on coarse-grained data (\cref{fig:view-mods}).
The 1-state emulator has near-perfect sensitivity when nothing is hidden and loses sensitivity as the coarse-graining increases.
The green lines show an estimate of the lowest-error sensitivity of the standard emulators, which carries its own uncertainty (\cref{sec:supp_lowest_error}).
The emulators end near this lowest-error sensitivity, suggesting that Route 2 may be a major pathway to causal collapse in Lorenz-96 and that much of the collapse is actually optimal from a loss perspective.
Route 1 likely accounts for the gap when the learned sensitivity falls below the lowest-error estimate (e.g., 39.5\% compared to 34.0\%), and \cref{sec:supp_res_view} discusses how widening the emulator's view changes both routes.

For the interested reader, we ran additional experiments where, instead of coarse-graining, we gave the emulator every other $y$ with no averaging (\cref{sec:supp_every_other}).
This produces causal collapse for both 1-state and 2-state emulators, similar to coarse-graining (\cref{tab:every_other}).
This demonstrates that merely omitting specific variables (or subsets of variables) can have the same effect as coarse-graining.

\subsubsection{Separating the two routes}
\label{sec:separating}

\begin{figure}[tbp]
  \centering
  \includegraphics[width=\textwidth]{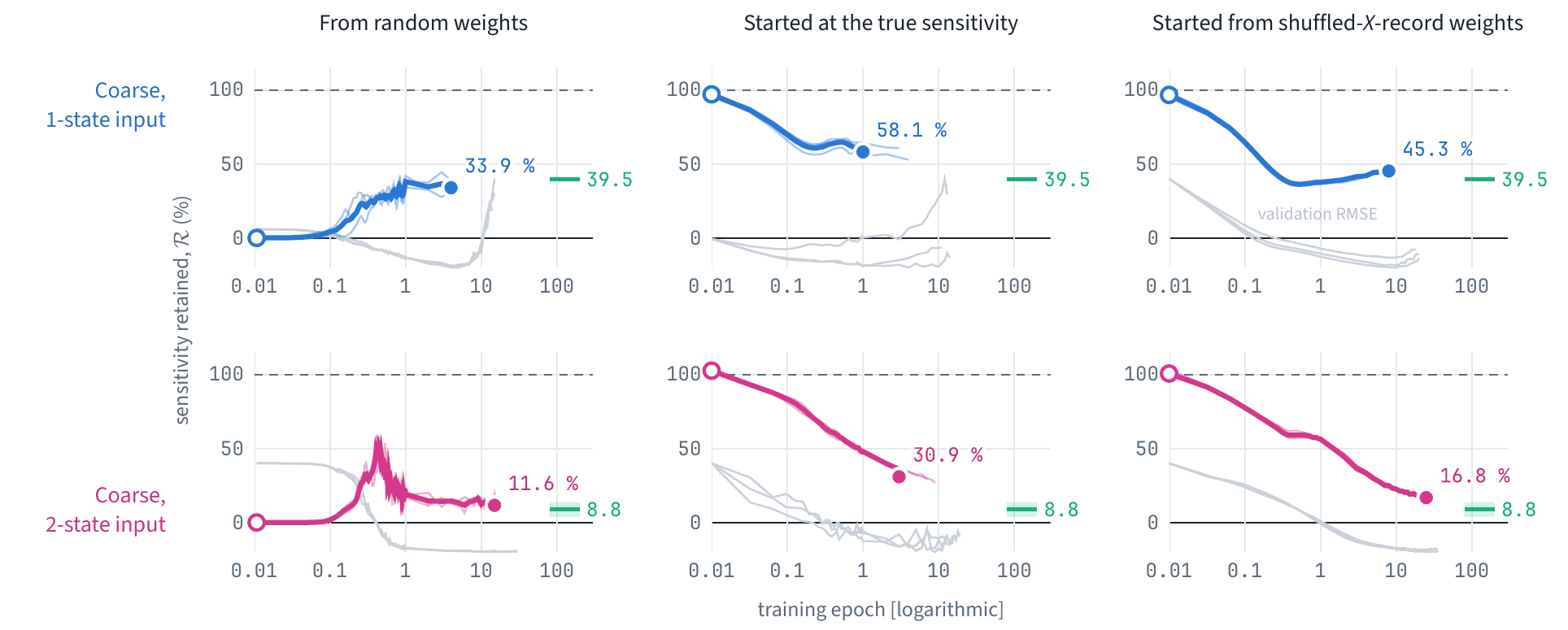}
  \caption{%
    Emulator sensitivity throughout training for a variety of prescribed-$X$ emulator setups. Columns denote different training starting weights. Thick colored lines denote the mean across the 3 seeds, which are shown in light colored lines. Light gray lines denote each seed's validation RMSE with different y-axes across panels (not shown). Closed circles are drawn at the earliest epoch reached by early stopping across seeds and the height of the circle (and its \% label) is the seed-mean sensitivity at the end of training. The dependence on learning rate is shown in \cref{fig:learning-rate}. Green lines denote the estimated lowest-error sensitivity due to Route 2.
  }
  \label{fig:training}
\end{figure}

Both Route 1 and Route 2 operate within the standard, coarse emulators and are likely to operate together in Earth system emulators as well. \Cref{fig:training} shows the training evolution of the retained sensitivity for the coarse emulators, again trained from random weights, started at the true sensitivity, or started from coarse emulators pre-trained on the shuffled-$X$ record. Starting from random weights, both 1-state and 2-state emulators stop training near their lowest-error sensitivities (green lines). The coarse 2-state emulator from random weights rises to about 50\% within the first pass through the data and then falls back toward its lowest-error sensitivity, demonstrating that failure to grow (a consequence of gradient starvation; \citealp{pezeshki2021gradient}) is not the sole cause. Comparing across columns, it is also evident that the ending sensitivity is partially determined by where the emulator starts training.

Whether an emulator started at the true sensitivity remains there can help distinguish the two routes. With hidden $Y$, the coarse 1-state emulator started at the true sensitivity falls from about 97\% to about 58\% within the first 1 to 4 epochs, as Route 2 pulls it toward the lowest-error sensitivity (\cref{fig:training}; \cref{sec:supp_res_lr}). Emulators started at the true sensitivity stop well above their lowest-error sensitivities because Route 1 causes the loss to be nearly flat and early stopping halts training first. With nothing hidden, the full-resolution 2-state emulator started at the true sensitivity drifts only slowly from its starting value to 101.3\% (\cref{fig:training-full}), because Route 1 alone leaves the loss nearly flat and gives training little reason to leave its starting position. Training the full-resolution 2-state emulator further, with a lower learning rate and longer early-stopping patience, lowers its one-step error by a factor of about 3 and overshoots the true sensitivity, reaching $\mathcal{R}=107\%$ (\cref{fig:error-vs-sensitivity-fullres}).

In the real Earth system, we expect that Route 1 may play a more substantial role than it does in the Lorenz-96 system. Even under a 1-state emulator, the 3-dimensional information and downstream advection of information within the atmosphere are additional ways that $X$ information could be imprinted on observed $Y$. However, it remains to be seen whether this is the case.

As further illustration of the roles of Routes 1 and 2, we perform an additional set of experiments where we add noise separately to the $Y$ input and the $Y$ target prior to training and keep this noise throughout validation and testing (\cref{sec:supp_noise}). The noise is meant to represent additional uncertainty within the Earth system not captured by the deterministic Lorenz-96 system. The input noise masks part of $Y$ and thus acts via Route 2, while the target noise adds noise to the loss landscape, potentially causing the training to be less sensitive to unique information via Route 1.

\begin{figure}[tbp]
  \centering
  \includegraphics[width=0.75\textwidth]{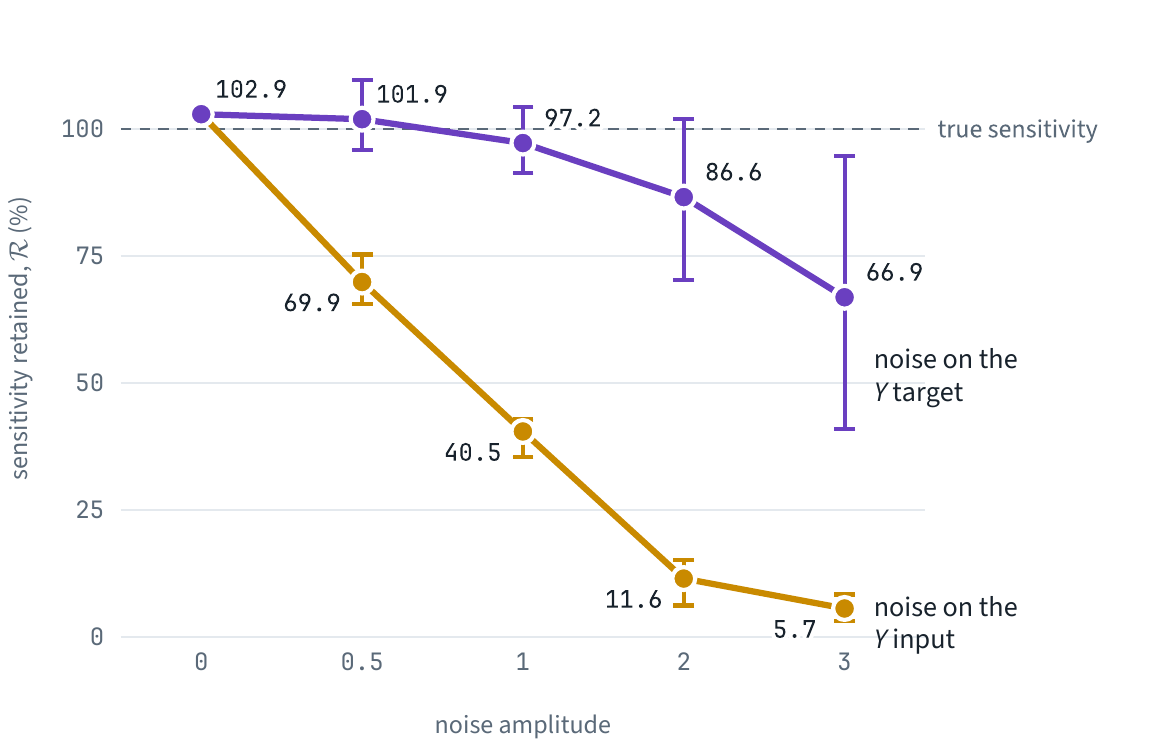}
  \caption{%
    Sensitivity retained of full-resolution emulators with 1-state input when trained on a variety of training sets where noise is added to the $Y$ inputs or the $Y$ targets. The noise standard amplitude is defined as the standard deviation of the noise in units of the root-mean-square deviation of $y$ from its coarse-grained $Y$ value (\cref{sec:supp_noise}). Unlike other figures, the sensitivities and their ranges are computed over 6 seeds instead of 3.%
  }
  \label{fig:noise}
\end{figure}

\cref{fig:noise} shows the resulting sensitivity retained when adding noise to a full-resolution, 1-state emulator. We choose full resolution to isolate Route 1 when noise is only added to the targets (purple lines). Adding noise with small amplitude to the target (purple lines; Route 1) makes little difference as it is not large enough to mask the loss signal from getting the sensitivity correct. However, for larger noise amplitudes the sensitivity retained drops significantly, while the spread across seeds grows. Target noise adds to the one-step error without hiding any part of $Y$, and so it lowers the signal-to-noise of Route 1 alone. Adding noise to the $Y$ input (gold lines; Route 2) has a large impact on the sensitivity retained across all of the noise amplitudes tested here. With noisy $Y$, the true $Y$ becomes the omitted quantity (see \cref{fig:routes}), and so $X$ provides a clue about the true $Y$.

\subsection{Approaches to restore the sensitivity}
\label{sec:fix}

Causal collapse exists because $X$ imprints information onto the $Y$ data (both hidden and observed states and tendencies). In \cref{sec:interventions} we reported six interventions that ultimately failed because none of them removed the imprinting. We next discuss two interventions that are successful without removing the imprinting but require knowing the true sensitivity \textit{a priori}. We end with a demonstration using a training record built with a purposefully non-physical forcing sequence that removes the imprinting and thus restores the ability of the emulator to learn the true sensitivity.

\begin{figure}[tbp]
  \centering
  \includegraphics[width=0.6\textwidth]{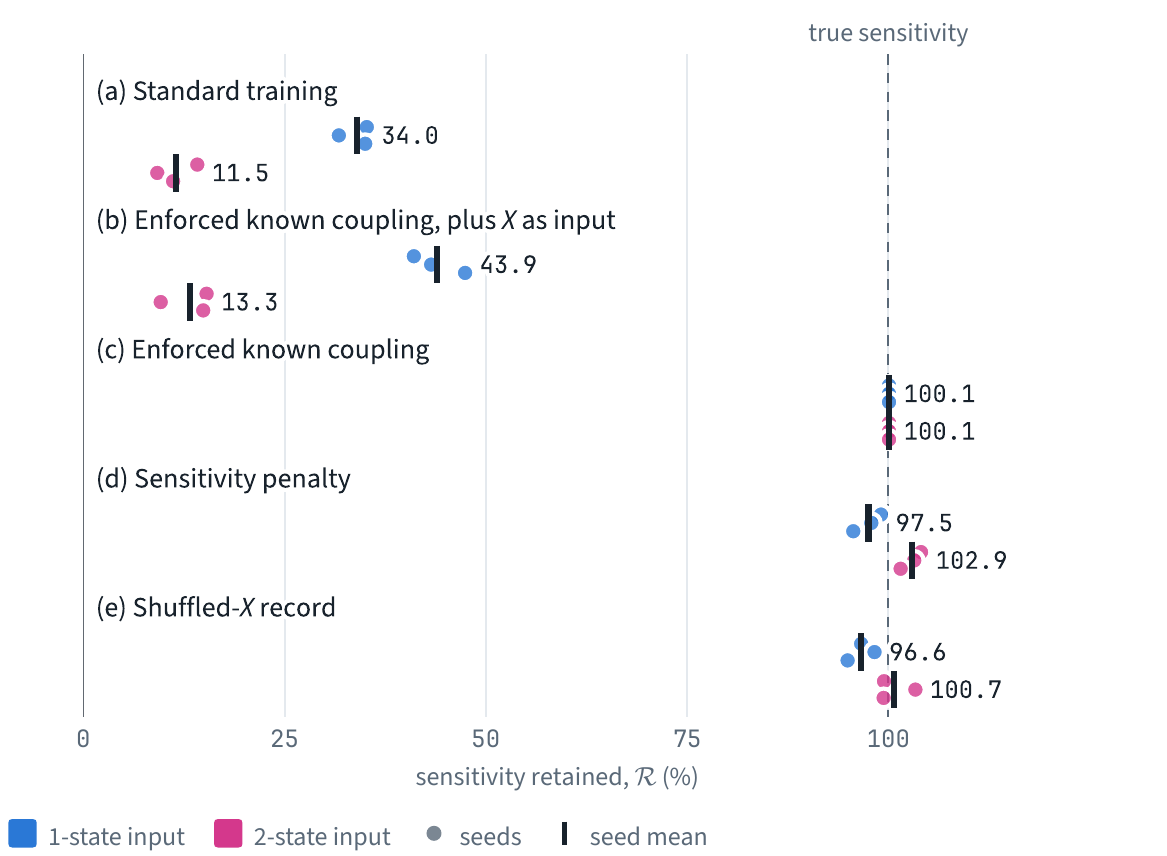}
  \caption{%
    Sensitivity retained across a variety of training techniques with varying inputs (see text for details). Known coupling computed directly (\cref{sec:supp_known}) and sensitivity penalty (\cref{sec:supp_penalty}) both require knowledge of the true sensitivity prior to training. %
  }
  \label{fig:restore}
\end{figure}

First, we remove $X$ from the network's inputs except for its role to enforce the correct, known coupling into the network architecture (\cref{sec:supp_known}). This intervention succeeds in achieving the correct sensitivity (\cref{fig:restore}c) by construction. However, if $X$ is additionally given as an input, the network learns a negative sensitivity that cancels a large portion of the correct term in order to move toward the lowest error (Route 2; \cref{fig:restore}b). Second, instead of directly enforcing the sensitivity, we instead add a penalty to the loss function that penalizes the network for the wrong sensitivity (\cref{sec:supp_penalty}). This is also a successful solution, keeping the retained sensitivity near 100\% (\cref{fig:restore}d).

None of the interventions in \cref{tab:interventions} succeeded because they did not remove the imprinted $X$ information on $Y$. The two successful interventions in \cref{fig:restore}c,d succeeded because we knew the correct sensitivity \textit{a priori}, and so, would likely not be useful in practice. For the Earth system, the true sensitivity of one component to another is unknown, but it could in principle be measured by perturbing an Earth system model's own inputs and running it forward a single emulator step. Doing so for every component combination, state, location and variable, however, could be costly.

Lastly, as a demonstration, we build a shuffled-$X$ training record with purposefully non-physical forcing that breaks the collinearity between $X$ and $Y$ (\cref{sec:data_exps,sec:supp_shuffled}). Temporal blocks of $X$ are shuffled prior to coupling with the $y$ equations (\cref{eq:l96_y}) of the Lorenz-96 system. As a result, any imprinted information in the training data is useless for predicting the next step, and so, the emulator learns the correct sensitivity (\cref{fig:restore}e). As expected, rollouts of this emulator also exhibit improved responses when $X$ is swapped out mid-rollout (gold line in \cref{fig:swap}b).

\subsection{Consequences in coupled runs}
\label{sec:coupled}

\begin{figure}[tbp]
  \centering
  \includegraphics[width=\textwidth]{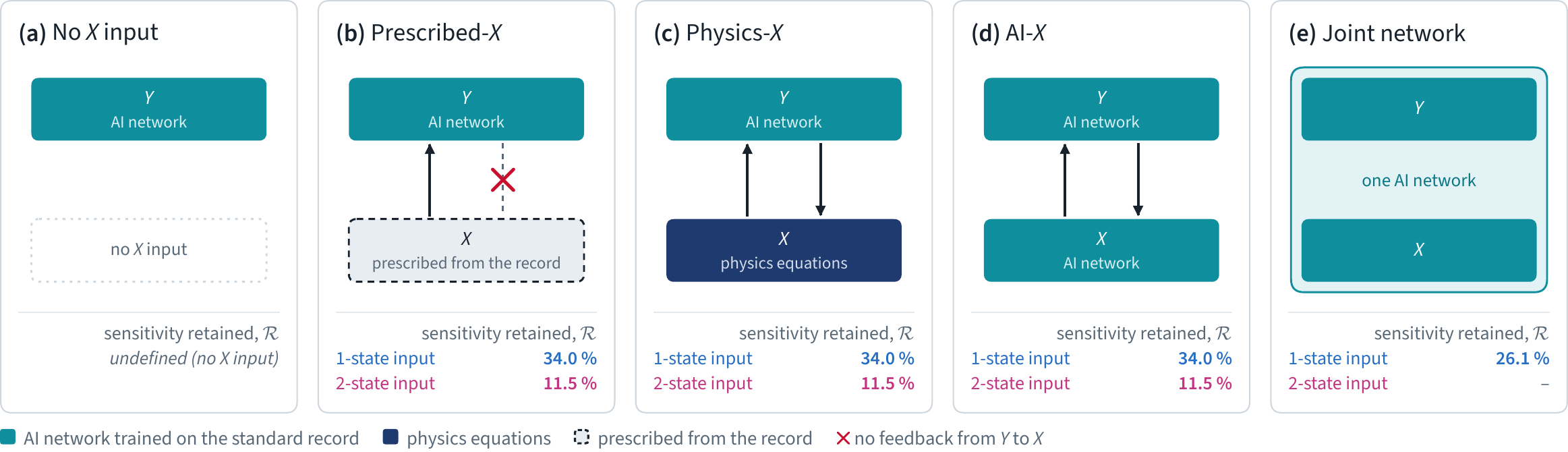}
  \caption{%
    Five unique setups for coupling $X$ and $Y$ in AI emulators (\cref{sec:supp_setups,sec:supp_coupled}). All but the joint network have been published in the literature. The prescribed-$X$, physics-$X$ and AI-$X$ setups use the same $Y$ emulators, so their values are identical.
  }
  \label{fig:setups}
\end{figure}

Thus far, our focus has been on emulators run in AMIP-mode, whereby the $X$ states are prescribed and thus there is no feedback of $Y$ back onto $X$. While most current Earth system emulators are set up this way (e.g., \citealp{wattmeyer2025ace2,henn2026aimip}), there is growing interest in coupling individually-trained AI components together, or coupling them to physics-based components, to allow for two-way feedbacks. \cref{fig:setups} displays the results of five distinct emulator configurations, where \cref{fig:setups}b is the prescribed-$X$ setup studied thus far. Causal collapse is not unique to the prescribed-$X$ setup. Physics-$X$ (\cref{fig:setups}c) and AI-$X$ (\cref{fig:setups}d) have identical collapse to the prescribed-$X$ (\cref{fig:setups}b) setup by construction, as the causal collapse is the sensitivity of $Y$ to $X$ (\cref{eq:retained}), and thus, is a function only of the same trained AI $Y$ emulator. For the joint network (\cref{fig:setups}e), the sensitivity retained is even lower. One can also explore the causal collapse of the sensitivity of $X$ to $Y$ in setups (d)--(e), and we point the reader to \cref{tab:supp_reverse_sensitivity} for this discussion.

\begin{figure}[tbp]
  \centering
  \includegraphics[width=\textwidth]{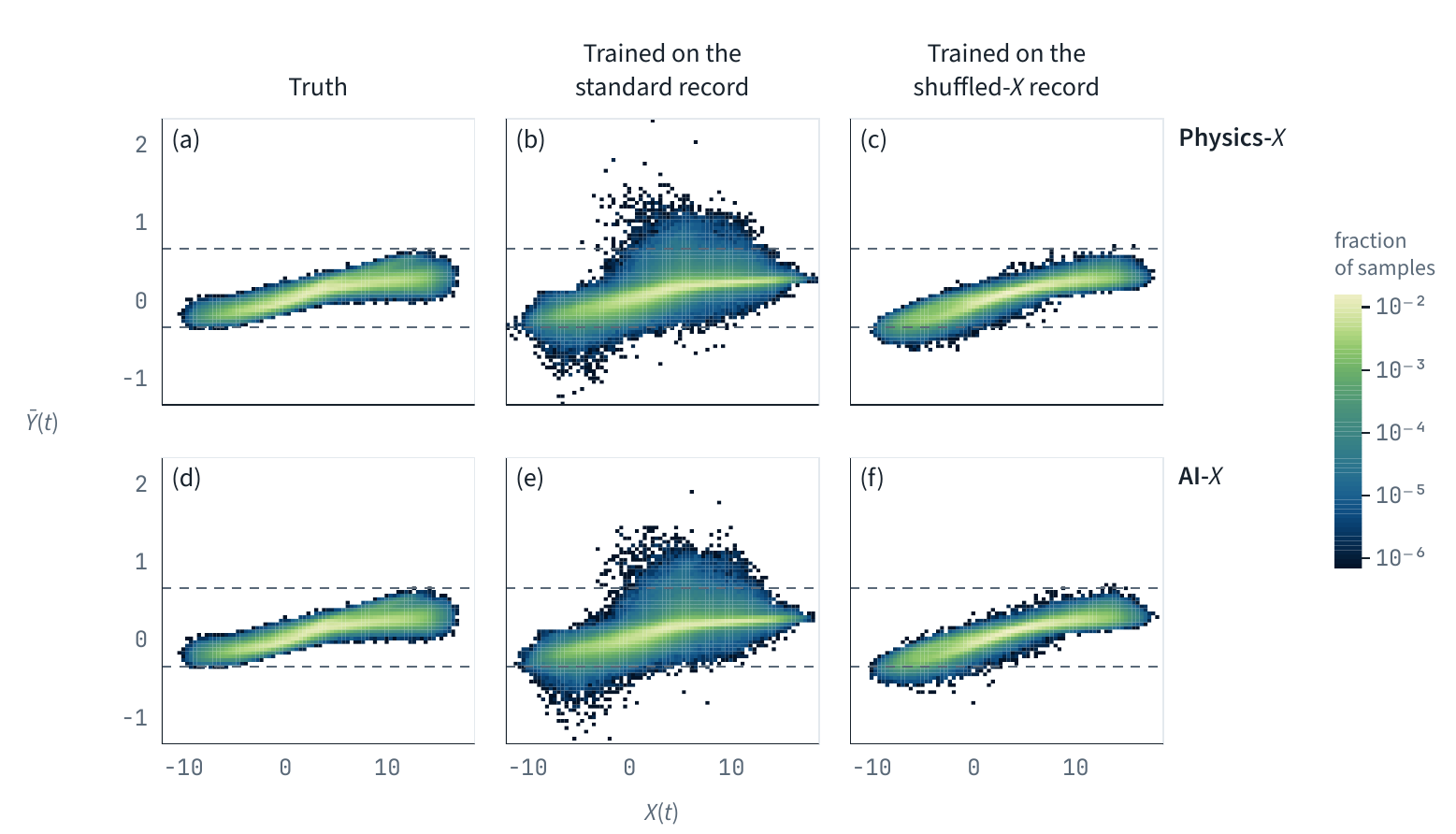}
  \caption{%
    2D histogram (in units of fraction of samples) of pairs $(X, \bar{Y})$ from 100 coupled rollouts of 18,000 steps each (\cref{sec:supp_coupled}). All emulators use the 2-state input, and every panel has the same number of samples (1,440,800). The truth panels are identical and display frequencies from 100 separate Lorenz-96 simulations. For the emulators, each panel pools 10 training seeds $\times$ 10 initializations of the rollouts.
  }
  \label{fig:ood}
\end{figure}

There are potentially severe implications of causal collapse in emulators with feedbacks (\cref{fig:setups}c--d). When each of the coupled systems is rolled out, the response of $Y$ to $X$ is delayed compared to the truth (\cref{fig:lag}), as in the Prescribed-$X$ experiments (\cref{fig:perturbation,fig:swap}). Furthermore, in a coupled system this incorrect sensitivity can lead to out-of-distribution behaviour in \cref{fig:ood}b,e for the 2-state emulator. When the $Y$ component is trained on the shuffled-$X$ record, this out-of-distribution behaviour greatly improves (\cref{fig:ood}c,f). The 1-state emulator also exhibits out-of-distribution behaviour, albeit less so (\cref{fig:ood-1state}). The shuffled-$X$ record does not completely remove the out-of-distribution behaviour in \cref{fig:ood}, but fixing the sensitivity via an additional loss term results in rollouts that behave even more like the truth (\cref{fig:restore}d; \cref{fig:ood-penalty}; \cref{sec:supp_penalty}), although again, this is unlikely useful in practice.

\section{Discussion \& Conclusions}
\label{sec:discussion}

We show that in the coupled Lorenz-96 system, with or without feedbacks, information from one component can imprint onto another via either its hidden or observed state. This causes autoregressive emulators to learn the incorrect sensitivity of one component to another. This lack of sensitivity is not readily apparent from the error of the emulator, and in fact, adding the past state as an input greatly improves the one-step error while further reducing the sensitivity retained. While we treat imprinting largely as a bug, this behaviour should also be seen as a feature for forecasting. Because the information from one component is already imprinted on another, an emulator does not need every component as an input to capture the bulk response and tendencies of the system. This is exactly why AI emulators work so well for prediction.

However, if one is interested in using emulators to investigate science questions, rather than make forecasts, causal collapse could be a challenge. Attribution studies, perturbation experiments (e.g., Green's functions), modified forcings to simulate future climates, and studies that trace the sources of predictability through the Earth system all require experimental interventions. An emulator experiencing causal collapse could then credit a response to the wrong component. Furthermore, even if one is only interested in forecasting skill, rather than correct causal relationships, incorrect causal sensitivities are shown to result in out-of-distribution behaviour in emulator setups with feedbacks.

\subsection{One-step vs equilibrium response}
\label{sec:equilibrium}

Our results focus on the causal sensitivity of $Y$ to $X$ at one step; however, we have also investigated the equilibrated response of the Green's function experiments. When $X_0$ is raised by 1 unit and held (Green's function; \cref{fig:perturbation}), the 1-state emulator trained on the standard Lorenz-96 record gives 38\% of the true response at the first step but 60\% once equilibrated (\cref{fig:overshoot}). The 2-state emulator gives 12\% at one step and 81\% once equilibrated. This increase in sensitivity is because, over time, the held $X$ anomaly itself imprints onto the $Y$ state, so the emulator recovers the response through that imprint (Route 1) over a longer time horizon. This is only possible because the $X$ anomaly is held fixed (which may or may not be the case in practice). Notably, the shuffled-$X$ training restores the first step response but not the equilibrated response (\cref{fig:overshoot}), with equilibrium responses 151\% and 125\% of the truth for the 1-state and 2-state respectively. It appears that the overshoot arises only when part of $Y$ is hidden (\cref{fig:overshoot}), and its cause remains an open question.

\subsection{Evidence in current Earth system emulators}
\label{sec:disc_transfer}

There is already evidence in the existing literature of weakened sensitivity of the atmosphere to sea-surface temperatures in AI emulators. Under uniform sea-surface warming experiments, several AI atmosphere emulators underestimate the warming and predict cooling over land \citep{henn2026aimip}. Versions of the Ai2 Climate Emulator (ACE;~\citealp{wattmeyer2025ace2}) also produced unphysical behaviour when forced with sea-surface temperatures (SSTs) warmed by 4~K, which was attributed to SST and CO$_2$ being correlated in the training data, and was fixed by adding training simulations in which SST and CO$_2$ vary independently \citep{clark2026disentangling}. This is the SST-CO$_2$ equivalent of our shuffled-$X$ record. The Samudra ocean emulator underestimated the warming trends of the physics-based model by 20\% to 50\% at most depths in an 8-year test, and its authors note that this may be due to the training data, including that the atmospheric forcing given to the ocean emulator is not entirely decoupled from the ocean response itself \citep{dheeshjith2025samudra}. Not every emulator shows a weakened response. Under the same uniform SST warming, the hybrid model NeuralGCM \mbox{\citep{kochkov2024neural}} closely matches the surface warming of the physics-based model \mbox{\citep{henn2026aimip}}, but its large-scale dynamics are solved from the equations of motion rather than learned from data.

Green's function experiments with ACE2 trained on reanalysis \citep{vanloon2025reanalysis} exhibit weakened equilibrium responses compared to physics-based models. \citet{falasca2025probing} attributes this Green's function result as not capturing the causal relation between SST and radiative fluxes. The same holds when ACE2 is trained on, and compared to, the physics-based EAMv3 \citep{xie2025eamv3} (particularly over the Indian Ocean and tropical eastern Pacific; see Fig.~5 of \mbox{\citealp{wu2025ace2green}}). When ACE2 is coupled to the dynamical NEMO ocean \citep{madec2017nemo} without retraining, its El Ni\~no variability is extremely muted, with a Bjerknes feedback much weaker than in the physics-based model or reanalysis \citep{antonio2026ace2nemo}. Causal collapse likely also matters for predictability studies that wish to attribute extended lead times to particular components of the Earth system (e.g., \citealp{vonich2026predictability}).

Computing the emulator sensitivity in existing fully AI emulators is mostly straightforward, given the ease with which one can compute the derivatives. However, determining if it is collapsed requires knowledge of the true sensitivity, which we rarely know. Developers can directly compute the emulator sensitivity and compare to the Jacobian of a differentiable physics-based model like JCM \citep{davenport2026jcm} or legoESM \citep{gentine2026legoesm}. One can additionally run Green's function rollouts as in \cref{fig:perturbation}, and compare to physics-based model responses \citep{vanloon2025reanalysis}. If retraining is not compute prohibitive, retraining without ocean input at all, and/or tracking the Jacobian with training epoch are additional ways to diagnose the presence of Route 1 and Route 2 causal collapse.

\subsection{Solutions likely require information from outside the record}
\label{sec:disc_fix}

In \cref{sec:fix}, every approach that restored the sensitivity brought in information from outside the record. The true sensitivity was required to be known in advance for the penalty and known coupling interventions (\cref{fig:restore}c,d), and a re-run using a dynamical model was required to create new training data with a shuffled-$X$ record. This is expected, as the emulator's sensitivity is an interventional quantity (the change in the next $Y$ when $X$ is intervened on by an outside actor), while a coupled record is observational, and observations alone cannot generally determine it \citep{pearl2009causality,bareinboim2022hierarchy}. This limits possible solutions because reweighting, subsetting, transforming, or reshuffling an existing record only modifies the observed quantities, and so will not remove the link between $X$ and the hidden part of $Y$ (Route 2; \cref{sec:route2}). Furthermore, Route 2 helps set the lowest-error sensitivity, and so, even an optimally-trained emulator can learn the incorrect sensitivity in the presence of hidden information.

Route 1 is distinct from this and is fundamentally a signal-to-noise issue. When one input is nearly a function of another, the data is barely informative about its separate effect even when nothing is hidden \citep{farrar1967multicollinearity,rothenberg1971identification}. In principle, causal collapse via Route 1 should be correctable with enough data and the right learning rate schedule. However, even in our simplified Lorenz-96 system, the only approaches that restored the sensitivity required outside information or synthetic experiments to create training data.

\subsection{Limitations of the idealized system}
\label{sec:disc_limitations}

The Lorenz-96 system is highly idealized and was used here to illustrate causal collapse and two unique routes to explain it. While we believe that the concepts and mechanisms are directly applicable to autoregressive AI emulators of the coupled Earth system, the magnitudes (and even signs) of the effects are not. Due to the signs dictated in \cref{eq:l96_y}, the hidden part of $Y$ in the coarsened Lorenz-96 system only weakens the lowest-error sensitivity, while in practice, hidden processes could grow with SST and thus increase the lowest-error sensitivity. In addition, because the Lorenz-96 system is deterministic and low-dimensional, a long enough history of the emulator's inputs could in principle recover the hidden state and remove Route 2~\citep{chorin2002optimal,takens1981detecting}, which is unlikely for the real Earth system. In either system, a longer input history would also contain more of the imprint of $X$ and so worsen the collapse through Route 1. The Lorenz-96 system does not allow us to explore the role of 3-dimensional fields in storing imprinted information, something we suspect to be important in practice. Finally, and most importantly, the Lorenz-96 system models only two coupled components, while the real Earth system contains many. The possibility of causal collapse is not specific to the ocean and atmosphere, nor to only two components at once. Thus, in reality, we are dealing with many possible avenues for one component to imprint onto another. The land and ice surfaces are likely of particular importance. How causal collapse manifests when the ocean, atmosphere, land and ice, etc. are all coupled together, each imprinting onto the others, is wide open for future research.

\subsection{Closing remarks}
\label{sec:closing}

We believe the implications of these results for coupled emulation of the Earth system are potentially profound. To be clear, we do not believe that causal collapse explains all of the problems encountered when building AI emulators of the Earth system. But we do believe it is lurking in every Earth system emulator. It remains to be seen to what extent causal collapse outweighs the many other challenges that arise during model development and use.

\bigskip
{\small  %
\paragraph*{Acknowledgments.}
EAB was funded, in part, by grants from the Heising-Simons Foundation (2025-6173), the Quadrature Charitable Foundation, and the National Science Foundation (CAIG-2530920), and by the PCMDI Earth System Modeling project, which is supported by the Earth and Environmental Systems Modeling program in the U.S. Department of Energy Office of Science. LH was funded by a grant from the National Oceanic and Atmospheric Administration (NA24OARX431C0022). KAM was funded by the Packard Foundation.

\paragraph*{AI Usage.}
Claude Code (Anthropic; Claude Opus and Claude Fable models) was used throughout the project to write and test the code following the specifications of the authors. The authors designed the experiments and reviewed the code logic, and code changes were checked by at least one separate AI code review agent. The authors wrote the manuscript, using Claude Code to format the LaTeX, check references, trace each reported number to its logged experiment, and suggest edits to specific sentences only when prompted. The authors take full responsibility for the content of this paper.

\paragraph*{Code and Data Availability.}
Code for this project is available on GitHub: \url{https://github.com/eabarnes1010/coupling_dl}
\par}

\setcounter{page}{1}
\setcounter{section}{0}\setcounter{figure}{0}\setcounter{table}{0}\setcounter{equation}{0}\setcounter{footnote}{0}\setcounter{mpfootnote}{0}
\renewcommand{\thepage}{S\arabic{page}}
\renewcommand{\thesection}{S\arabic{section}}
\renewcommand{\thefigure}{S\arabic{figure}}
\renewcommand{\thetable}{S\arabic{table}}
\renewcommand{\theequation}{S\arabic{equation}}
\renewcommand{\theHsection}{S.\arabic{section}}\renewcommand{\theHsubsection}{\theHsection.\arabic{subsection}}\renewcommand{\theHsubsubsection}{\theHsubsection.\arabic{subsubsection}}
\renewcommand{\theHfigure}{S.\arabic{figure}}\renewcommand{\theHtable}{S.\arabic{table}}\renewcommand{\theHequation}{S.\arabic{equation}}
\crefalias{figure}{suppfigure}\crefalias{section}{suppsection}\crefalias{subsection}{suppsection}\crefalias{subsubsection}{suppsection}  %
\crefname{suppfigure}{Fig.}{Figs.}\Crefname{suppfigure}{Fig.}{Figs.}  %
\crefname{suppsection}{Section}{Sections}\Crefname{suppsection}{Section}{Sections}  %
\renewcommand{\topfraction}{\arxivsavedtopfraction}\renewcommand{\bottomfraction}{\arxivsavedbottomfraction}\renewcommand{\textfraction}{\arxivsavedtextfraction}\renewcommand{\floatpagefraction}{\arxivsavedfloatpagefraction}
\setcounter{topnumber}{2}\setcounter{bottomnumber}{1}\setcounter{totalnumber}{3}
\makeatletter\@floatplacement\makeatother
\title{\textbf{Supplemental Information}\\[0.5ex] Causal collapse in autoregressive AI emulators of the coupled Earth system}

\let\maketitle\arxivmaketitle

\maketitle
\suppressfloats[t]  %

\section{Coarse-graining, cells and region means}
\label{sec:supp_emulator}

Region $k = 0, \dots, K-1$ holds one slow variable $X_k$ and its $J$ fast variables $y_{j,k}$.
The fast variables are coarse-grained by averaging $g$ neighboring fast variables into one cell, so each region holds $P = J/g$ cells, with $g = 4$ and $P = 8$ unless stated otherwise.
Cell $p = 0, \dots, P-1$ of region $k$ is
\begin{equation}
  Y_{p,k} = \frac{1}{g}\sum_{j=pg}^{pg+g-1} y_{j,k}.
  \label{eq:cell_mean}
\end{equation}

The region mean $\bar{Y}_k$ of region $k$ is
\begin{equation}
  \bar{Y}_k = \frac{1}{P}\sum_{p=0}^{P-1} Y_{p,k} = \frac{1}{J}\sum_{j=0}^{J-1} y_{j,k}.
  \label{eq:block_mean}
\end{equation}

\section{Emulator architectures and training}
\label{sec:supp_training}

\subsection{Standard training procedure}
\label{sec:supp_standard_training}

The emulator predicts the one-step increment of every cell in units of $\sigma_{\Delta Y}$, the standard deviation of the one-step increment of a cell on the training record,
\begin{equation}
  \hat{Y}_{p,k}(t+\Delta) = Y_{p,k}(t) + \sigma_{\Delta Y}\, f_{\theta,p,k}\big(\mathbf{Y}(t), \mathbf{X}(t)\big),
  \label{eq:emulator}
\end{equation}
where $f_\theta$ is the network with weights $\theta$; for the 2-state input, $\mathbf{Y}(t-\Delta)$ is also passed to $f_\theta$.
The standard network is a one-dimensional convolutional network on the ring of $PK = 64$ cells, which wraps across region edges, with circular padding.
Each cell has one standardized input channel per $Y$ state it is given and one channel holding the standardized $X_k$ of its region.
Six convolutions (kernel width 5, 64 channels, GELU activations) are followed by a linear convolution of width 5 to the one output channel $f_{\theta,p,k}$.
The standard emulators minimize the one-step squared error of the normalized increment over a batch of $N_{\mathrm{batch}}$ training states,
\begin{equation}
  \mathcal{L}_{\mathrm{MSE}} = \frac{1}{PKN_{\mathrm{batch}}}\sum_{n=1}^{N_{\mathrm{batch}}}\sum_{k=0}^{K-1}\sum_{p=0}^{P-1}\left[f_{\theta,p,k} - \frac{Y_{p,k}(t_n+\Delta) - Y_{p,k}(t_n)}{\sigma_{\Delta Y}}\right]^2.
  \label{eq:loss_mse}
\end{equation}
The $Y$ and $X$ inputs are standardized by their mean and standard deviation over the training record (12,000 states, 60 model time units (MTU) at $c = 10$), and $\sigma_{\Delta Y}$ is computed on the same record, each as a single scalar pooled over all cells or regions.
\Cref{eq:loss_mse} is minimized with Adam at a constant learning rate of $10^{-3}$ on batches of $N_{\mathrm{batch}} = 128$ states drawn at random, with replacement, from the training record.
One epoch is 93 steps on the standard record.
The longer training records (60,000 and 200,000 steps) have proportionally more steps per epoch (468 and 1562) and keep the same validation record.

After each epoch, \cref{eq:loss_mse} is evaluated on the same 20,000 states drawn at random, with replacement, from an independent validation record (1,200 states at $c = 10$). We have confirmed that a longer validation record does not change the results.
Training has no epoch cap and stops once the validation loss has not decreased for 10 epochs, and the weights of the epoch with the lowest validation loss are kept.

Where stated, emulators depart from this procedure in up to four ways: fine-tuning starts from the weights and normalization statistics of an already trained emulator instead of random weights, the learning rate rises linearly from near zero to its full value over the first 2000 optimizer steps (warm-up), the learning rate is $10^{-4}$ instead of $10^{-3}$, or the patience is 50 epochs instead of 10.
A fine-tuned emulator keeps its starting weights unless a later epoch has a lower validation loss.
Every fine-tuned emulator uses the warm-up, so that the first optimizer steps do not disturb the trained weights.
The one exception is the fine-tuned emulators of \cref{fig:training,fig:training-full}, which use a constant learning rate of $10^{-4}$ and no warm-up, so that their sensitivity during training is not affected by a changing learning rate.

With a warm-up, the patience count does not start until the learning rate reaches its full value, so such an emulator trains for at least the patience number of epochs at the full learning rate. Each training seed sets the initial weights and the batch order, and all seeds are trained on the same training and validation records.

\subsection{Transformer}
\label{sec:supp_transformer}

The transformer emulators of \cref{fig:arch_R} treat each of the $PK = 64$ cells of the ring as one token, with the same standardized inputs per cell as the standard network (\cref{sec:supp_standard_training}).
The inputs of each token are mapped linearly to $d_{\mathrm{model}}$ features, and the position of each cell enters through a circular depthwise convolution of width 3 added to this embedding~\citep{chu2021cpvt}.
The tokens then pass through $N_{\mathrm{layer}}$ encoder layers~\citep{vaswani2017attention} with 4 attention heads, layer normalization before the attention and feed-forward blocks, a feed-forward width of $4d_{\mathrm{model}}$, GELU activations and no dropout, followed by a final layer normalization and a linear map from each token to its output $f_{\theta,p,k}$.
Every token attends to all 64 tokens, so unlike a convolution of the standard network, a single layer of the transformer couples every cell of the ring.
The 8 settings in \cref{fig:arch_R} are every combination of $d_{\mathrm{model}} = 64$ or 128, $N_{\mathrm{layer}} = 2$ or 4, and an Adam learning rate of $10^{-3}$ or $3 \times 10^{-4}$, each otherwise trained as in \cref{sec:supp_standard_training} with both the 1-state and 2-state inputs.

\subsection{Fourier neural operator}
\label{sec:supp_fno}

The Fourier neural operator (FNO) emulators of \cref{fig:arch_R} follow the one-dimensional FNO of \citet{li2021fno} on the ring of $PK = 64$ cells, with the same standardized inputs per cell as the standard network (\cref{sec:supp_standard_training}).
A pointwise convolution first maps the inputs to $d_{\mathrm{model}}$ channels.
Each of the 4 layers then adds two computations: a pointwise convolution, and a spectral convolution that multiplies all 33 Fourier modes of the 64-cell ring by learned complex weights. We place GELU activations between each of the layers.
A two-layer pointwise projection with $2d_{\mathrm{model}}$ hidden channels and a GELU activation then maps the result to the output $f_{\theta,p,k}$.
Because every Fourier mode is kept, a single layer couples every cell of the ring.
The 4 settings in \cref{fig:arch_R} are every combination of $d_{\mathrm{model}} = 32$ or 64 and an Adam learning rate of $10^{-3}$ or $3 \times 10^{-4}$, each otherwise trained as in \cref{sec:supp_standard_training} with both the 1-state and 2-state inputs.

\subsection{Shuffled-\texorpdfstring{$X$}{X} record}
\label{sec:supp_shuffled}

The shuffled-$X$ record is built by splitting the $X$ states of the standard record into consecutive blocks of $B$ emulator steps, reordering the blocks with a random permutation that is the same for all $k$ and keeps the order within each block. This shuffled-$X$ series is then used to integrate only the fast equation $y$,
\begin{equation}
  \frac{dy_{j,k}}{dt} = -cb\,y_{j+1,k}\left(y_{j+2,k} - y_{j-1,k}\right) - c\,y_{j,k} + \frac{hc}{b} X^{\mathrm{shuf}}_k(n\Delta),
  \qquad n\Delta \le t < (n+1)\Delta,
  \label{eq:shuffled}
\end{equation}
where $X^{\mathrm{shuf}}_k(n\Delta)$ is the shuffled $X$ state for step $n$, with no feedback from $y$ to $X$.
The permutation preserves the distribution and spatial structure of the $X$ states but removes their time ordering beyond $B$ steps to create a new training dataset. We use $B = 1$, which shuffles every step, unless otherwise stated.

\subsection{Joint network}
\label{sec:supp_joint}

The joint network is a single convolutional network that predicts the one-step increments of both $Y$ and $X$ from $Y_{p,k}(t)$ and $X_k(t)$, with no past states.
Each cell receives two standardized input channels, its own $Y_{p,k}$ and the $X_k$ of its region.
Six circular convolutions (kernel width 5, 64 channels, GELU activations) are shared by two output heads: the $Y$ head acts on each cell, and the $X$ head acts on the region means of the shared features.
With $f^{Y}_{p,k}$ and $f^{X}_k$ the outputs of the two heads, one step is
\begin{equation}
  \hat{Y}_{p,k}(t+\Delta) = Y_{p,k}(t) + \sigma_{\Delta Y}\, f^{Y}_{p,k},
  \qquad
  \hat{X}_{k}(t+\Delta) = X_k(t) + \sigma_{\Delta X}\, f^{X}_{k},
  \label{eq:joint_step}
\end{equation}
and in a rollout both outputs are fed back as the next inputs.
The training loss is \cref{eq:loss_mse} plus the same squared error for the normalized $X$ increment, minimized on the standard record as in \cref{sec:supp_standard_training}.

\subsection{Record without feedback from \texorpdfstring{$Y$}{Y} to \texorpdfstring{$X$}{X}}
\label{sec:supp_no_feedback}

The $X$ trajectory of the standard record is kept, and $y$ is integrated along it by the Lorenz-96 system, \cref{eq:l96_y}, from an independent initial state, discarding a spin-up period. Thus, we create a training set whereby $X$ forces $y$ but does not respond to it. This is akin to training on an AMIP-style climate model simulation where the sea-surface temperatures are prescribed and do not respond to the atmosphere.

\subsection{Separate network branch for \texorpdfstring{$X$}{X}}
\label{sec:supp_branch}

The network output $f_\theta$ in \cref{eq:emulator} is the sum of two circular convolutional networks, trained jointly through their summed output.
The first has the standard architecture of \cref{sec:supp_standard_training} (six convolutions, kernel width 5, 64 channels) and reads every $Y$ input state but not $X$.
The second is shallow, with two convolutions (kernel width 5, 64 channels, GELU activations) followed by the linear output convolution, and reads only the current state, $\mathbf{Y}(t)$ and $\mathbf{X}(t)$.
Only the second network can read $X$ directly, so this design separates the inputs but does not prescribe which network carries the $X$-driven part of the increment; training decides.

\subsection{Residual \texorpdfstring{$X$}{X} input}
\label{sec:supp_residual}

The $X$ input of cell $p$ of region $k$ is replaced by $(X_k - X^{\mathrm{est}}_{p,k})/\sigma_{\perp}$, where $X^{\mathrm{est}}_{p,k}$ is the prediction of $X_k$ from $Y_{p,k}$ at the input times by a fully connected network (two hidden layers of 256, SiLU activation) fitted once on the training record and then held fixed, and $\sigma_{\perp}$ is its root-mean-square error on held-out training states.

\subsection{Reweighted loss}
\label{sec:supp_reweight}
Each term of \cref{eq:loss_mse} is multiplied by a weight that is large where $X_k$ is unusual given the $Y$ inputs,
\begin{equation}
  w = \frac{\mathcal{N}\big(X_k;\, \mu_X, \sigma_X^2\big)}{\mathcal{N}\big(X_k;\, X^{\mathrm{est}}_{p,k}, \sigma_{\perp}^2\big)},
  \label{eq:density_ratio}
\end{equation}
where the numerator is the Gaussian density of $X_k$ over the training record, with mean $\mu_X$ and standard deviation $\sigma_X$, and the denominator is its Gaussian density given the $Y$ inputs, with $X^{\mathrm{est}}_{p,k}$ and $\sigma_{\perp}$ as in \cref{sec:supp_residual} except that the estimate reads the 29 cells the emulator sees and the $X$ of the other regions.
The weights are capped at their 99th percentile over the training record and divided by their mean, and the validation loss for early stopping uses the same weights.

\subsection{Added noise}
\label{sec:supp_noise}

The noise added to the full-resolution emulator is $\eta_{j,k}(t) = a\,\sigma_{\mathrm{ref}}\,\xi_{j,k}(t)$, where $\xi$ are independent standard normal draws, $a$ is the noise amplitude shown in the figure, and
\begin{equation}
  \sigma_{\mathrm{ref}} = \left\langle \left(y_{j,k} - Y_{p(j),k}\right)^2 \right\rangle^{1/2},
  \label{eq:sigma_ref}
\end{equation}
where $p(j)$ is the 4-variable cell containing $j$ and the mean is taken over all fast variables and times of the training record.
The full-resolution emulators are the network of \cref{sec:supp_standard_training} on the ring of $KJ = 256$ fast variables, with kernel width 17 instead of 5, so that each output sees the same stretch of the ring as the coarse emulator: seven convolutions reach $7 \times 8 = 56$ fast variables to either side at kernel width 17, and $7 \times 2$ cells of 4 fast variables, also 56, at kernel width 5.
For input noise, every $y$ input is replaced by $y + \eta$ while the target remains the same; for target noise, $y(t+\Delta)$ is replaced by $y(t+\Delta) + \eta(t+\Delta)$ in the target only.
The same type of noise, from an independent draw of $\xi$, is added to the test states, so for input noise the emulator sensitivity $\hat{S}$ (\cref{eq:sens_emulator}) is evaluated at the noisy inputs, while the true sensitivity $S^{*}$ (\cref{sec:supp_sensitivity}) is evaluated at the clean states.

\subsection{Known coupling}
\label{sec:supp_known}

The known-coupling emulator gives its network no $X$ input and instead adds the true sensitivity times $X_k$ to the prediction of every cell in region $k$,
\begin{equation}
  \hat{Y}_{p,k}(t+\Delta) = Y_{p,k}(t) + \sigma_{\Delta Y}\, f_{\theta,p,k}\big(\mathbf{Y}(t)\big) + S^{*} X_k(t),
  \label{eq:known_coupling}
\end{equation}
so that $\partial\hat{\bar{Y}}_k/\partial X_k = S^{*}$ by construction.
The training loss is computed on the sum of the network output and this term.
A second emulator adds the same known coupling but also gives its network the $X$ input, using \cref{eq:known_coupling} with $\smash{f_{\theta,p,k}\big(\mathbf{Y}(t), \mathbf{X}(t)\big)}$, so its sensitivity is $S^{*}$ plus any contribution the network learns through the $X$ input.

\subsection{Sensitivity penalty}
\label{sec:supp_penalty}

The sensitivity-penalty emulator adds to \cref{eq:loss_mse} a penalty on the squared difference between the batch-mean emulator sensitivity and the true sensitivity,
\begin{equation}
  \mathcal{L} = \mathcal{L}_{\mathrm{MSE}} + \lambda\left[\left(\hat{S}_{\mathrm{batch}} - S^{*}\right)\frac{\sigma_X}{\sigma_{\Delta Y}}\right]^2,
  \qquad
  \hat{S}_{\mathrm{batch}} = \frac{1}{N_{\mathrm{batch}}K}\sum_{n=1}^{N_{\mathrm{batch}}}\sum_{k=0}^{K-1}\frac{\partial \hat{\bar{Y}}_k(t_n+\Delta)}{\partial X_k(t_n)},
  \label{eq:loss_penalty}
\end{equation}
where $\sigma_X$ is the standard deviation of $X_k$ on the training record, so that the penalty is in the normalized units of \cref{eq:loss_mse}, and we use $\lambda = 1$ and the true sensitivity $S^{*} = 0.00485$ (\cref{sec:supp_sensitivity}).
Early stopping uses the same loss on the validation record.

\section{Metrics}
\label{sec:supp_metrics}

\subsection{Emulator sensitivity, true sensitivity and percent retained}
\label{sec:supp_sensitivity}

The emulator sensitivity is the derivative of the next region-mean $\bar{Y}$ with respect to the same region's $X$ variable, with the $Y$ inputs held at their input values, averaged over $N = 20{,}000$ test states and the $K$ regions,
\begin{equation}
  \hat{S} = \frac{1}{NK}\sum_{n=1}^{N}\sum_{k=0}^{K-1}\frac{\partial \hat{\bar{Y}}_k(t_n+\Delta)}{\partial X_k(t_n)}.
  \label{eq:sens_emulator}
\end{equation}
The true sensitivity $S^{*}$ is the same one-step quantity, computed by integrating \cref{eq:l96_y} at full resolution over $\Delta$ from the true $y(t_n)$ with $X_k$ held fixed at $X_k(t_n)$. To first order in $\Delta$ the sensitivity is $\Delta\,hc/b = 0.005$, but over one emulator step the fast damping and advection reduce it to $S^{*} = 0.00485$ $Y$ units per $X$ unit.

The main metric of this work is the percent sensitivity retained defined as
\begin{equation}
  \mathcal{R} = 100\,\frac{\hat{S}}{S^{*}},
  \label{eq:percent_retained}
\end{equation}
with $S^{*}$ evaluated on the same $N$ test states as $\hat{S}$.

\subsection{Coupling slope}
\label{sec:supp_slope}

The coupling slope uses the region-mean $\bar{Y}_k$ of \cref{eq:block_mean}, whose fast variables are forced by $X_k$ through the term $+(hc/b)\,X_k$ of \cref{eq:l96_y}. Values of $\bar{Y}_k$, pooled over regions and times, are averaged in bins $v$ of $X_k$ of width 1 $X$ unit, giving bin means $\mu_v$ at bin centers $x_v$. The coupling slope is the ordinary least-squares slope of the bin means against the bin centers,
\begin{equation}
  s = \frac{\sum_v (x_v - \langle x \rangle)(\mu_v - \langle \mu \rangle)}{\sum_v (x_v - \langle x \rangle)^2},
  \label{eq:coupling_slope}
\end{equation}
computed without weighting by bin count over the bins that contain at least 100 samples in both the emulator run and the true record. The slope is in $Y$ units per $X$ unit.

\subsection{Forecast error}
\label{sec:supp_rmse}

The error at lead $\ell$ is the RMS difference between the emulated and true $Y$, averaged over the $PK$ cells and the $N_{\mathrm{r}}$ start states,
\begin{equation}
  e_\ell = \left[\frac{1}{PKN_{\mathrm{r}}}\sum_{n=1}^{N_{\mathrm{r}}}\sum_{k=0}^{K-1}\sum_{p=0}^{P-1}\left(\hat{Y}_{p,k}(t_n+\ell\Delta) - Y_{p,k}(t_n+\ell\Delta)\right)^2\right]^{1/2},
  \label{eq:rmse_lead}
\end{equation}
the one-step error is \cref{eq:rmse_lead} at $\ell = 1$ with true inputs, computed on a separate draw of 20,000 test states, and the rollout error over leads of 1 to 10 steps, with $X$ prescribed from the record, is
\begin{equation}
  e_{1:10} = \left[\frac{1}{10}\sum_{\ell=1}^{10} e_\ell^2\right]^{1/2}.
  \label{eq:rmse_rollout}
\end{equation}
\cref{fig:skill} shows the squared error, averaged over the three seeds, as a percentage of the variance of $Y$ (or $y$) over the test record. For the full-resolution emulators the same quantities are computed with $y$ in place of $Y$.

\subsection{Response to an \texorpdfstring{$X$}{X} perturbation (Green's function experiments)}
\label{sec:supp_patch}
\label{sec:supp_finite}

From start time $t_0$, the $X$ variable of one region is held $d$ units above its record value at every step while the other regions follow the record, and the response at step $n$ is the difference in the ``global-summed'' $\bar{Y}$ (summed around the entire ring, i.e., over all $K$ regions in \cref{fig:perturbation,fig:overshoot}) from an unperturbed run started from the same state.
The true response is obtained by integrating only \cref{eq:l96_y} with the same prescribed $X$ from the full-resolution state, and the emulator response, averaged over training seeds, is shown as a percent of the true response.
The two figures that use this experiment differ only in run length, $d$ and the start states.
\cref{fig:perturbation} shows the first 75 steps with $d = 1$ in region $k = 0$ averaged over 1000 random start states.
\cref{fig:perturbation-size} shows only the first step across a range of $d$ as a normalized response: the change in the one-step prediction of $\bar{Y}$ divided by $d$, averaged over the $K$ regions and the first 2000 test states of \cref{eq:sens_emulator}.
The coarse emulators trained on the shuffled-$X$ record overshoot the true equilibrated response (\cref{fig:overshoot}).
Full-resolution emulators trained on the shuffled-$X$ record give 103\% and 101\% of the true equilibrated response for the 1-state and 2-state, respectively, similar to those trained on the standard record (100\% and 101\%; \cref{fig:overshoot}).

\subsection{Imprint of \texorpdfstring{$X$}{X} on the \texorpdfstring{$Y$}{Y} inputs}
\label{sec:supp_imprint}
For each emulator in \cref{fig:imprint-views}, we train a separate network with that emulator's same architecture and training hyperparameters (i.e., same training record, optimizer, learning rate, batch size, normalization and early stopping) to predict the standardized $X_k$ at every cell from the emulator's other inputs.
The 3-cell and 7-cell emulators see only their own region's $X$, so that $X$ input is removed. The standard and full-resolution emulators also see the $X$ of the neighboring regions, so only their own region's $X$ is removed by setting it to a constant well outside the range of the record (-10.0).
We define the share of the variance of $X$ left unexplained as the mean squared error of this prediction over 2000 held-out test states, divided by the variance of $X_k$ over the same cells.
We train 3 seeds with different random starting weights for each emulator and input design.
To separate the share explained by the $Y$ inputs from the share explained by the neighboring regions' $X$, the standard and full-resolution estimates are repeated with the $X$ of every region removed, by setting its own region's $X$ to the same constant as before (-10.0), and the neighboring regions' $X$ to a second constant (+10.0).
The share explained in this second estimate is the share explained by the $Y$ inputs alone (solid bars in \cref{fig:imprint,fig:imprint-timescale}), and the rest of the first estimate's explained share is from the neighboring $X$ (hatching).
The 3-cell and 7-cell emulators see no neighboring $X$, so their whole explained share is from the $Y$ inputs alone.

\subsection{Size of the training signal on the \texorpdfstring{$X$}{X} input}
\label{sec:supp_signal}

Write $X_k = \mathrm{E}[X_k \mid \text{other inputs}] + u_k$, where $u_k$ is the part of $X_k$ that the emulator's other inputs do not explain (\cref{sec:supp_imprint}).
For the standard 1-state emulator, the other inputs (including the neighboring regions' $X$) explain 95\% of the variance of $X_k$ (\cref{fig:imprint}), and the variance of $X_k$ is 25.7 $X$ units$^2$, so $\mathrm{Var}(u_k) \approx 0.05 \times$ $25.7$ $= 1.3$ $X$ units$^2$. Over one emulator step, $u_k$ changes $\bar{Y}_k$ by $S^{*} u_k$, with $S^{*} = 0.00485$ $Y$ units per $X$ unit (\cref{sec:supp_sensitivity}). Thus, an emulator that ignored $u_k$ entirely would have an additional one-step mean squared error of $(S^{*})^2\,\mathrm{Var}(u_k)=3.0$$\times10^{-5}$ $Y$ units$^2$. Since the standard emulator's one-step mean squared error at early stopping is on the order of $1.0\times10^{-3}$ $Y$ units$^2$, this equates to about 3\%.

Performing this same calculation for a range of other experiments, including the full-resolution setups, leads to the results shown in \cref{tab:signal}. The extra MSE that \textit{could} be improved by learning the additional $X$ variance, compared to the one-step MSE of each emulator, is provided in the final column.

\begin{table}[htbp]
  \centering
  \small
  \caption{%
    Extra MSE that \textit{could} be improved by learning the additional $X$ variance. The unexplained share and $\mathrm{Var}(u_k)$ are the part of $X_k$ that the emulator's other inputs do not explain (\cref{sec:supp_imprint}), and the extra MSE, $(S^{*})^2\,\mathrm{Var}(u_k)$, is the additional one-step error of an emulator that ignored $u_k$ entirely. The final column compares this extra MSE to each emulator's one-step MSE and reflects Route 1 only, while $\mathcal{R}$ reflects both routes. Values are means over 3 seeds and 2000 test states.
  }
  \label{tab:signal}
  \begin{tabular}{lcccccc}
    \toprule
     & $\mathcal{R}$ & unexplained & $\mathrm{Var}(u_k)$ & extra MSE & one-step MSE & \textbf{extra MSE} \\
    Emulator & (\%) & (\%) & ($X$ units$^2$) & ($Y$ units$^2$) & ($Y$ units$^2$) & \textbf{(\% of one-step)} \\
    \midrule
    Standard, 1-state & 34.0 & 5.0 & 1.29 & $3.0\times10^{-5}$ & $1.0\times10^{-3}$ & 3 \\
    Standard, 2-state & 11.5 & 4.1 & 1.06 & $2.5\times10^{-5}$ & $1.8\times10^{-4}$ & 14 \\
    Full-res., 1-state & 102.6 & 1.8 & 0.47 & $1.1\times10^{-5}$ & $1.7\times10^{-6}$ & 667 \\
    Full-res., 2-state & 86.5 & 0.14 & 0.036 & $8.5\times10^{-7}$ & $1.5\times10^{-6}$ & 57 \\
    \bottomrule
  \end{tabular}
\end{table}

\subsection{Lowest-error sensitivity}
\label{sec:supp_lowest_error}

The lowest-error one-step prediction for a given view and input is the conditional mean of the one-step change of $Y$ given the emulator's inputs.
The lowest-error sensitivity is then the mean derivative of this prediction with respect to $X_k$.
To approximate this, we train a network with the same architecture as the emulator to predict $X_k$ from the emulator's other inputs (\cref{sec:supp_imprint}).
We define $\hat{u}_{p,k} = X_k - X^{\mathrm{est}}_{p,k}$ as the network estimate of $u_k$ (\cref{sec:supp_signal}), where $X^{\mathrm{est}}_{p,k}$ is the mean prediction across the 3 training seeds from the inputs of $Y_{p,k}$.
For a trained emulator with one-step error $e$ in each $Y$ cell (truth minus predicted), we define the missing sensitivity $\delta S$ as the least-squares slope of $e$ on $\hat{u}$ (\cref{fig:lowest-error}a), fitted with an intercept over 20,000 test states (every tenth step of the test record) and all regions.
The slope is computed separately for each of the $P$ positions of a cell within its region and then averaged over positions, as for $\hat{S}$.
A positive $\delta S$ means that the emulator responds too weakly to $X_k$, while a negative $\delta S$ means that it responds too strongly.
For the lowest-error predictor, $\delta S = 0$.

We estimate the lowest-error sensitivity for the 1-state input at the 3-cell, 7-cell and standard emulator's views, and for the 2-state input at the standard emulator's view. For each input and view, we compute $\delta S$ for a set of emulators that share the same view and input but differ in their sensitivity. Specifically, we use 3 seeds each of the standard training procedure (\cref{sec:supp_standard_training}), the sensitivity penalty (\cref{sec:supp_penalty}), and the sensitivity-penalty emulators fine-tuned on \cref{eq:loss_mse} (at learning rates $10^{-5}$, $10^{-4}$ and $10^{-3}$ for the standard emulator's view). For the 2-state input, we also include 3 seeds each with the sensitivity penalty held at 0\% and 50\% of the true sensitivity. We then fit a straight line to $\delta S$ against $\hat{S}$ using the 6 emulators with $\hat{S}$ nearest the sign change of $\delta S$. If these do not span more than 10\% of the true sensitivity or do not include both signs of $\delta S$, the next nearest emulators are added until they do. The lowest-error sensitivity is the $\hat{S}$ at which this line crosses zero, reported as a percent of the true sensitivity (\cref{eq:percent_retained}; \cref{fig:lowest-error}b). This approach assumes that $\delta S$ is linear in $\hat{S}$ near the crossing.

To approximate uncertainty, we follow a delete-one jackknife procedure \citep{efron1981jackknife} over 50 contiguous blocks of the test record and over the emulators, with the selection and fit repeated in every replicate. The two resulting jackknife standard errors are combined in quadrature to give the reported $\pm 1$ standard error. As an independent check of our approach, a local linear regression of the one-step change on the emulator's inputs over the 1000 nearest training samples gives 44.3\% for the 3-cell view and 54.0\% for the 7-cell view, close to the 1-state zero crossings of $44.7 \pm 1.7$\% and $55.3 \pm 1.3$\%.

\subsection{Lagged correlation}
\label{sec:supp_lag}
The lagged correlation between $X_k(t)$ and $\bar{Y}_k(t+\tau)$ is a single Pearson correlation computed by pooling the 10 runs, the $K$ regions and all times.

\subsection{Composites}
\label{sec:supp_composite}

The composite index is $I(t) = \smash{\tfrac{1}{2}\big(X_0(t) + X_1(t)\big)}$, an event is any time at which $I(t)$ is at or above its 80th percentile in the test record, and for the set of events $E$ the composite anomalies are
\begin{equation}
  \tilde{X}_k = \frac{1}{|E|}\sum_{t\in E} X_k(t) - \overline{X_k},
  \qquad
  \tilde{Y}_{p,k} = \frac{1}{20|E|}\sum_{t\in E}\sum_{\ell=1}^{20} Y_{p,k}(t+\ell\Delta) - \overline{Y_{p,k}},
  \label{eq:composite}
\end{equation}
where the overbar is the mean over the whole run, taken separately for the truth and for each emulator.

\section{Experiment setups}
\label{sec:supp_setups}

\subsection{Lorenz-96 records}
\label{sec:supp_records}

\begin{center}
  \begin{minipage}{\linewidth}
  \centering
  \captionof{table}{Lorenz-96 records.}
  \label{tab:records}
  \begin{tabular}{lrr}
    \toprule
    Record & Length (MTU) & Length (emulator steps) \\
    \midrule
    \multicolumn{3}{l}{\emph{Standard system ($c = 10$)}} \\
    Training & 60 & 12,000 \\
    Validation & 6 & 1,200 \\
    Test & 1000 & 200,000 \\
    Reference & 60 & 12,000 \\
    Training without feedback from $Y$ to $X$ & 60 & 12,000 \\
    Validation without feedback from $Y$ to $X$ & 6 & 1,200 \\
    Shuffled-$X$ training & 60 & 12,000 \\
    Shuffled-$X$ validation & 6 & 1,200 \\
    Longer training & 300 & 60,000 \\
    Longest training & 1000 & 200,000 \\
    Truth runs of \cref{fig:ood}a,d (100 runs, each) & 90 & 18,000 \\
    \midrule
    \multicolumn{3}{l}{\emph{$c = 1$}} \\
    Training & 600 & 12,000 \\
    Validation & 60 & 1,200 \\
    Test & 1000 & 20,000 \\
    Reference & 600 & 12,000 \\
    \midrule
    \multicolumn{3}{l}{\emph{$c = 40$, $h = 3$}} \\
    Training & 15 & 12,000 \\
    Validation & 1.5 & 1,200 \\
    Test & 1000 & 800,000 \\
    Reference & 15 & 12,000 \\
    \bottomrule
  \end{tabular}
  \end{minipage}
\end{center}

\subsection{Timescale ratio}
\label{sec:supp_timescale}
The systems with different timescale ratios $c$ keep $F = 20$ (\cref{tab:timescale}).
At $c = 1$ and 10 they keep $h = 1$ and set $b = 3.16$ and 10, so that $b^2 = 10c$ (to three significant figures at $c = 1$), which keeps the forcing of the scaled fast variables $b\,y_{j,k}$ and the feedback coefficient $hc/b^2 = 0.1$ fixed.
At $c = 40$ the system sets $h = 3$ and $b = 60$.
This keeps $h^2c/b^2 = 0.1$, makes the forcing $hX$ of the scaled fast variables three times stronger and the feedback coefficient $hc/b^2 = 0.033$ three times weaker.
With $h = 1$ and $b = 20$ at $c = 40$, the autocorrelation of the 4-variable $Y$ cells falls below $1/e$ only 1.5 times sooner than that of $X$; with $h = 3$ and $b = 60$ it falls below $1/e$ 26 times sooner.

\begin{center}
  \begin{minipage}{\linewidth}
  \centering
  \captionof{table}{Parameters of the systems with different timescale ratios $c$; all other parameters are as in the standard system ($c = 10$).}
  \label{tab:timescale}
  \begin{tabular}{cccccc}
    \toprule
    $c$ & $h$ & $b$ & $hc/b^2$ & Emulator step $\Delta$ (MTU) & RK4 step (MTU) \\
    \midrule
    1 & 1 & 3.16 & 0.1 & 0.05 & 0.005 \\
    10 & 1 & 10 & 0.1 & 0.005 & 0.001 \\
    40 & 3 & 60 & 0.0333 & 0.00125 & 0.0000625 \\
    \bottomrule
  \end{tabular}
  \end{minipage}
\end{center}

\subsection{Coupled runs}
\label{sec:supp_coupled}
In every coupled run the $Y$ emulator predicts $\hat{Y}(t+\Delta)$ from its own past states and $X(t)$ using \cref{eq:emulator}, and $X$ is stepped forward either by the Lorenz-96 physics or by an AI $X$.
When the $Y$ emulator is coupled to the Lorenz-96 physics $X$ directly, \cref{eq:l96_x} is integrated from $X(t)$ to $X(t+\Delta)$ by 5 RK4 steps of 0.001 MTU with $\sum_{\smash[b]{j}} y_{j,k}$ replaced by $J\,\hat{\bar{Y}}_k(t)$, held fixed over the step.

The AI $X$ is a Fourier neural operator (width 32, 4 layers, 5 Fourier modes) on the ring of $K$ $X$ variables that predicts the one-step $X$ increment from $X$ and the region-mean $\bar{Y}$,
\begin{equation}
  \hat{X}_k(t+\Delta) = X_k(t) + \sigma_{\Delta X}\, f_{\phi,k}\big(\mathbf{X}(t-L\Delta), \dots, \mathbf{X}(t), \bar{\mathbf{Y}}(t)\big),
  \label{eq:ai_x}
\end{equation}
where $\sigma_{\Delta X}$ is the standard deviation of the one-step $X$ increment on the training record, the inputs are standardized by their training-record means and standard deviations, and $L$ is the number of past states of the $Y$ emulator it is paired with ($L = 0$ for the 1-state and $L = 1$ for the 2-state input).
It is trained on the standard record with the one-step squared error of the normalized increment, as in \cref{eq:loss_mse}.
When the $Y$ emulator is coupled to the AI $X$, both emulators step forward together from the state at time $t$.
\Cref{eq:ai_x} uses its own past predictions $\smash[t]{\hat{\mathbf{X}}}$ and $\hat{\bar{\mathbf{Y}}}(t)$ in place of $\bar{\mathbf{Y}}(t)$ to predict $X$, and \cref{eq:emulator} with $\smash[t]{\hat{\mathbf{X}}}(t)$ predicts $Y$.

The emulator runs of \cref{fig:lag,fig:ood} start from 10 states of the test record at least 10,000 steps apart, are initialized with the true $X$ and the true $Y$ cells (including any past states the emulator needs), and run for 20,000 steps.
The prescribed-$X$ runs of \cref{fig:lag} use the same starts and length, with $X$ taken from the record at every step, and the corresponding truth is the test record over the same 10 starts and 20,000 steps.
The truth in \cref{fig:ood}a,d consists of 100 independent true runs of 18,000 steps, each sampled every 10 steps (1,801 samples per run), and the emulator runs are sampled every 10 steps after the first 2,000 steps, which gives each emulator the same number of samples as the truth.

\begin{table}
  \centering
  \caption{Sensitivity retained (\% of the exact one-step value) in each direction for the coupled setups of \cref{fig:setups}; mean over seeds 0--2 with the minimum and maximum in parentheses.}
  \label{tab:supp_reverse_sensitivity}
  \begin{tabular}{lcccc}
    \toprule
    & \multicolumn{2}{c}{$Y$ to $X$: $\langle \partial \bar{Y}_k(t+\Delta) / \partial X_k(t) \rangle$} & \multicolumn{2}{c}{$X$ to $Y$: $\langle \partial X_k(t+\Delta) / \partial \bar{Y}_k(t) \rangle$} \\
    Setup & 1-state & 2-state & 1-state & 2-state \\
    \midrule
    Prescribed-$X$ & 34.0 (31.7, 35.2) & 11.5 (9.2, 14.2) & -- & -- \\
    Physics-$X$ & 34.0 (31.7, 35.2) & 11.5 (9.2, 14.2) & 100 & 100 \\
    AI-$X$ & 34.0 (31.7, 35.2) & 11.5 (9.2, 14.2) & 98.7 (98.2, 99.2) & 97.9 (97.2, 98.8) \\
    Joint network & 26.1 (23.6, 28.7) & -- & 92.5 (83.9, 97.5) & -- \\
    \bottomrule
  \end{tabular}
\end{table}

\subsection{\texorpdfstring{$X$}{X} swap}
\label{sec:supp_swap}
\Cref{fig:swap} shows the evolution of $X_0$ and of $Y$ in cell $p = 4$ of region 0 before and after the whole $X$ state $\mathbf{X}(t_0)$ is swapped for another state $\mathbf{X}^{\mathrm{swap}}(t_0)$, while $y_{j,k}(t_0)$ is left unchanged.
The swap is applied at 492 test-record times $t_0$ where $X_0(t_0) > 10$, selected in descending order of $X_0$ and each at least 200 steps from the others and from the time of $\mathbf{X}^{\mathrm{swap}}(t_0)$.
$\mathbf{X}^{\mathrm{swap}}(t_0)$ is a single fixed record state, namely the state with the largest negative anomaly of $X_0$ whose magnitude is below 9.40 (the 95th percentile of the absolute $X$ anomaly) and with $|X_k| \le 3$ in regions $k = 6$, 7 and 1.
The true trajectories with and without the swap are obtained by integrating \cref{eq:l96_x,eq:l96_y} from $\smash{\big(\mathbf{X}^{\mathrm{swap}}(t_0), y(t_0)\big)}$ and from $\smash{\big(\mathbf{X}(t_0), y(t_0)\big)}$, and both are coarse-grained to cells using \cref{eq:cell_mean}.
The emulator is not coupled to $X$ after the swap; it starts from the true cells at $t_0$ and is forced by the $X$ of the true trajectory with the swap, $\mathbf{X}^{\mathrm{swap}}$,
\begin{equation}
  \hat{\mathbf{Y}}(t+\Delta) = \hat{\mathbf{Y}}(t) + \sigma_{\Delta Y}\, f_{\theta}\big(\hat{\mathbf{Y}}(t), \mathbf{X}^{\mathrm{swap}}(t)\big),
  \label{eq:swap_forced}
\end{equation}
and all curves are averaged over the 492 swaps (and, for the emulator, over 3 training seeds), from 40 steps before $t_0$ to 200 steps after it.

\subsection{Every other \texorpdfstring{$y$}{y}}
\label{sec:supp_every_other}
Instead of coarse-graining to remove information, we subsample the fast variables $y_{j,k}$ with even $j$ (i.e., every other value of $y$). This leads to viewing 16 of the 32 $y$ in each region and 128 of the 256 around the ring. No coarse-graining is applied. To keep the comparisons as similar as possible, we use an identical network architecture as for the full-resolution emulators, but set $y$ values associated with odd $j$ to zero.
The normalization statistics are computed from the observed $y$ only.
The 2-state input uses the same even-$j$ variables at both times.
The one-step MSE is computed over the observed $y$ at the same test states as \cref{fig:skill}.
$\mathcal{R}$ is computed against the true sensitivity of the full truth record.
\Cref{tab:every_other} compares these emulators with the standard and full-resolution emulators.

\section{Supplemental results}
\label{sec:supp_results}

\subsection{Dependence on the emulator's view}
\label{sec:supp_res_view}
\begin{figure}[!htbp]
  \centering
  \begin{minipage}[t]{0.49\textwidth}
    \sbox0{\includegraphics[width=\linewidth]{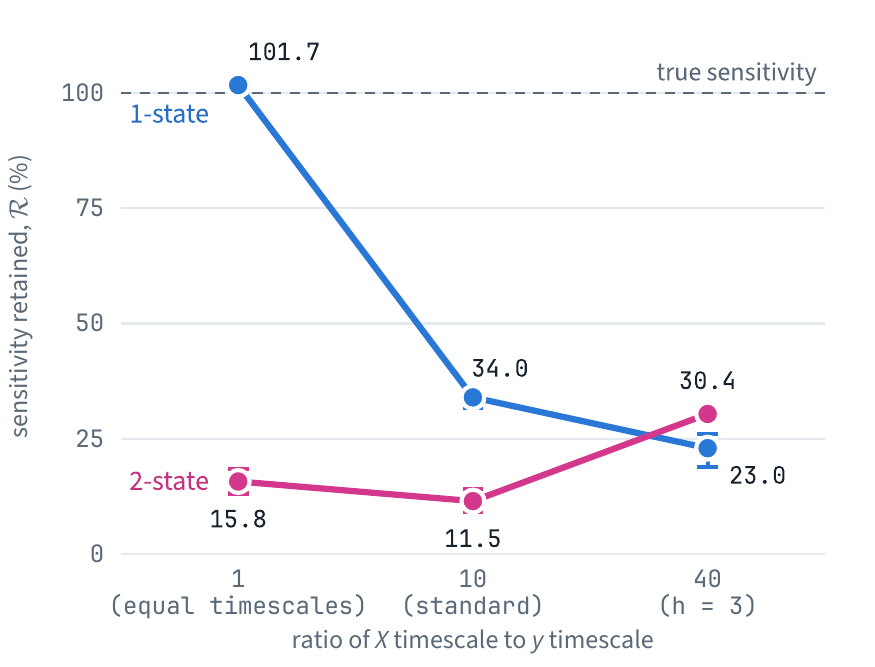}}\usebox0\llap{\makebox[\wd0][l]{\raisebox{\dimexpr\ht0-0.8em\relax}{\panel{a}}}}
  \end{minipage}\hfill
  \begin{minipage}[t]{0.49\textwidth}
    \sbox0{\includegraphics[width=\linewidth]{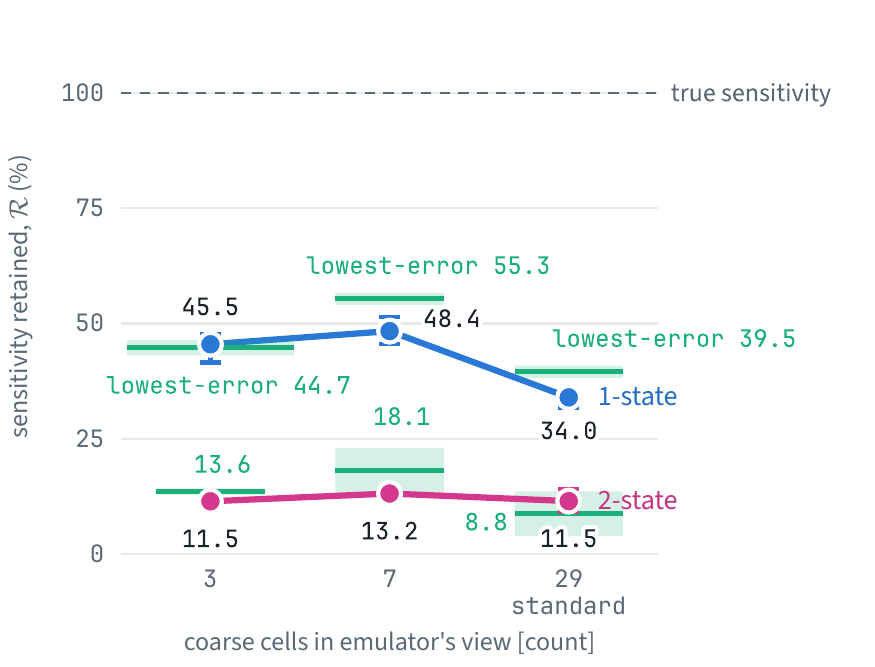}}\usebox0\llap{\makebox[\wd0][l]{\raisebox{\dimexpr\ht0-0.8em\relax}{\panel{b}}}}
  \end{minipage}
  \caption{%
    (a) Sensitivity retained for emulators trained on three separate Lorenz-96 records which predominantly differ in their ratio of $X$-to-$y$ timescales. The standard setting throughout the paper is 10.0. Bars denote the range across the 3 seeds.
    The record at 40 also has a three times stronger forcing of $y$ by $X$ and a three times weaker feedback of $y$ on $X$ ($h = 3$, $b = 60$; \cref{sec:supp_timescale}).
    (b) Seed-mean sensitivity retained as a function of the coarse cells within the emulator's view. The standard emulator views all 29 coarse $Y$ cells as well as neighboring $X$ regions. Green lines denote the computed lowest-error sensitivity (\cref{sec:supp_lowest_error}).%
  }
  \label{fig:timescale-view}
\end{figure}

\begin{figure}[tbp]
  \centering
  \includegraphics[width=\textwidth]{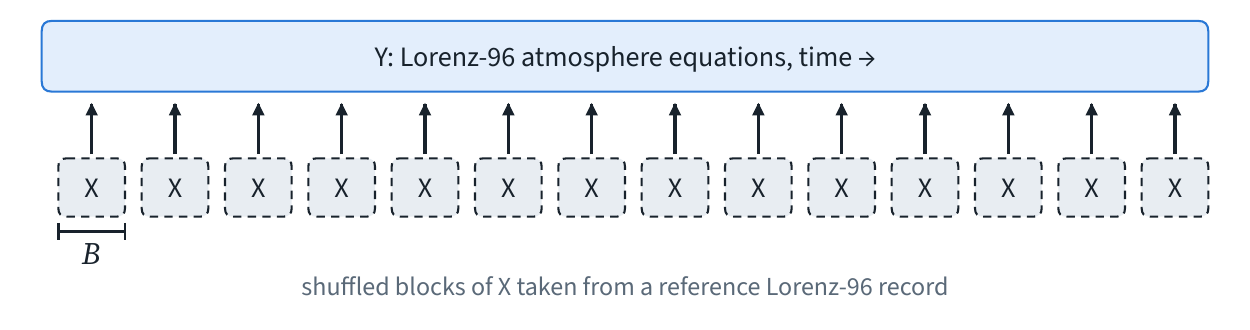}
  \caption{%
    The shuffled-$X$ training approach, using a block size of 1. States of $X$ are taken from a long Lorenz-96 record broken into blocks of length $B$. These blocks are shuffled in time, and then used to force the $Y$ component of the Lorenz-96 model without allowing for feedbacks to $X$ to create a new training record where $X$ and $Y$ share a common history only within each block of length $B$ (\cref{sec:supp_shuffled}).%
  }
  \label{fig:shuffled}
\end{figure}

\begin{figure}[tbp]
  \centering
  \includegraphics[width=0.75\textwidth]{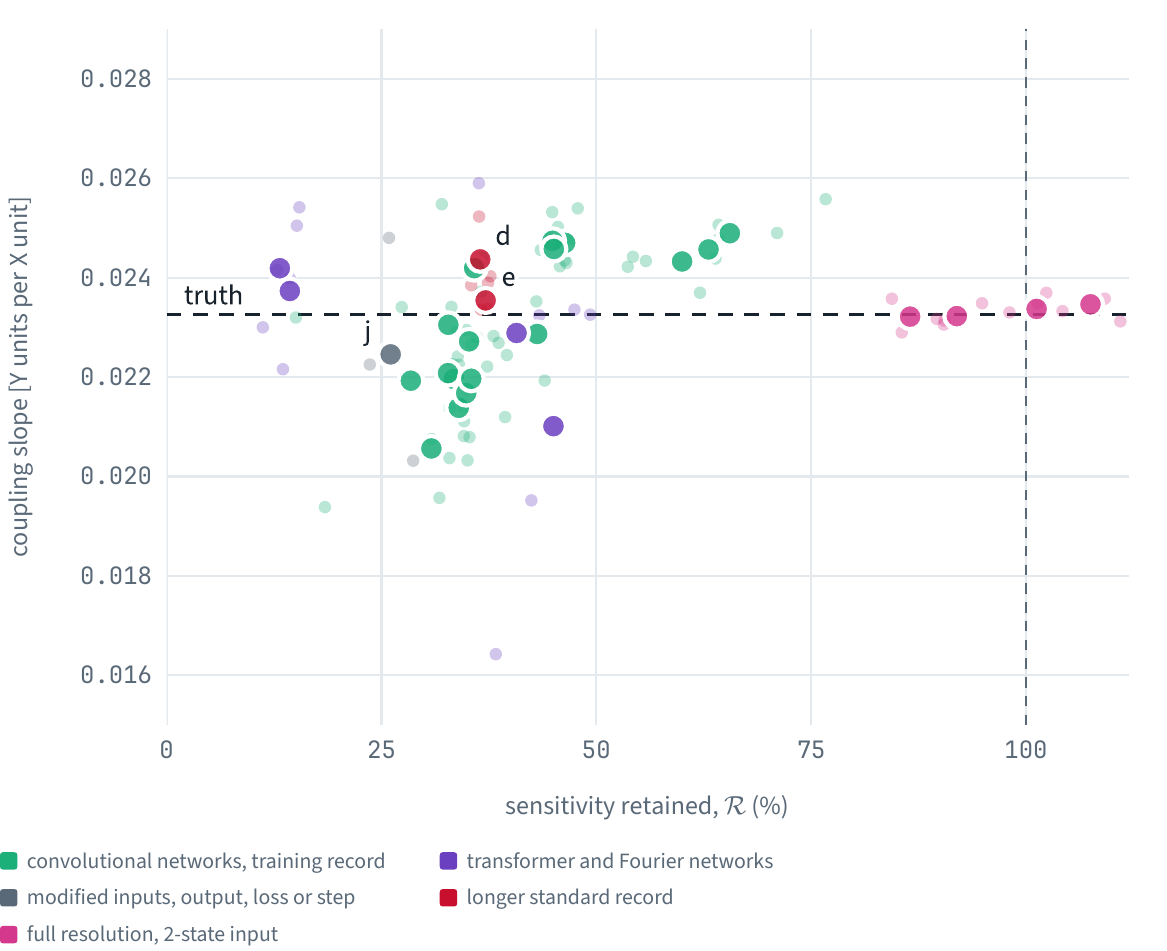}
  \caption{%
    Coupling slope (\cref{sec:supp_slope}) against the sensitivity retained for every emulator trained on the standard record in \cref{fig:error-vs-sensitivity,fig:error-vs-sensitivity-fullres}.
    Large dots denote the mean over seeds and small light dots the individual seeds.
    The dashed horizontal line is the true coupling slope.
    Red d and e: 5 and 17 times more training data from the standard record.
    Gray j: the joint network, which also predicts $X$. The joint network rollouts cover a narrower range of $X$, so the true slope is fitted over fewer $X$ bins (18, 25 and 22 of 25 for its three seeds) and differs from the dashed line. Thus, we shift each of its seeds by the difference between its own true slope and the dashed line to place them all on the same axis.
  }
  \label{fig:slope-all}
\end{figure}

\begin{figure}[tbp]
  \centering
  \includegraphics[width=\textwidth]{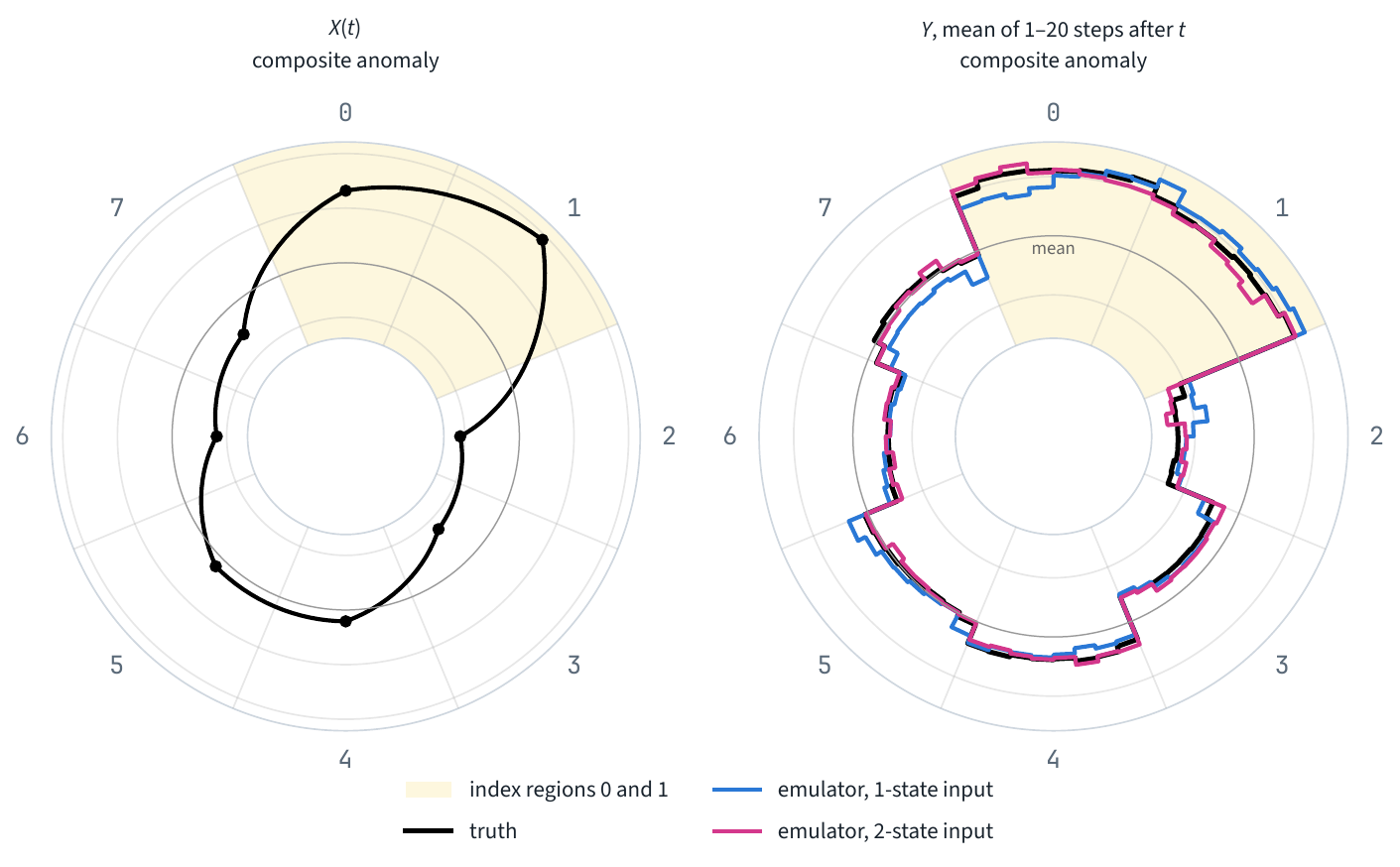}
  \caption{%
    (Left) Composite anomaly from the mean (gray inner circle) of $X(t)$ when the mean of $X_0$ and $X_1$ (regions 0 and 1) is in the top 20\% over the test record. (Right) The mean response of $Y(t)$ averaged over rollouts 1--20 following the same anomalous $X$ states. All $Y$ curves are the means over 3 seeds. The radius denotes the amplitude of each variable.%
  }
  \label{fig:composites}
\end{figure}

\begin{figure}[tbp]
  \centering
  \includegraphics[width=0.75\textwidth]{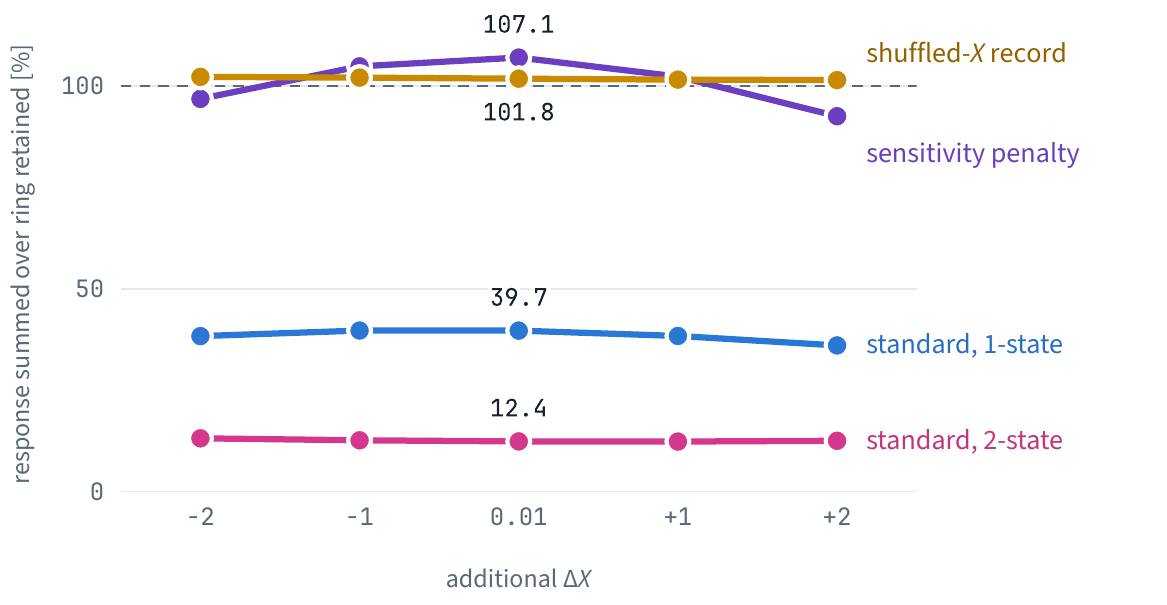}
  \caption{%
    Seed-mean, one-step response of $\bar{Y}$ summed over the ring as a percent of the true one-step response for prescribed-$X$ emulators when $X$ is increased by $d = -2$, $-1$, $0.01$, $+1$ and $+2$ units (\cref{sec:supp_finite}).
  }
  \label{fig:perturbation-size}
\end{figure}

\begin{figure}[tbp]
  \centering
  \includegraphics[width=0.75\textwidth]{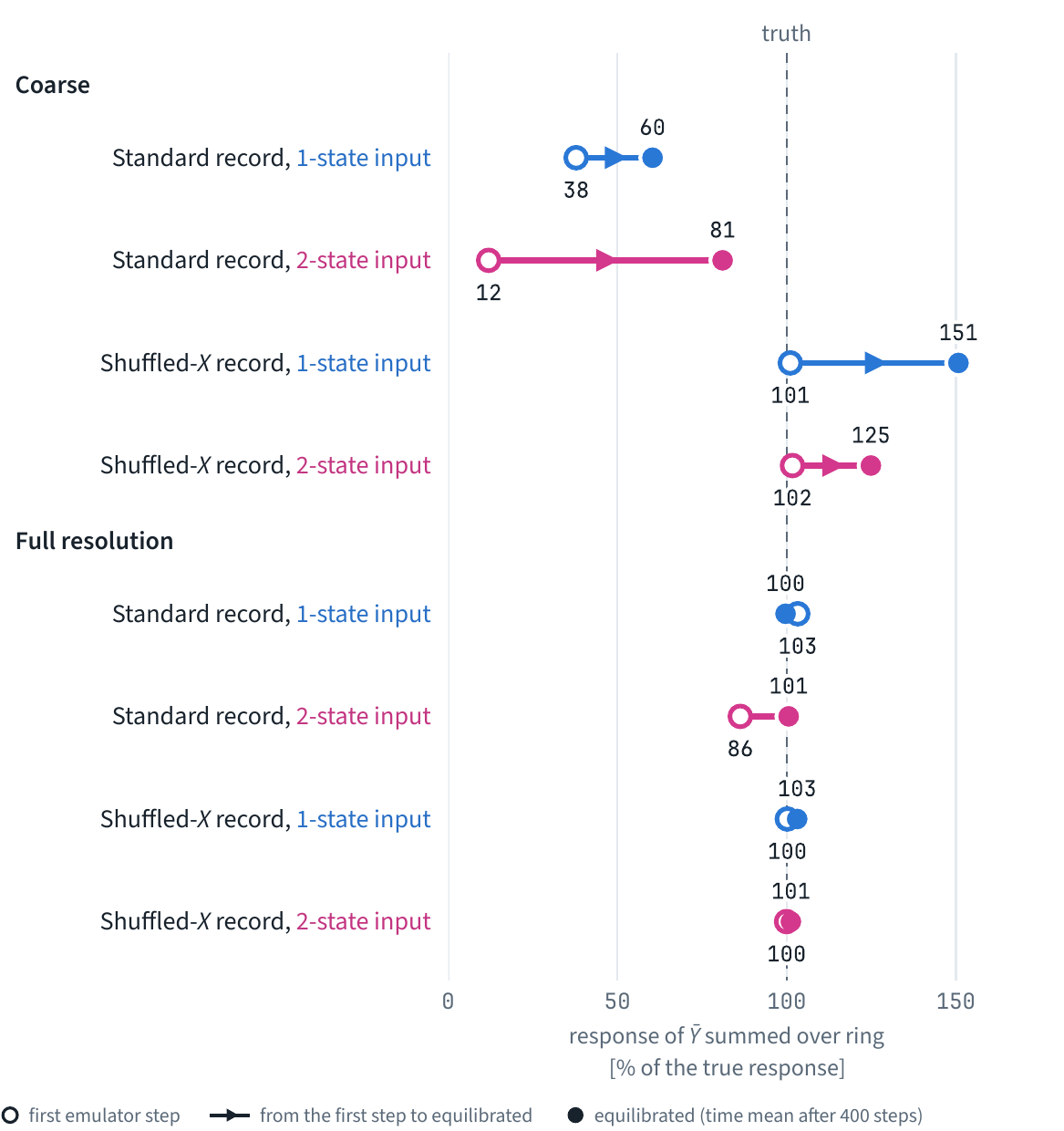}
  \caption{%
    Green's function equilibrated response of prescribed-$X$ emulators of the region-mean $\bar{Y}$ summed over all regions after $X_0$ (region 0) is raised by 1 unit and held (\cref{sec:supp_patch}). Each line denotes the mean of 1000 randomly chosen start states, averaged over 3 seeds. %
  }
  \label{fig:overshoot}
\end{figure}

\begin{figure}[tbp]
  \centering
  \includegraphics[width=\textwidth]{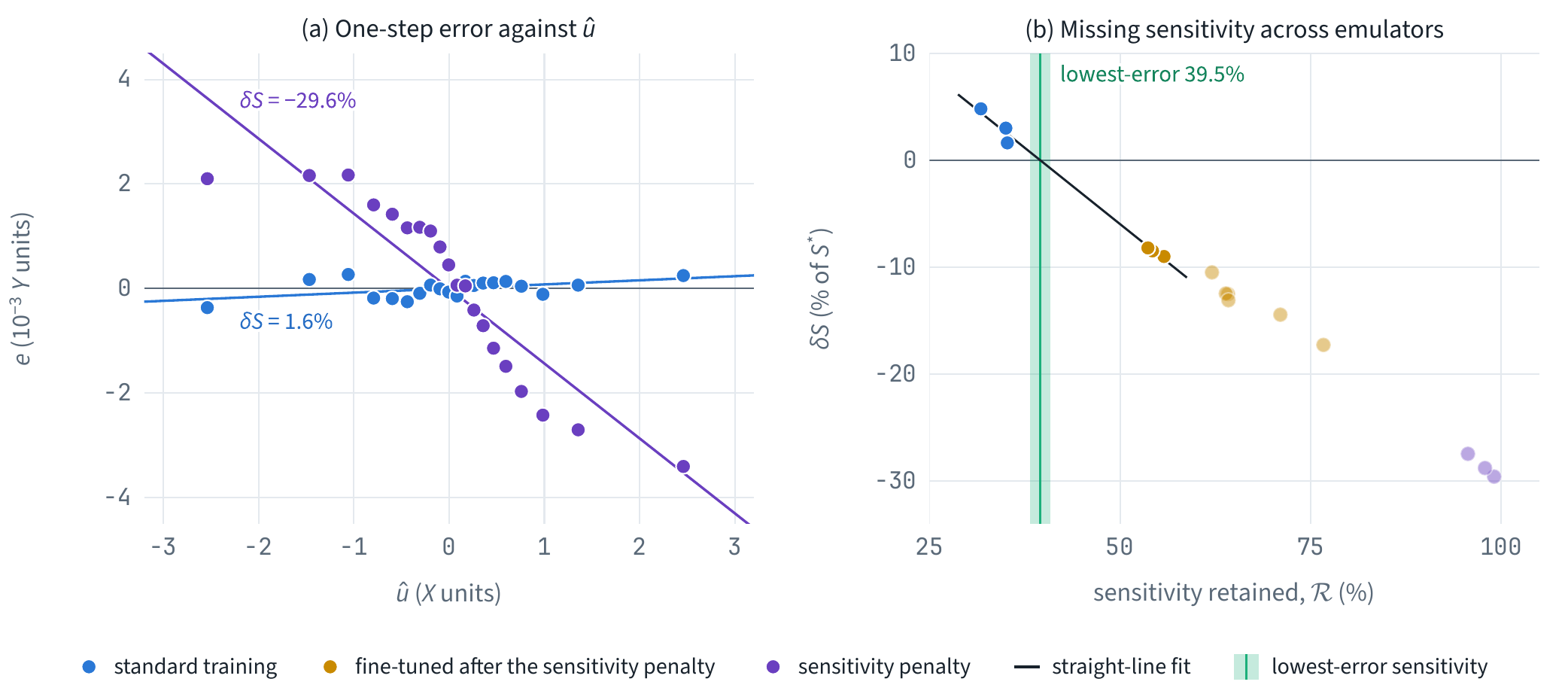}
  \caption{%
    (a) One-step error $e$ as a function of $\hat{u}$ for a standard emulator (blue) and a sensitivity-penalty emulator (purple), both for the standard emulator's view with the 1-state input. Dots denote the mean of $e$ within 20 equal-count bins of $\hat{u}$, computed at each cell position with the means of $e$ and $\hat{u}$ removed and then averaged over positions. The slope of each line is that emulator's missing sensitivity $\delta S$ (\cref{sec:supp_lowest_error}).
    (b) Missing sensitivity $\delta S$ as a function of sensitivity retained for all 15 emulators with the standard emulator's view and the 1-state input. The black line denotes the straight-line fit to the 6 emulators nearest the sign change of $\delta S$ (darker dots). The green line denotes where this fit crosses zero, which defines the lowest-error sensitivity, and the shading denotes $\pm 1$ standard error.%
  }
  \label{fig:lowest-error}
\end{figure}

\begin{figure}[tbp]
  \centering
  \includegraphics[width=0.75\textwidth]{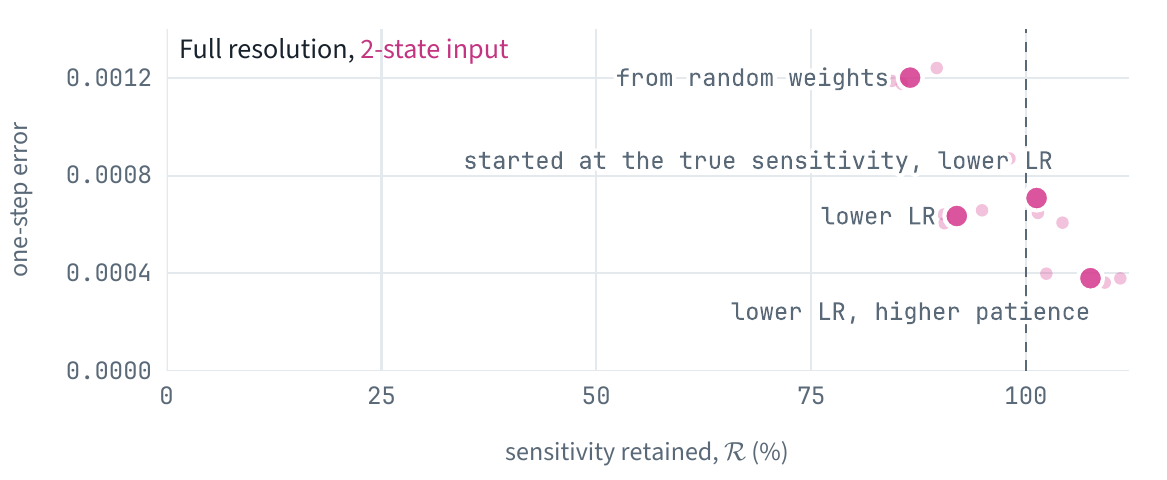}
  \caption{%
    One-step RMSE of full-resolution, 2-state emulators trained with a variety of strategies. Colored circles denote the mean of the 3 seeds, which are denoted as light colored circles.%
  }
  \label{fig:error-vs-sensitivity-fullres}
\end{figure}

This section extends the Route 2 result of \cref{sec:route2}.
Widening the emulator's view has opposite effects on the two routes.
A wider view gives the emulator more of the imprint of $X$, leaving 26.6\%, 20.2\% and 5.0\% of $X$'s variance unexplained for 3, 7 and 29 cells (\cref{fig:imprint-views}), favoring Route 1.
The neighboring cells also help predict the hidden subgrid state, which raises the lowest-error sensitivity from 44.7\% at 3 cells to 55.3\% at 7 cells (\cref{fig:timescale-view}b), curbing Route 2.
The 7-cell emulator retains 48.4\% (\cref{fig:timescale-view}b), below its lowest-error sensitivity, likely because of Route 1.

In both the 3-cell and 7-cell views, the amount of imprinted $X$ information on $Y$ remains large.
The full-resolution and standard emulator network architectures additionally include neighboring $X$ regions in their view, and the hatching in \cref{fig:imprint-views} shows the additional contribution of those regions in explaining a single $X$ region.
The 7-cell view and 3-cell view do not include neighboring $X$ regions in their view.
In all cases, while the neighboring $X$ regions carry some information, the majority of the $X$ imprint is located in local $Y$.

\begin{table}[htbp]
  \centering
  \small
  \caption{%
    Seed-mean one-step mean squared error (MSE), as a percentage of the variance of $Y$ or $y$, and sensitivity retained ($\mathcal{R}$) for the standard 1-state and 2-state prescribed-$X$ emulators. The every other $y$ emulators are described in \cref{sec:supp_every_other}. MSE is computed as in \cref{fig:skill}. Parentheses denote the full range across the 3 seeds for each setup.%
  }
  \label{tab:every_other}
  \begin{tabular}{lcccc}
    \toprule
    & \multicolumn{2}{c}{one-step MSE (\% of variance)} & \multicolumn{2}{c}{sensitivity retained, $\mathcal{R}$ (\%)} \\
    \cmidrule(lr){2-3} \cmidrule(lr){4-5}
    Emulator & 1-state input & 2-state input & 1-state input & 2-state input \\
    \midrule
    Standard ($Y$) & 3.07 (3.07, 3.07) & 0.557 (0.556, 0.559) & 34.0 (31.7, 35.2) & 11.5 (9.2, 14.2) \\
    \addlinespace[1.2ex]
    Full-resolution ($y$) & 0.0017 (0.0012, 0.0020) & 0.0015 (0.0015, 0.0016) & 102.6 (102.4, 102.7) & 86.5 (84.4, 89.6) \\
    \addlinespace[1.2ex]
    Every other $y$ & 4.59 (4.56, 4.62) & 0.308 (0.302, 0.314) & 27.5 (24.7, 30.5) & 13.1 (12.9, 13.3) \\
    \bottomrule
  \end{tabular}
\end{table}

\FloatBarrier
\subsection{Dependence on the timescale ratio}
\label{sec:supp_res_timescale}
This section extends the Route 1 result of \cref{sec:route1}.
In the Lorenz-96 system, including the 2-state input is enough to learn $X$ information from the $Y$ inputs alone (see \cref{fig:imprint-timescale}).
When the timescales of $X$ and $y$ are set equal to one another, the 2-state emulator still exhibits causal collapse consistent with Route 1, while the 1-state emulator does not (\cref{fig:timescale-view}a; see \cref{sec:supp_timescale}).
The reason the 1-state emulator retains its sensitivity at equal timescales is that $X$ changes fast enough that it is a much better predictor of its influence than the imprinted memory in $Y$.
For the 2-state, the combination of $Y(t)$ and $Y(t-\Delta)$ is enough to provide the full $Y$ tendency, which includes the influence of forcing by prior $X$. The 2-state emulator can therefore copy the previous one-step change instead of responding to $X(t)$, analogous to the ``copycat problem'' in imitation learning \citep{wen2020copycat}. Further increasing the timescale difference between $X$ and $y$ to 40 shows that the sensitivity retained remains small for the 1-state and 2-state emulators.

\FloatBarrier
\subsection{Dependence on the learning rate}
\label{sec:supp_res_lr}
\begin{figure}[tbp]
  \centering
  \includegraphics[width=\textwidth]{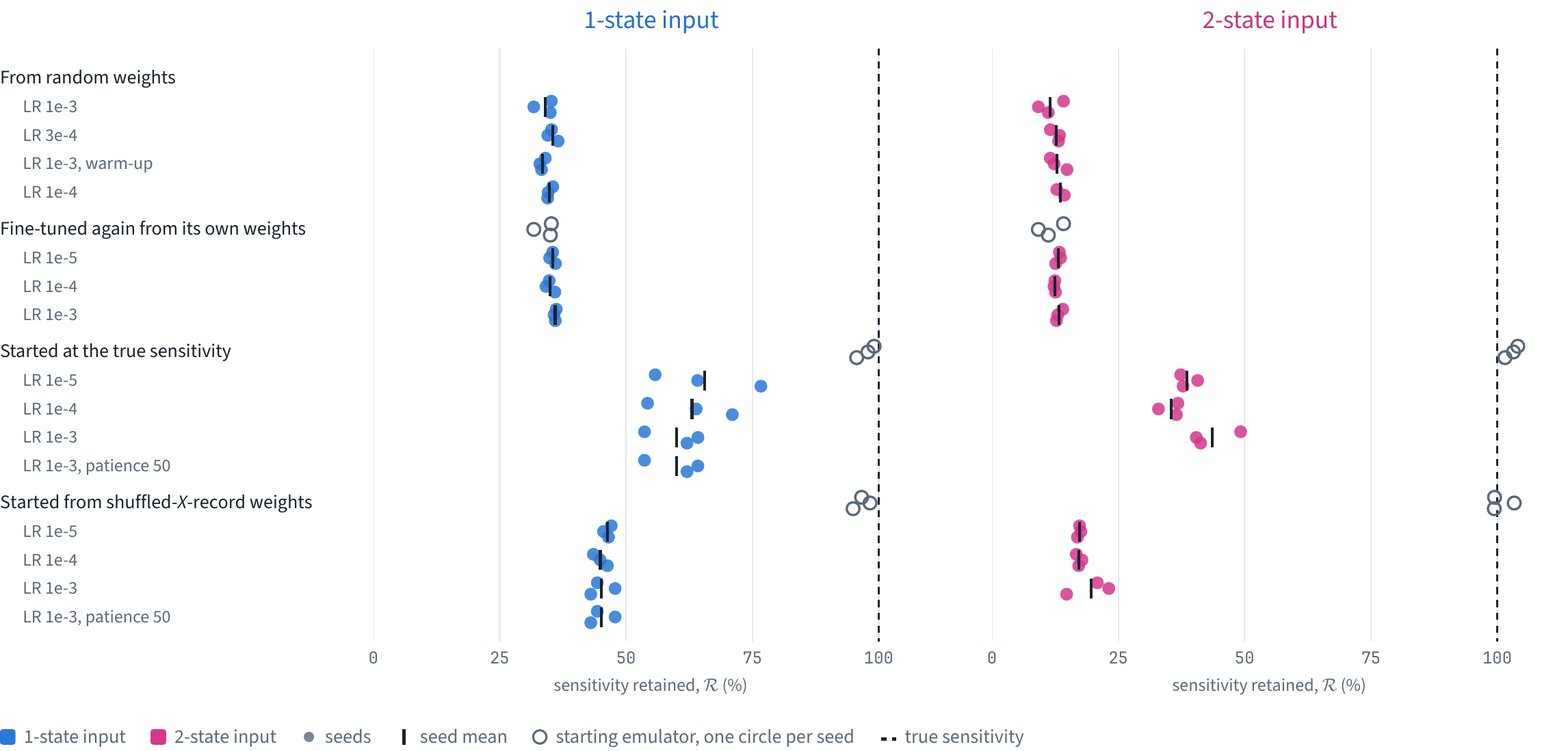}
  \caption{%
    Sensitivity retained as a function of learning rate schedule and the state of the weights at the start of fine-tuning (except for the first case, which starts training at random weights). The emulators were fine-tuned on the standard, coarse-grained training record. Open circles denote the sensitivity of the emulators used as starting weights for fine-tuning.
  }
  \label{fig:learning-rate}
\end{figure}

\begin{figure}[!htbp]
  \centering
  \includegraphics[width=0.75\textwidth]{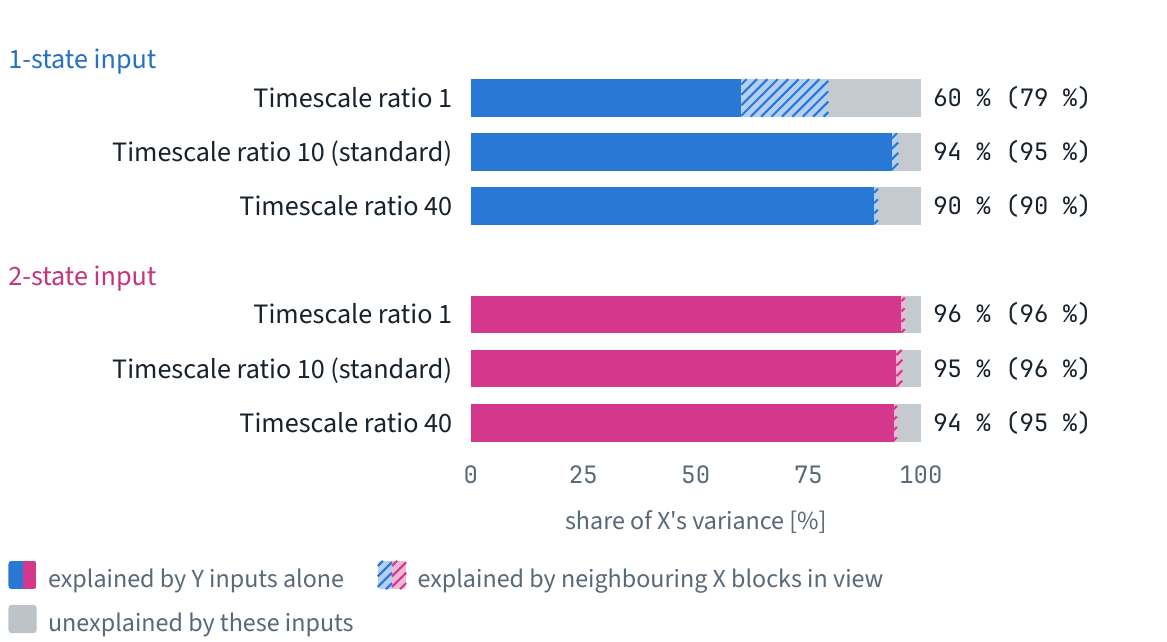}
  \caption{%
    As in \cref{fig:imprint}, but for the standard emulators trained on the three Lorenz-96 records of \cref{fig:timescale-view}a, which differ in their ratio of $X$-to-$y$ timescales (\cref{sec:supp_timescale}). Hatching and parenthetic percentages denote the contribution of neighboring $X$ regions within view of each emulator.%
  }
  \label{fig:imprint-timescale}
\end{figure}

\begin{figure}[p]
  \centering
  \includegraphics[width=\textwidth,height=0.8\textheight,keepaspectratio]{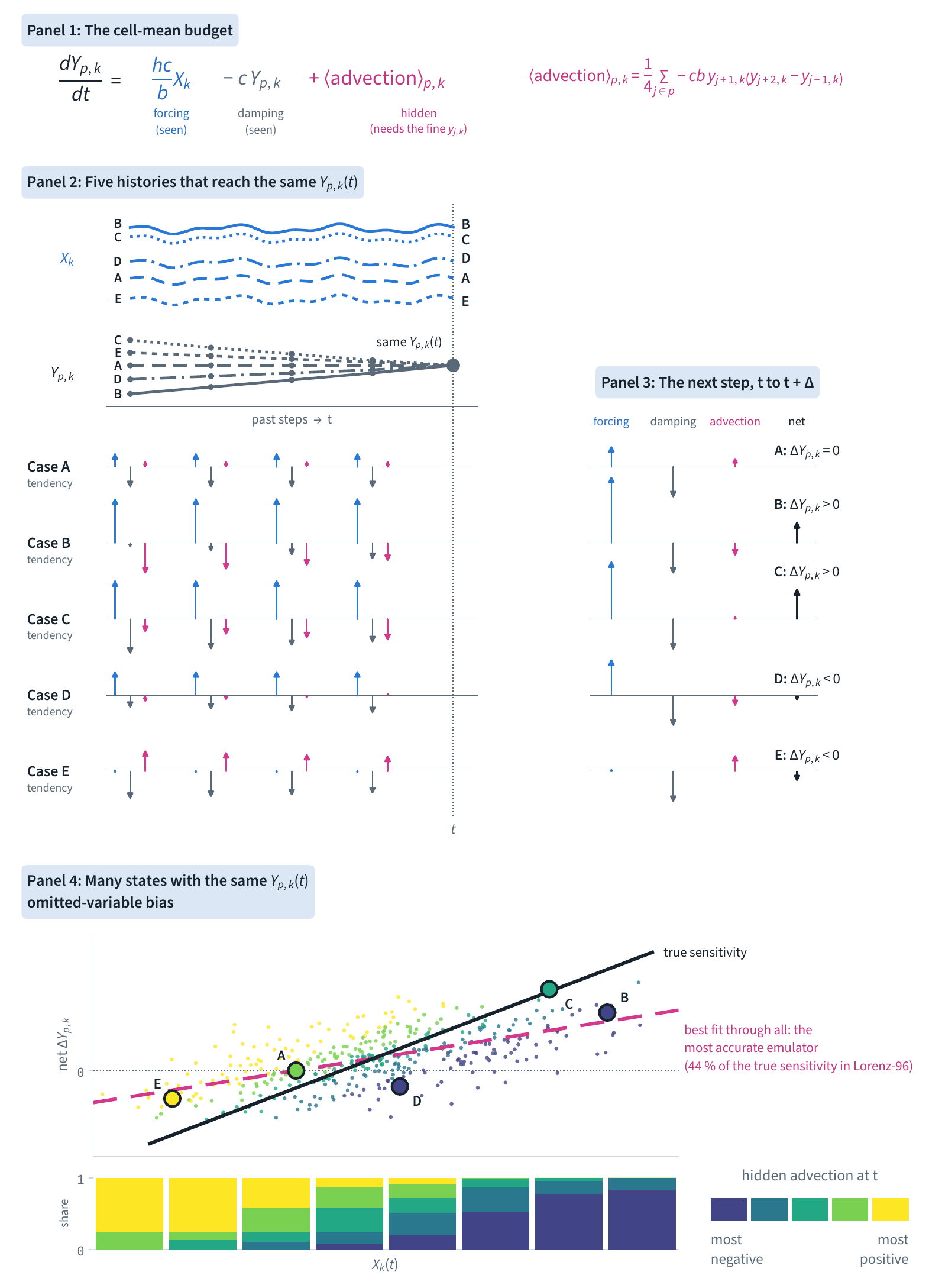}
  \caption{%
    Schematic of Route 2 discussed in the main text.
    \textbf{Panel 1:} the budget of one coarse cell $Y_{p,k}$ of \cref{eq:cell_mean}, whose advection term includes the fine-scale variables $y_{j,k}$ the emulator never sees.
    \textbf{Panel 2:} five example trajectories (cases A to E) that reach the same seen $Y_{p,k}$ at time $t$ with different values of forcing (blue), damping (gray) and hidden advection (pink) at earlier steps.
    \textbf{Panel 3:} the following time step $t+\Delta$ for each case. The damping is identical across cases as it is only a function of $Y_{p,k}(t)$, which is identical across cases.
    \textbf{Panel 4 Top:} scatter across 400 synthetic cases (like A to E) of the next step in $Y_{p,k}$ ($\Delta Y_{p,k}$) as a function of $X_k(t)$, colored by the hidden advection at $t$. The black line denotes the true sensitivity and the dashed pink line denotes the best-fit across the many cases.
    \textbf{Panel 4 Bottom:} share of hidden advection amplitudes in bins of $X(t)$.%
  }
  \label{fig:route2-schematic}
\end{figure}

\begin{figure}[tbp]
  \centering
  \includegraphics[width=\textwidth]{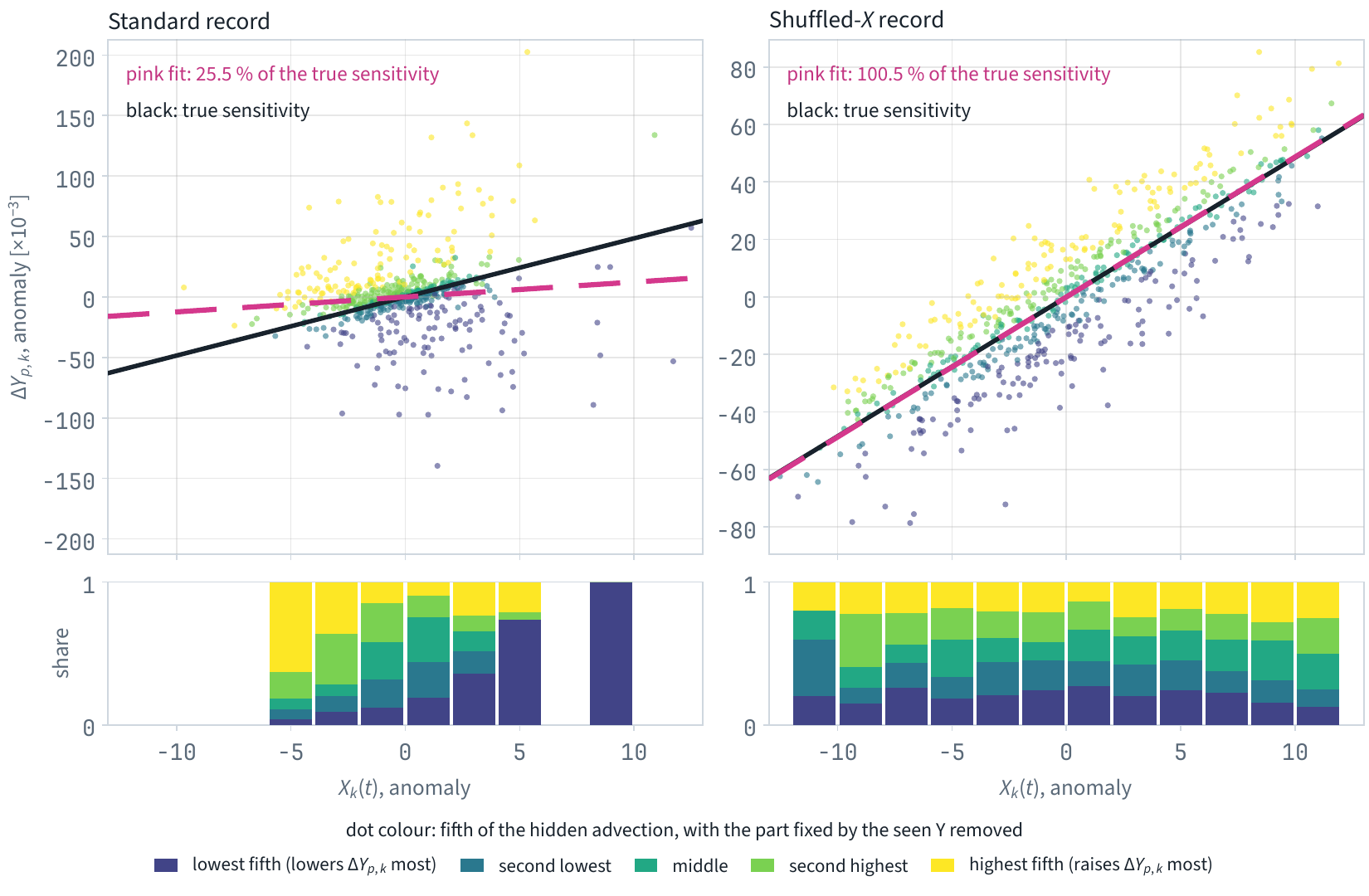}
  \caption{%
    As in \cref{fig:route2-schematic}, but using the actual training records of a coarsened, prescribed-$X$, 1-state emulator that sees 3 coarse $Y$ cells.
    (a) The standard record; (b) the shuffled-$X$ record of \cref{eq:shuffled} with blocks of length 1 (see text for details). Each point is one coarse $Y$ cell at one time step of the 12,000-step training record. The axes show how $X_k(t)$ and the next change $\Delta Y_{p,k}$ vary while the three coarse $Y$ cells the emulator sees remain (nearly) the same. To hold them fixed, 200 states are drawn at random from the record, and each is grouped with the 1000 states whose three seen cells are closest to its own. Within each group, the small remaining differences in those three cells are removed from both quantities by a linear least-squares fit. 600 of the 200,000 grouped points are drawn in each panel.
  }
  \label{fig:route2-record}
\end{figure}

\begin{figure}[!htbp]
  \centering
  \includegraphics[width=0.75\textwidth]{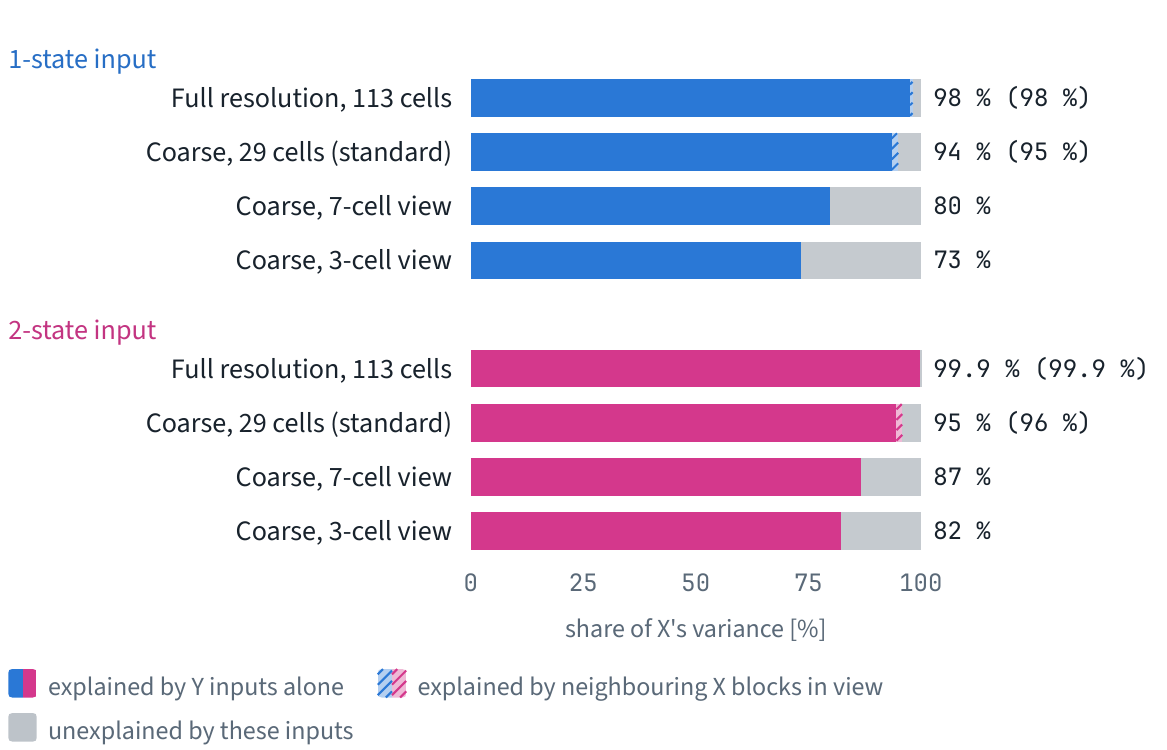}
  \caption{%
    Share of $X$'s variance explained by the other (non-$X$) inputs for each emulator. Share is computed by training a network with the emulator's architecture to predict $X(t)$ from all inputs in view of the emulator at time $t$ except its own region's $X$. Hatching and parenthetic percentages denote the contribution of neighboring $X$ regions within view of each network architecture when relevant. Rows distinguish different emulator views that see different amounts of neighboring $Y$ cells and $X$ regions. Bars are the means over the 3 seeds and whiskers are omitted as they are very small.
  }
  \label{fig:imprint-views}
\end{figure}

\begin{figure}[tbp]
  \centering
  \includegraphics[width=0.75\textwidth]{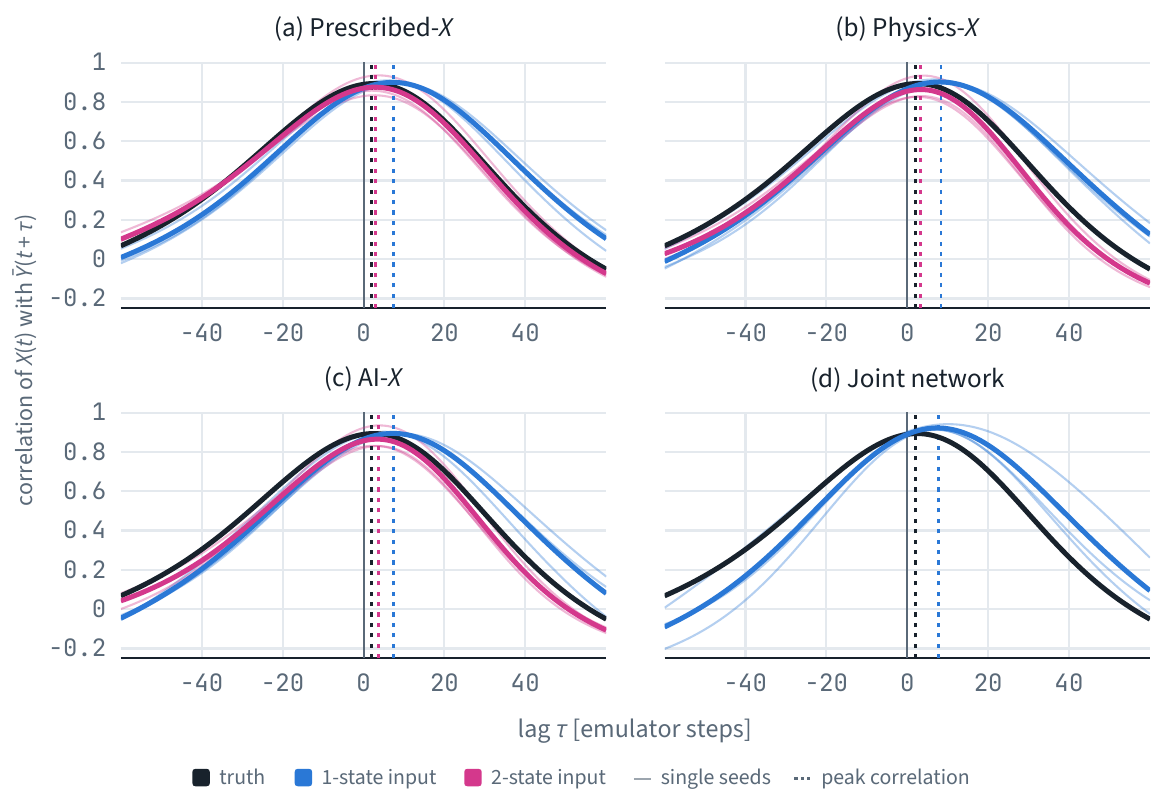}
  \caption{%
    Lagged correlations of $X(t)$ with its region-mean $\bar{Y}$ at time $t + \tau$, where $\tau>0$ denotes that $Y$ follows $X$. Dotted vertical lines denote the lag of the largest correlation. Each curve is computed from 10 rollouts of 20,000 steps each with each emulator (\cref{sec:supp_lag,sec:supp_coupled}).%
  }
  \label{fig:lag}
\end{figure}

\begin{figure}[tbp]
  \centering
  \includegraphics[width=\textwidth]{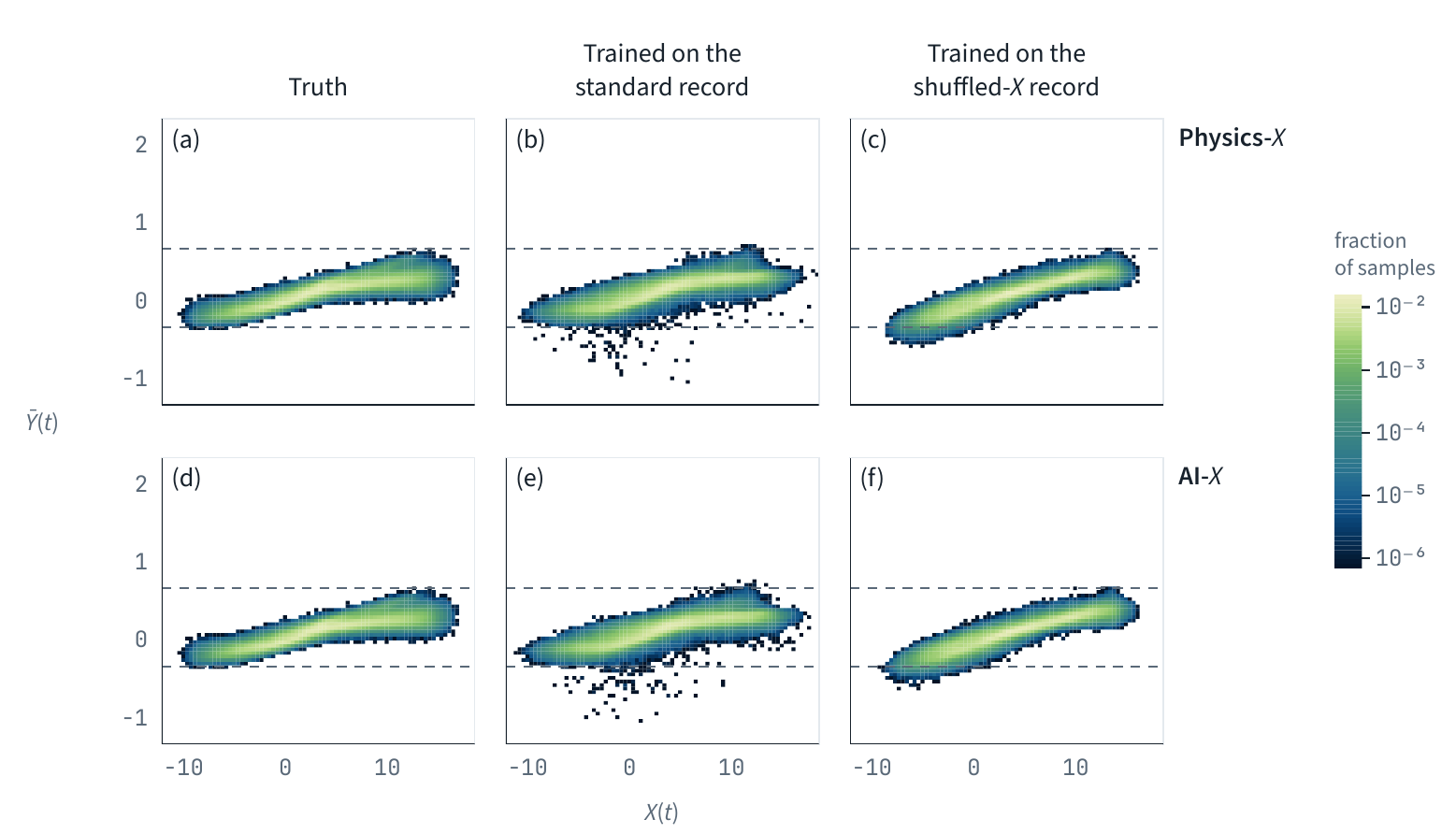}
  \caption{%
    As in \cref{fig:ood}, but for the 1-state emulators.%
  }
  \label{fig:ood-1state}
\end{figure}

\begin{figure}[tbp]
  \centering
  \includegraphics[width=0.76\textwidth]{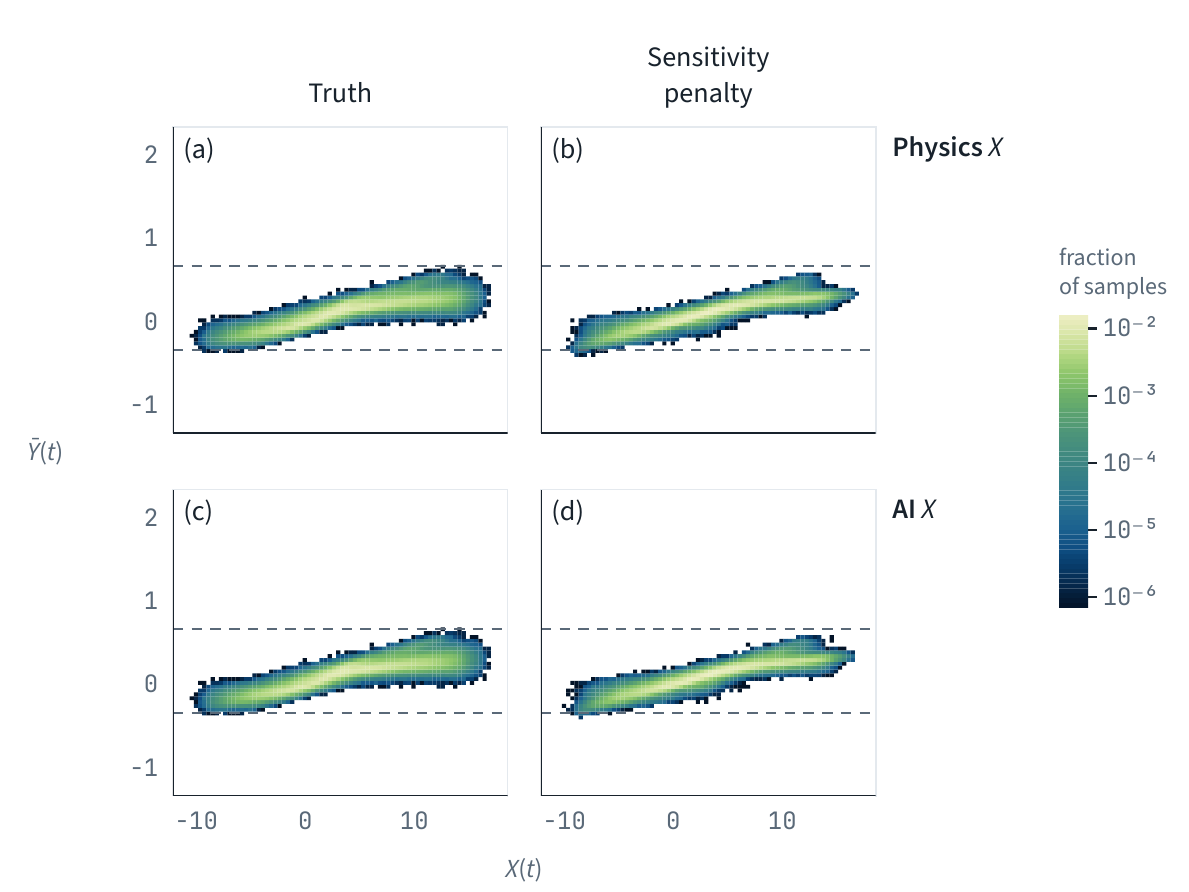}
  \caption{%
    As in \cref{fig:ood}, but for the 2-state emulators trained with the sensitivity penalty (\cref{fig:restore}d; \cref{sec:supp_penalty}). Each emulator panel pools 10 training seeds $\times$ 10 initializations of the rollouts (1,440,800 samples), and the truth panels display the same number of samples.%
  }
  \label{fig:ood-penalty}
\end{figure}

In \cref{fig:training}, the coarse 1-state emulator started at the true sensitivity falls to about 58\% within the first few epochs.
This drop is not an artifact of the learning rate since the same emulator ends at 65.5\%, 63.1\% and 60.0\% for peak learning rates of $10^{-5}$, $10^{-4}$ and $10^{-3}$ (\cref{fig:learning-rate}).

\clearpage
\section{Supplemental figures}
\label{sec:supp_figures}

\begin{thebibliography}{43}
\providecommand{\natexlab}[1]{#1}
\providecommand{\url}[1]{\texttt{#1}}
\renewcommand{\UrlFont}{\rmfamily}
\providecommand{\urlprefix}{URL }
\expandafter\ifx\csname urlstyle\endcsname\relax
  \providecommand{\doi}[1]{doi:\discretionary{}{}{}#1}\else
  \providecommand{\doi}{doi:\discretionary{}{}{}\begingroup
  \urlstyle{rm}\Url}\fi
\providecommand{\eprint}[2][]{\url{#2}}

\bibitem[{Antonio et~al.(2026)Antonio, Strommen, Ortega,, and
  Christensen}]{antonio2026ace2nemo}
Antonio, B., K.~Strommen, P.~Ortega, and H.~M. Christensen, 2026: {ACE2-NEMO}:
  coupling an {ML} atmospheric emulator to a full-depth dynamical ocean model.
  arXiv, \doi{10.48550/arXiv.2603.28704}.

\bibitem[{Arnold et~al.(2013)Arnold, Moroz,, and Palmer}]{arnold2013stochastic}
Arnold, H.~M., I.~M. Moroz, and T.~N. Palmer, 2013: Stochastic parametrizations
  and model uncertainty in the {Lorenz} '96 system. \textit{Philosophical
  Transactions of the Royal Society A: Mathematical, Physical and Engineering
  Sciences}, \textbf{371~(1991)}, 20110479, \doi{10.1098/rsta.2011.0479}.

\bibitem[{Baldovin et~al.(2020)Baldovin, Cecconi,, and
  Vulpiani}]{baldovin2020understanding}
Baldovin, M., F.~Cecconi, and A.~Vulpiani, 2020: Understanding causation via
  correlations and linear response theory. \textit{Phys. Rev. Res.},
  \textbf{2}, 043436, \doi{10.1103/PhysRevResearch.2.043436}.

\bibitem[{Bareinboim et~al.(2022)Bareinboim, Correa, Ibeling,, and
  Icard}]{bareinboim2022hierarchy}
Bareinboim, E., J.~D. Correa, D.~Ibeling, and T.~Icard, 2022: On {Pearl}'s
  hierarchy and the foundations of causal inference. \textit{Probabilistic and
  Causal Inference: The Works of {Judea Pearl}}, ACM, 507--556,
  \doi{10.1145/3501714.3501743}.

\bibitem[{Barsugli and Sardeshmukh(2002)Barsugli, and
  Sardeshmukh}]{barsugli2002global}
Barsugli, J.~J., and P.~D. Sardeshmukh, 2002: Global atmospheric sensitivity to
  tropical {SST} anomalies throughout the {Indo-Pacific} basin. \textit{J.
  Climate}, \textbf{15~(23)}, 3427--3442,
  \doi{10.1175/1520-0442(2002)015<3427:GASTTS>2.0.CO;2}.

\bibitem[{Bloch-Johnson et~al.(2024)}]{blochjohnson2024gfmip}
Bloch-Johnson, J., and Coauthors, 2024: The {Green's Function Model
  Intercomparison Project} ({GFMIP}) protocol. \textit{J. Adv. Model. Earth
  Syst.}, \textbf{16~(2)}, e2023MS003700, \doi{10.1029/2023MS003700}.

\bibitem[{Bonev et~al.(2023)Bonev, Kurth, Hundt, Pathak, Baust, Kashinath,, and
  Anandkumar}]{bonev2023sfno}
Bonev, B., T.~Kurth, C.~Hundt, J.~Pathak, M.~Baust, K.~Kashinath, and
  A.~Anandkumar, 2023: Spherical {Fourier} neural operators: Learning stable
  dynamics on the sphere. arXiv, \doi{10.48550/arXiv.2306.03838}.

\bibitem[{Box(1966)}]{box1966use}
Box, G. E.~P., 1966: Use and abuse of regression. \textit{Technometrics},
  \textbf{8~(4)}, 625--629, \doi{10.2307/1266635}.

\bibitem[{Chen et~al.(2023)Chen, Zhong, Zhang, Cheng, Xu, Qi,, and
  Li}]{chen2023fuxi}
Chen, L., X.~Zhong, F.~Zhang, Y.~Cheng, Y.~Xu, Y.~Qi, and H.~Li, 2023: {FuXi}:
  a cascade machine learning forecasting system for 15-day global weather
  forecast. \textit{npj Climate Atmos. Sci.}, \textbf{6}, 190,
  \doi{10.1038/s41612-023-00512-1}.

\bibitem[{Chorin et~al.(2002)Chorin, Hald,, and Kupferman}]{chorin2002optimal}
Chorin, A.~J., O.~H. Hald, and R.~Kupferman, 2002: Optimal prediction with
  memory. \textit{Physica D}, \textbf{166~(3--4)}, 239--257,
  \doi{10.1016/S0167-2789(02)00446-3}.

\bibitem[{Clark et~al.(2026)}]{clark2026disentangling}
Clark, S.~K., and Coauthors, 2026: Disentangling the effects of sea surface
  temperature and {CO$_2$} in global machine learned weather-climate emulators.
  \textit{J. Geophys. Res. Mach. Learn. Comput.}, \textbf{3~(6)},
  e2026JH001571, \doi{10.1029/2026JH001571}.

\bibitem[{D'Amour et~al.(2022)}]{damour2022underspecification}
D'Amour, A., and Coauthors, 2022: Underspecification presents challenges for
  credibility in modern machine learning. \textit{J. Mach. Learn. Res.},
  \textbf{23~(226)}, 1--61,
  \urlprefix\url{https://jmlr.org/papers/v23/20-1335.html}.

\bibitem[{Danabasoglu et~al.(2020)}]{danabasoglu2020cesm2}
Danabasoglu, G., and Coauthors, 2020: The {Community Earth System Model}
  version 2 ({CESM2}). \textit{J. Adv. Model. Earth Syst.}, \textbf{12~(2)},
  e2019MS001916, \doi{10.1029/2019MS001916}.

\bibitem[{Davenport et~al.(2026)}]{davenport2026jcm}
Davenport, E.~H., and Coauthors, 2026: {JCM} v1.1: a differentiable,
  intermediate-complexity atmospheric model. \textit{Geosci. Model Dev.},
  \textbf{19~(14)}, 6451--6466, \doi{10.5194/gmd-19-6451-2026}.

\bibitem[{de~Haan et~al.(2019)de~Haan, Jayaraman,, and
  Levine}]{dehaan2019causal}
de~Haan, P., D.~Jayaraman, and S.~Levine, 2019: Causal confusion in imitation
  learning. arXiv, \doi{10.48550/arXiv.1905.11979}.

\bibitem[{Dheeshjith et~al.(2025)Dheeshjith, Subel, Adcroft, Busecke,
  Fernandez-Granda, Gupta,, and Zanna}]{dheeshjith2025samudra}
Dheeshjith, S., A.~Subel, A.~Adcroft, J.~Busecke, C.~Fernandez-Granda,
  S.~Gupta, and L.~Zanna, 2025: Samudra: an {AI} global ocean emulator for
  climate. \textit{Geophys. Res. Lett.}, \textbf{52~(10)}, e2024GL114318,
  \doi{10.1029/2024GL114318}.

\bibitem[{Dong et~al.(2019)Dong, Proistosescu, Armour,, and
  Battisti}]{dong2019attributing}
Dong, Y., C.~Proistosescu, K.~C. Armour, and D.~S. Battisti, 2019: Attributing
  historical and future evolution of radiative feedbacks to regional warming
  patterns using a {Green's} function approach: the preeminence of the western
  {Pacific}. \textit{J. Climate}, \textbf{32~(17)}, 5471--5491,
  \doi{10.1175/JCLI-D-18-0843.1}.

\bibitem[{Dormann et~al.(2013)}]{dormann2013collinearity}
Dormann, C.~F., and Coauthors, 2013: Collinearity: a review of methods to deal
  with it and a simulation study evaluating their performance.
  \textit{Ecography}, \textbf{36~(1)}, 27--46,
  \doi{10.1111/j.1600-0587.2012.07348.x}.

\bibitem[{Duncan et~al.(2026)}]{duncan2026samudrace}
Duncan, J. P.~C., and Coauthors, 2026: {SamudrACE}: fast and accurate coupled
  climate modeling with {3D} ocean and atmosphere emulators. \textit{Geophys.
  Res. Lett.}, \textbf{53~(11)}, e2025GL119340, \doi{10.1029/2025GL119340}.

\bibitem[{Falasca(2025)}]{falasca2025probing}
Falasca, F., 2025: Probing forced responses and causality in data-driven
  climate emulators: conceptual limitations and the role of reduced-order
  models. \textit{Phys. Rev. Res.}, \textbf{7}, 043314,
  \doi{10.1103/2f4r-k8lr}.

\bibitem[{Farrar and Glauber(1967)Farrar, and
  Glauber}]{farrar1967multicollinearity}
Farrar, D.~E., and R.~R. Glauber, 1967: Multicollinearity in regression
  analysis: The problem revisited. \textit{Rev. Econ. Stat.}, \textbf{49~(1)},
  92--107, \doi{10.2307/1937887}.

\bibitem[{Flato(2011)}]{flato2011earth}
Flato, G.~M., 2011: {Earth} system models: An overview. \textit{WIREs Climate
  Change}, \textbf{2~(6)}, 783--800, \doi{10.1002/wcc.148}.

\bibitem[{Gates(1992)}]{gates1992amip}
Gates, W.~L., 1992: {AMIP}: The {Atmospheric Model Intercomparison Project}.
  \textit{Bull. Amer. Meteor. Soc.}, \textbf{73~(12)}, 1962--1970,
  \doi{10.1175/1520-0477(1992)073<1962:ATAMIP>2.0.CO;2}.

\bibitem[{Gentine et~al.(2026)}]{gentine2026legoesm}
Gentine, P., and Coauthors, 2026: {legoESM}: a modular, differentiable,
  multiscale, {AI}-ready {Earth} system model built with {AI} agents. arXiv,
  \doi{10.48550/arXiv.2610.11883}.

\bibitem[{Henn et~al.(2026)}]{henn2026aimip}
Henn, B., and Coauthors, 2026: {AIMIP Phase 1}: systematic evaluations of {AI}
  weather and climate models. arXiv, \doi{10.48550/arXiv.2605.06944}.

\bibitem[{Hersbach et~al.(2020)}]{hersbach2020era5}
Hersbach, H., and Coauthors, 2020: The {ERA5} global reanalysis. \textit{Quart.
  J. Roy. Meteor. Soc.}, \textbf{146~(730)}, 1999--2049, \doi{10.1002/qj.3803}.

\bibitem[{Kochkov et~al.(2024)}]{kochkov2024neural}
Kochkov, D., and Coauthors, 2024: Neural general circulation models for weather
  and climate. \textit{Nature}, \textbf{632~(8027)}, 1060--1066,
  \doi{10.1038/s41586-024-07744-y}.

\bibitem[{Lam et~al.(2023)}]{lam2023graphcast}
Lam, R., and Coauthors, 2023: Learning skillful medium-range global weather
  forecasting. \textit{Science}, \textbf{382~(6677)}, 1416--1421,
  \doi{10.1126/science.adi2336}.

\bibitem[{Lang et~al.(2024)}]{lang2024aifs}
Lang, S., and Coauthors, 2024: {AIFS} -- {ECMWF}'s data-driven forecasting
  system. arXiv, \doi{10.48550/arXiv.2406.01465}.

\bibitem[{Lorenz(1996)}]{lorenz1996predictability}
Lorenz, E.~N., 1996: Predictability: a problem partly solved. \textit{Proc.
  Seminar on Predictability}, ECMWF, Reading, United Kingdom, Vol.~1, 1--18,
  reprinted in {\textit{Predictability of Weather and Climate}}, T. Palmer and
  R. Hagedorn, Eds., Cambridge University Press, 2006, 40--58,
  \doi{10.1017/CBO9780511617652.004}.

\bibitem[{Madec et~al.(2017)}]{madec2017nemo}
Madec, G., and Coauthors, 2017: {NEMO} ocean engine, version 3.6. Zenodo,
  \doi{10.5281/zenodo.1472492}.

\bibitem[{Pearl(2009)}]{pearl2009causality}
Pearl, J., 2009: \textit{Causality: Models, Reasoning, and Inference}. 2nd ed.,
  Cambridge University Press, \doi{10.1017/CBO9780511803161}.

\bibitem[{Pezeshki et~al.(2020)Pezeshki, Kaba, Bengio, Courville, Precup,, and
  Lajoie}]{pezeshki2021gradient}
Pezeshki, M., S.-O. Kaba, Y.~Bengio, A.~Courville, D.~Precup, and G.~Lajoie,
  2020: Gradient starvation: A learning proclivity in neural networks. arXiv,
  \doi{10.48550/arXiv.2011.09468}.

\bibitem[{Rothenberg(1971)}]{rothenberg1971identification}
Rothenberg, T.~J., 1971: Identification in parametric models.
  \textit{Econometrica}, \textbf{39~(3)}, 577--591, \doi{10.2307/1913267}.

\bibitem[{Saxe et~al.(2013)Saxe, McClelland,, and Ganguli}]{saxe2013exact}
Saxe, A.~M., J.~L. McClelland, and S.~Ganguli, 2013: Exact solutions to the
  nonlinear dynamics of learning in deep linear neural networks. arXiv,
  \doi{10.48550/arXiv.1312.6120}.

\bibitem[{Takens(1981)}]{takens1981detecting}
Takens, F., 1981: Detecting strange attractors in turbulence. \textit{Dynamical
  Systems and Turbulence, Warwick 1980}, D.~Rand, and L.-S. Young, Eds.,
  Lecture Notes in Mathematics, Vol. 898, Springer, Berlin, Heidelberg,
  366--381, \doi{10.1007/BFb0091924}.

\bibitem[{Van~Loon et~al.(2025)Van~Loon, Rugenstein,, and
  Barnes}]{vanloon2025reanalysis}
Van~Loon, S., M.~Rugenstein, and E.~A. Barnes, 2025: Reanalysis-based global
  radiative response to sea surface temperature patterns: evaluating the {Ai2
  Climate Emulator}. \textit{Geophys. Res. Lett.}, \textbf{52~(14)},
  e2025GL115432, \doi{10.1029/2025GL115432}.

\bibitem[{Vonich and Hakim(2026)Vonich, and Hakim}]{vonich2026predictability}
Vonich, P.~T., and G.~J. Hakim, 2026: Atmospheric predictability beyond 30 days
  with machine learning. \textit{Artif. Intell. Earth Syst.}, \textbf{5~(3)},
  \doi{10.1175/AIES-D-26-0009.1}.

\bibitem[{Watt-Meyer et~al.(2025)}]{wattmeyer2025ace2}
Watt-Meyer, O., and Coauthors, 2025: {ACE2}: accurately learning subseasonal to
  decadal atmospheric variability and forced responses. \textit{npj Climate
  Atmos. Sci.}, \textbf{8}, 205, \doi{10.1038/s41612-025-01090-0}.

\bibitem[{Wen et~al.(2020)Wen, Lin, Darrell, Jayaraman,, and
  Gao}]{wen2020copycat}
Wen, C., J.~Lin, T.~Darrell, D.~Jayaraman, and Y.~Gao, 2020: Fighting copycat
  agents in behavioral cloning from observation histories. arXiv,
  \doi{10.48550/arXiv.2010.14876}.

\bibitem[{Wilks(2005)}]{wilks2005effects}
Wilks, D.~S., 2005: Effects of stochastic parametrizations in the {Lorenz} '96
  system. \textit{Quarterly Journal of the Royal Meteorological Society},
  \textbf{131~(606)}, 389--407, \doi{10.1256/qj.04.03}.

\bibitem[{Wu et~al.(2025)Wu, Rebassoo, Paul, Proistosescu, Nugent, McCoy,
  Caldwell,, and Bretherton}]{wu2025ace2green}
Wu, E., F.~Rebassoo, P.~Paul, C.~Proistosescu, J.~Nugent, D.~McCoy,
  P.~Caldwell, and C.~S. Bretherton, 2025: Applying the {ACE2} emulator to
  {SST} {Green's} functions for the {E3SMv3} global atmosphere model.
  \textit{J. Geophys. Res. Mach. Learn. Comput.}, \textbf{2~(3)},
  e2025JH000774, \doi{10.1029/2025JH000774}.

\bibitem[{Xie et~al.(2025)}]{xie2025eamv3}
Xie, S., and Coauthors, 2025: The {Energy Exascale Earth System Model} version
  3: 1. {Overview} of the atmospheric component. \textit{J. Adv. Model. Earth
  Syst.}, \textbf{17~(10)}, e2025MS005120, \doi{10.1029/2025MS005120}.

\end{thebibliography}

\clearpage
\begin{thebibliography}{5}
\providecommand{\natexlab}[1]{#1}
\providecommand{\url}[1]{\texttt{#1}}
\renewcommand{\UrlFont}{\rmfamily}
\providecommand{\urlprefix}{URL }
\expandafter\ifx\csname urlstyle\endcsname\relax
  \providecommand{\doi}[1]{doi:\discretionary{}{}{}#1}\else
  \providecommand{\doi}{doi:\discretionary{}{}{}\begingroup
  \urlstyle{rm}\Url}\fi
\providecommand{\eprint}[2][]{\url{#2}}

\bibitem[{Chu et~al.(2021)Chu, Tian, Zhang, Wang,, and Shen}]{chu2021cpvt}
Chu, X., Z.~Tian, B.~Zhang, X.~Wang, and C.~Shen, 2021: Conditional positional
  encodings for vision transformers. arXiv, \doi{10.48550/arXiv.2102.10882}.

\bibitem[{Efron and Stein(1981)Efron, and Stein}]{efron1981jackknife}
Efron, B., and C.~Stein, 1981: The jackknife estimate of variance. \textit{The
  Annals of Statistics}, \textbf{9~(3)}, 586--596,
  \doi{10.1214/aos/1176345462}.

\bibitem[{Li et~al.(2020)Li, Kovachki, Azizzadenesheli, Liu, Bhattacharya,
  Stuart,, and Anandkumar}]{li2021fno}
Li, Z., N.~Kovachki, K.~Azizzadenesheli, B.~Liu, K.~Bhattacharya, A.~Stuart,
  and A.~Anandkumar, 2020: Fourier neural operator for parametric partial
  differential equations. arXiv, \doi{10.48550/arXiv.2010.08895}.

\bibitem[{Vaswani et~al.(2017)Vaswani, Shazeer, Parmar, Uszkoreit, Jones,
  Gomez, Kaiser,, and Polosukhin}]{vaswani2017attention}
Vaswani, A., N.~Shazeer, N.~Parmar, J.~Uszkoreit, L.~Jones, A.~N. Gomez,
  L.~Kaiser, and I.~Polosukhin, 2017: Attention is all you need. arXiv,
  \doi{10.48550/arXiv.1706.03762}.

\bibitem[{Wen et~al.(2020)Wen, Lin, Darrell, Jayaraman,, and
  Gao}]{wen2020copycat}
Wen, C., J.~Lin, T.~Darrell, D.~Jayaraman, and Y.~Gao, 2020: Fighting copycat
  agents in behavioral cloning from observation histories. arXiv,
  \doi{10.48550/arXiv.2010.14876}.

\end{thebibliography}
\end{document}